\documentclass[aps,pra, twocolumn, superscriptaddress,nofootinbib]{revtex4-2}
\usepackage{graphicx,amsmath,amssymb,bm}

\usepackage{braket}
\usepackage{hyperref}
\usepackage{multirow} 
\usepackage{xcolor}

\begin{document}

\title{High-fidelity quantum gates for a hybrid atom-molecule array
}

\author{Matteo Bergonzoni}
\email{bergonzoni@unistra.fr}
\affiliation{University of Strasbourg and CNRS, CESQ and ISIS (UMR 7006), 67000 Strasbourg, France}

\author{Guido Pupillo}
\email{pupillo@unistra.fr}
\affiliation{University of Strasbourg and CNRS, CESQ and ISIS (UMR 7006), 67000 Strasbourg, France}

\date{\today}

\begin{abstract}
Polar molecules provide long-lived qubits with a rich internal structure, but their direct interactions are weak, which makes entangling gates between them slow. Here we show that a single Rydberg atom can act as a fast and motion-robust mediator of entanglement for molecular qubits. The atom and the molecule interact through a resonant dipole--dipole exchange between a rotational transition of the molecule and a Rydberg transition of the atom, which is about three orders of magnitude stronger than the interaction between two molecules. We consider four quantum operations: a molecule--atom spin exchange, a molecule--atom CZ gate, a CZ gate between two molecules mediated by an atom, and a three-qubit CZZ gate with the atom as control and the two molecules as targets. Using quantum optimal control, with a gradient-based derivative method that we extend to high perturbative orders for multiqubit gates, we design time-optimal pulses and pulses that are robust against fluctuations of the interaction strength due to thermal motion, the main limitation of recent experiments. For NaCs molecules and Cs atoms, our results including motion, Rydberg decay and fluctuations of the F\"orster resonance show that the robust pulses reduce the motional errors by up to two orders of magnitude. Most protocols reach gate durations of one microsecond and infidelities of a few $10^{-3}$, limited by Rydberg decay. These results open up the demonstration of hybrid molecular qubit systems with remarkably long coherence times and Rydberg-enabled gate speeds and fidelities approaching those of atom arrays and other leading quantum technologies. 
\end{abstract}

\maketitle


\section{Introduction}
Arrays of ultracold polar molecules confined in optical lattices or optical tweezers have emerged as promising platforms for quantum technologies~\cite{Ni2008, Danzl2008, Lang2008, Baranov2012, Quemener2012, Takekoshi2014, Molony2014, Barry2014, Park2015, Molony2016, Guo2016, Rvachov2017, Truppe2017, Anderegg2017, Seesselberg2018, Collopy2018, Yang2019b, Hu2019, Voges2020, Vilas2020, Kaufman2021, Cairncross2021, Stevenson2023, Ruttley2024, Picard2024, Cornish2024, Holland2025}. Over the past few years, the field has seen substantial progress in preparing single polar molecules in optical traps~\cite{Anderegg2019, Zhang2022b, Guttridge2023}, in manipulating and detecting them at the level of individual quantum states~\cite{Anderegg2019, Cairncross2021, Rosenberg2022, Ruttley2023}, and in prolonging the coherence of their hyperfine and rotational degrees of freedom~\cite{Park2017, Gregory2021, Burchesky2021, Lin2022, Park2023}. This progress opens the way to harnessing the distinctive features of molecules for quantum information processing. On the one hand, their complex internal structure offers a large number of stable, long-lived states that can serve as qubits (or qudits). On the other hand, their tunable long-range dipolar coupling realizes an exchange Hamiltonian, which directly generates entanglement between pairs of molecules and gives access to native entangling operations such as the iSWAP gate. Several schemes for high-fidelity two-qubit gates between molecules have already been put forward~\cite{DeMille2002, Yelin2006, Jing2013, Ni2018, Hughes2020, Holland2023, Bao2023, Picard2025, Ruttley2025, Bergonzoni2025}, and, once SPAM errors are removed by post-selection, the best reported fidelities are $F=0.976$ for the preparation of individual Bell states~\cite{Ruttley2025} and $F=0.92$ for the iSWAP gate~\cite{Picard2025}. Although encouraging, these values remain more than an order of magnitude below the current state of the art of leading quantum computing platforms, such as neutral atoms, trapped ions, and superconducting circuits~\cite{Ballance2016, Ding2023, Peper2025}. Two fundamental obstacles stand in the way of these protocols. First, molecular dipole moments are only a few debyes, so that at typical separations of a few micrometers the interaction strength is of the order of kilohertz, which limits gate durations to milliseconds. Second, the gates are sensitive to fluctuations of the interaction strength, caused, e.g., by the relative motion of the molecules~\cite{Holland2023, Bao2023, Picard2025, Cornish2024}.

Rydberg atoms offer a natural route to overcome both limitations. Arrays of neutral atoms held in optical tweezers are among the most advanced platforms for quantum computing: they allow nearly defect-free assembly of thousands of atoms in arbitrary geometries, provide long qubit coherence times, and support fast two-qubit gates with high fidelity~\cite{Saffman2010, Morgado2021, Evered2023, Ma2023, Tsai2025, Muniz2025}. The majority of these gates exploit the Rydberg blockade mechanism, in which the van der Waals (vdW) interaction between atoms excited to Rydberg states prevents more than one nearby atom from being excited at the same time~\cite{Jaksch2000, Jandura2022, Levine2019, Evered2023, Ma2023, Tsai2025, Radnaev2025, Muniz2025, Peper2025}. Owing to the large dipole moments of Rydberg states, typically of the order of thousands of debyes, the resulting interaction strengths reach the gigahertz scale at typical lattice spacings of a few micrometers, so that two-qubit gates can be performed on sub-microsecond timescales, and with infidelities below $10^{-3}$~\cite{Evered2026, Liu2026}. This motivates the idea of using Rydberg atoms to boost the effective dipolar coupling between molecules, thereby accelerating entangling gates. Additionally, the interaction between polar molecules and neutral atoms can also be engineered in order to transfer the molecular state onto the atom and then read it out quickly and non-destructively. Moreover, the atomic species most commonly used for quantum computing, such as rubidium and caesium, frequently also serve as one of the constituents of polar molecules, and are therefore already present in many molecular experiments.

Hybrid architectures of atoms and molecules have already been explored. On the theory side, proposals include entangling gates between two molecules mediated by a Rydberg atom~\cite{Kuznetsova2011, Zhang2022, Wang2022, Gerritsen2026, Bai2026}, controlled-phase gates between an atom and a molecule for quantum logic and measurement-based entanglement of molecular arrays~\cite{Zhang2026}, Rydberg-mediated interactions between molecules~\cite{Dobrzyniecki2023}, non-destructive and state-resolved readout of molecules with Rydberg atoms~\cite{Zeppenfeld2017, Patsch2022, Young2026}, and sympathetic cooling of molecules with Rydberg atoms that preserves the quantum information stored in their internal states~\cite{Huber2012, Zhao2012, Young2025}. On the experimental side, Rydberg blockade between a single atom and a single molecule has been observed~\cite{Guttridge2023}, and the dipolar interactions between Rydberg atoms and polar molecules have been probed~\cite{Zhu2025}. Very recently, coherent resonant dipolar interactions between a single Rydberg atom and a single molecule have been used to demonstrate atom-mediated readout of a molecular qubit ($F=0.91$), coherent spin exchange, with a transfer of about $50\%$ at the first maximum, and molecule-atom entanglement with a blockade-based controlled-NOT operation ($F=0.77$)~\cite{Ruttley2026}. In these experiments, the main limitation was the relative motion of the atom and the molecule. Whether hybrid gates can be made fast, robust against this motion, and accurate enough for quantum error correction at realistic interaction strengths outside the perfect-blockade regime, has so far remained an open question. 

The goal of this work is to bring the gate toolbox of polar molecules to the level of the leading atomic platforms using hybrid atom-molecule interactions, where a single Rydberg atom can act as a fast and motion-robust mediator of entanglement for molecular qubits. To this end, it would be highly desirable for the hybrid gates to have the following features: (a) they should be fast, i.e., of the order of a microsecond, as for Rydberg atoms; (b) they should have fidelities compatible with most quantum error-correcting codes, i.e., infidelities well below $10^{-2}$; in particular, they should be robust against fluctuations of the interaction strength due to thermal motion, which are the main limitation of current experiments; (c) they should be designed for realistic interactions, i.e., at finite interaction strength, outside the perfect-blockade regime, and including the van der Waals shifts; (d) they should minimize external controls to simplify experiments, e.g. by driving only the atom during the gate, without additional control of the molecules; (e) they should provide the basic operations needed for error correction with molecular data qubits and atomic ancillas, including multi-qubit gates for syndrome extraction.

In this work we address these requirements with quantum optimal control methods~\cite{Jandura2022, Evered2026, Liu2026}, in particular by introducing a gradient-based derivative method that we extend here to high perturbative orders for multiqubit gates. We consider four protocols [see Table~\ref{tab:protocols}]: (i) a molecule-atom spin exchange, as in the experiment of Ref.~\cite{Ruttley2026}; (ii) a molecule-atom CZ gate; (iii) a CZ gate between two molecules, mediated by an atom placed between them; (iv) a three-qubit CZZ gate with the atom as control and the two molecules as targets. For NaCs molecules and Cs atoms, we choose the internal states that maximize the coupling of the desired transitions and minimize the effect of competing off-resonant transitions. Our key results are that for the protocols (i)-(iii) we find robust pulses that, when tested in the presence of position displacements, decay, and fluctuations of the F\"orster resonance condition, achieve infidelities $1-F\leq 4\times10^{-3}$ in about one microsecond, i.e., about three orders of magnitude faster than gates based on direct molecule-molecule interactions. The remaining error is dominated by Rydberg decay.  We show instead that protocol (iv) is intrinsically sensitive to motion, which limits its fidelity. However, fast and robust CZZ gates can be obtained by decomposing the three-qubit gate into two robust CZ gates. 
Overall, these fidelities are compatible with the thresholds of most quantum error-correcting codes, and approaching those of Rydberg-atom gates.  

These protocols are building blocks of a hybrid fault-tolerant architecture in which each species contributes its strengths. Molecules provide long-lived memories, with a rich internal structure that can host qudits, while Rydberg atoms provide fast entangling operations and fast readout. The molecule-atom spin exchange can allow mid-circuit, non-destructive readout of molecular qubits, by mapping the molecular state onto the atom~\cite{Zeppenfeld2017, Patsch2022, Young2026, Ruttley2026}. Together with the molecule-atom CZ gate, it allows error correction with molecules as data qubits and atoms as ancillas for syndrome extraction~\cite{Zhang2026}. Since the dominant error is the decay of the Rydberg states of the ancilla atom, which can take the atom out of the computational subspace, it can in principle be converted into detectable erasure errors, which further increase the thresholds~\cite{Cong2022, Wu2022,Ma2023}. Multi-qubit gates such as the CZZ gate could reduce the depth of the stabilizer circuits~\cite{Pecorari2025}, which motivates our study of their limits in this platform. Finally, the atom-mediated CZ gate between molecules entangles them on microsecond instead of millisecond timescales. Together with atom-assisted cooling that preserves the stored quantum information~\cite{Huber2012, Zhao2012, Young2025}, this opens the way to molecular arrays with repeated rounds of entangling operations and measurements, as required for fault-tolerant quantum memories and computation, as well as to the preparation of entangled molecular states for quantum simulation~\cite{Dobrzyniecki2023}.

The paper is organized as follows. In Sec.~\ref{sec:framework} we introduce the hybrid platform. Our goal is to provide all needed information to directly link the theoretical protocols of the following sections to near term experiments. We thus first identify the states required for hybrid gates and the role of each of them in the protocols, and write the model Hamiltonian common to all protocols. We then describe the molecular and atomic structure of NaCs and Cs and discuss the choice of the relevant states, compute the resonant and van der Waals interactions between these states, and define the error model. In Sec.~\ref{sec:numerical_optimization} we present the optimal-control methods used to find time-optimal pulses and pulses robust against fluctuations of the interaction strength. Robustness is obtained either by canceling the perturbative expansion of the final state order by order (derivative method) or by optimizing over an ensemble of parameter values (sampling method). Sections~\ref{sec:spinex}--\ref{sec:3CZZ} are devoted to the four protocols, i.e., the molecule-atom spin exchange (Sec.~\ref{sec:spinex}), the molecule-atom CZ gate (Sec.~\ref{sec:2CZ}), the molecule-atom-molecule CZ gate (Sec.~\ref{sec:3CZ}), and the molecule-atom-molecule CZZ gate (Sec.~\ref{sec:3CZZ}). For each protocol we decompose the dynamics into independent subspaces, optimize time-optimal and motion-robust pulses, and evaluate their performance with Monte Carlo simulations including realistic noise. For the spin exchange we also derive analytical estimates of the motional and decay errors, which identify the optimal operating regime. We summarize our results and discuss perspectives in Sec.~\ref{sec:conclusion}.

\begin{figure*}[t]
    \centering
    \includegraphics[width=\linewidth]{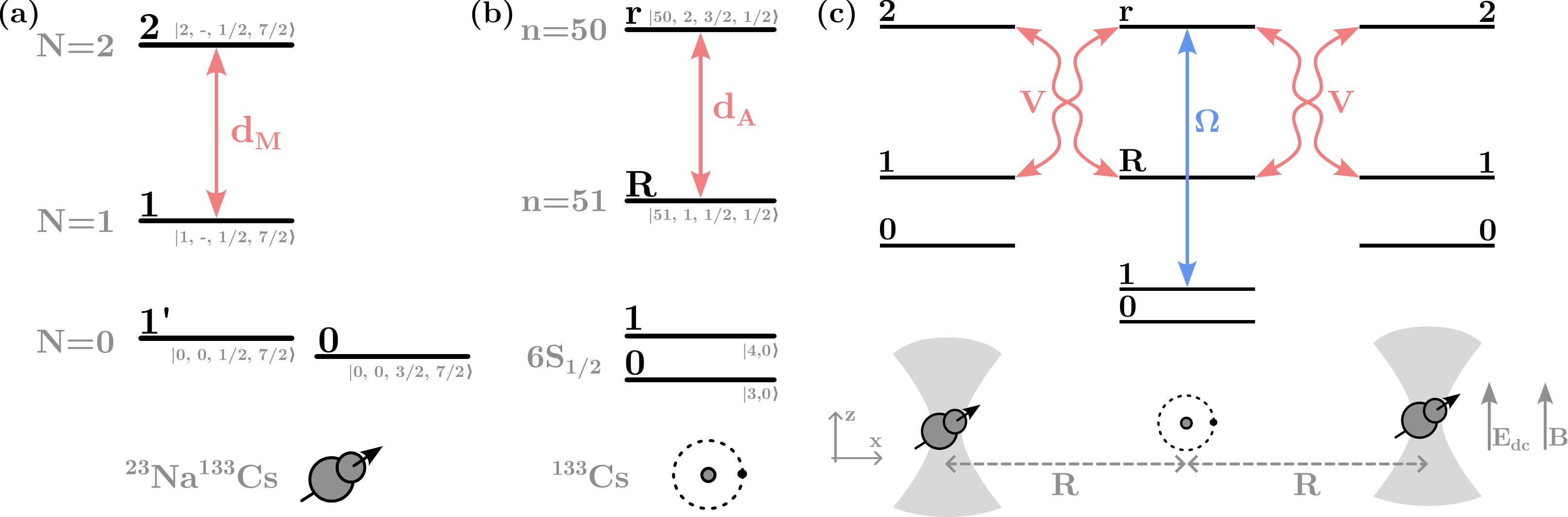}
    \caption{Molecular and atomic level schemes. \textbf{(a)} Relevant internal states of the molecule, labeled according to the notation $\ket{N,m_N,m_1,m_2}$, with $\ket{m_N=-}=(\ket{m_N=1}-\ket{m_N=-1})/\sqrt{2}$. \textbf{(b)}  Relevant internal states of the atom, Rydberg states are labeled with the notation $\ket{n,l,j,m_j}$, while the atomic ground states $6S_{1/2}$ with the hyperfine notation $\ket{F,m_F}$. Labels refer to the zero-field states adiabatically connected to the eigenstates at $B=864.1\,\mathrm{G}$. \textbf{(c)} Level diagram of the protocol, with two molecules and an intermediate atom at distance $R$, driven by a Rabi frequency $\Omega$ and interacting via resonant dipole-dipole interactions $V$.}
    \label{fig:level_scheme}
\end{figure*}

\section{Hybrid platform and general framework}
\label{sec:framework}
The four protocols studied in this work [see Secs.~\ref{sec:spinex}--\ref{sec:3CZZ}] involve different numbers of particles, control fields and target operations. However, they are all realized on the same platform, they rely on the same resonant molecule--atom exchange, and they are subject to the same sources of error. In this section we describe the parts of the model that are common to all of them. In Sec.~\ref{sec:design} we discuss which internal states are needed for a gate between a molecule and an atom, what role each of them plays, and which properties determine their choice, and we summarize the configurations and gates considered in this work. In Sec.~\ref{sec:hamiltonian} we write the model Hamiltonian used for all protocols. In Secs.~\ref{sec:molecule} and~\ref{sec:atom} we describe the molecular and atomic structure of $^{23}$Na$^{133}$Cs and $^{133}$Cs that leads to the specific choice of states, and in Sec.~\ref{sec:dipole-dipole} we compute the resonant and van der Waals interactions between these states, which enter the model Hamiltonian. In Sec.~\ref{sec:errors} we define the error model used throughout the paper. In the following, we set $\hbar=1$.

\subsection{Gate design principles}
\label{sec:design}

The protocols studied in this work are based on the resonant dipolar exchange
\begin{equation}
    |1\rangle_M|r\rangle_A \;\longleftrightarrow\; |2\rangle_M|R\rangle_A
\label{eq:exchange}
\end{equation}
between a rotational transition $\ket{1}_M\leftrightarrow\ket{2}_M$ of the molecule and a Rydberg transition $\ket{r}_A\leftrightarrow\ket{R}_A$ of the atom. The strength of the exchange is $V\propto d_M d_A/R^3$, where $d_M$ and $d_A$ are the transition dipole moments of the molecule and of the atom, respectively, and $R$ is the distance between them. Since the two transitions are resonant, the exchange takes place only when the molecule is in $\ket{1}_M$ and the atom in $\ket{r}_A$. In this case the pair state $\ket{1r}$ is coupled to $\ket{2R}$, and the corresponding eigenstates are shifted by $\pm V$. When the atom is excited to $\ket{r}_A$ while the molecule is in a state without a resonant partner, the pair state is instead shifted only by a weak off-resonant van der Waals interaction.

We consider two geometries: a molecule and an atom at distance $R$, and a linear chain in which the atom is placed midway between two molecules, each at distance $R$ from the atom. The chain is shown in Fig.~\hyperref[fig:level_scheme]{\ref{fig:level_scheme}(c)}, and the molecule--atom pair is obtained by retaining only one of the two molecules. In both cases the particles are aligned along the $x$ axis, perpendicular to the quantization axis $z$. In the chain, the atom is coupled to each molecule by the exchange of Eq.~\eqref{eq:exchange}, while the direct interaction between the two molecules, which are $2R$ apart, is very weak [see Sec.~\ref{sec:hamiltonian}]. The interaction between the molecules is therefore mediated by the atom. The four protocols studied in this work are summarized in Table~\ref{tab:protocols}. They are realized in one of the two geometries, with either a laser or a microwave drive, and they are all based on the exchange of Eq.~\eqref{eq:exchange}.

Besides the states involved in the exchange, each particle needs a  way to switch the interaction on and off, and states in which the qubit is stored while the interaction is off. Moreover, the exchange of Eq.~\eqref{eq:exchange} must be well separated in frequency from all other transitions. For this reason we describe each particle with the four states shown in Fig.~\ref{fig:level_scheme}, which we discuss below.\\



\textit{Molecule.} For each molecule we consider the four states $\{\ket{0}_M, \ket{1'}_M, \ket{1}_M, \ket{2}_M\}$ shown in Fig.~\hyperref[fig:level_scheme]{\ref{fig:level_scheme}(a)}. The qubit is stored in two hyperfine states $\{\ket{0}_M, \ket{1'}_M\}$ of the rotational ground state $N=0$, which have long coherence times~\cite{Park2017, Gregory2021,Burchesky2021,Lin2022,Park2023} and are not resonantly coupled to the atom. Immediately before the entangling operation, a microwave $\pi$ pulse transfers $\ket{1'}_M$ to the state $\ket{1}_M$ of the first rotational manifold $N=1$, which switches on the coupling to the atom, and a second $\pi$ pulse brings it back to $\ket{1'}_M$ at the end of the gate. The pulse durations and fidelities given in Secs.~\ref{sec:spinex}--\ref{sec:3CZZ} refer to the interaction stage only, i.e., they do not include these two shelving pulses. During the gate the molecular qubit is therefore encoded in $\{\ket{0}_M, \ket{1}_M\}$ and $\ket{1'}_M$ is empty, while the state $\ket{2}_M$ of the second rotational manifold $N=2$ is an auxiliary state, which is populated only through the exchange of Eq.~\eqref{eq:exchange}.

The reason for storing the qubit in $N=0$ and using the channel $\ket{1}_M\leftrightarrow\ket{2}_M$ between $N=1$ and $N=2$ is that the transitions starting from $\ket{0}_M$ are then far detuned from the atomic transition. In this way $\ket{0}_M$ is a spectator, which acquires only small van der Waals shifts [see Secs.~\ref{sec:choice_mol_states} and~\ref{sec:dipole-dipole}]. Note that this is not required for the spin exchange [see Sec.~\ref{sec:spinex}].

The states $\ket{1}_M$ and $\ket{2}_M$ must satisfy three requirements: (i) a large transition dipole moment $d_M$, which determines the interaction strength; (ii) spectral isolation from all other transitions that share one of the two states and are driven by the same polarization, which we quantify with the isolation score defined in Sec.~\ref{sec:choice_mol_states}; (iii) $\ket{1}_M$ must be magically trapped, i.e., it must have the same polarizability as the $N=0$ manifold, so that fluctuations of the trap intensity do not produce differential light shifts when the qubit is transferred from $\ket{1'}_M$ to $\ket{1}_M$. The choice of states for NaCs is discussed in Sec.~\ref{sec:choice_mol_states}.\\

\textit{Atom.} For each atom we consider the four states $\{\ket{0}_A, \ket{1}_A, \ket{r}_A, \ket{R}_A\}$ shown in Fig.~\hyperref[fig:level_scheme]{\ref{fig:level_scheme}(b)}. The atomic qubit is encoded in two hyperfine levels $\{\ket{0}_A, \ket{1}_A\}$ of the electronic ground state $6S_{1/2}$. The state $\ket{1}_A$ is coupled to the Rydberg state $\ket{r}_A$ by a laser with Rabi frequency $\Omega(t)$, which switches the interaction on and off on the atomic side, while $\ket{0}_A$ is not coupled to any field and is a spectator of the dynamics.

The Rydberg states $\ket{r}_A$ and $\ket{R}_A$ must satisfy four requirements: (i) a large transition dipole moment $d_A$; (ii) the same polarization as the molecular transition, here $\Delta m_j=0$, so that the exchange is mediated by the $\pi$--$\pi$ component of the dipole--dipole interaction; (iii) a transition frequency close to the molecular one, so that the remaining mismatch can be canceled by a static electric field $E_\mathrm{dc}$, to which the Rydberg levels are much more sensitive than the rotational ones; (iv) long radiative lifetimes. Requirement (i) is the main advantage of the hybrid approach. Since $d_A\sim10^3\,ea_0$ is three orders of magnitude larger than $d_M$, the interaction $V$ is of the order of megahertz at micrometer distances, while direct interactions between molecules are of the order of kilohertz. Requirements (iii) and (iv), however, compete with each other. The frequency of transitions between neighboring Rydberg manifolds scales as $n^{-3}$, so matching the molecular frequency fixes the principal quantum number $n$, and with it the lifetime, which scales approximately as $n^3$. The choice of Rydberg states for $^{133}$Cs is discussed in Sec.~\ref{sec:choice_atomic_states}.

\begin{table*}[t]
    \begin{ruledtabular}
    \begin{tabular}{p{2.1cm}p{1.6cm}p{3.6cm}p{6.0cm}p{1.2cm}p{1.cm}}
    Protocol & Geometry & Drive & Target & Energy unit & Section \\
    \hline
    Spin exchange & $M$--$A$ & microwave, $\ket{r}_A\leftrightarrow\ket{R}_A$ & state transfer $\ket{1r} \to \ket{2R}$ & $V$ & \ref{sec:spinex} \\
    CZ & $M$--$A$ & laser, $\ket{1}_A\leftrightarrow\ket{r}_A$ & CZ between molecule and atom & $\Omega_\mathrm{max}$ & \ref{sec:2CZ} \\
    CZ & $M$--$A$--$M$ & laser, $\ket{1}_A\leftrightarrow\ket{r}_A$ & CZ between molecules, atom as mediator & $\Omega_\mathrm{max}$ & \ref{sec:3CZ} \\
    CZZ & $M$--$A$--$M$ & laser, $\ket{1}_A\leftrightarrow\ket{r}_A$ & CZZ, atom as control, molecules as targets & $\Omega_\mathrm{max}$ & \ref{sec:3CZZ} \\
    \end{tabular}
    \end{ruledtabular}
    \caption{Protocols studied in this work, with their geometry ($M$: molecule, $A$: atom), the drive that is employed, the target unitary, the energy unit and the section in which they are discussed.}
    \label{tab:protocols}
\end{table*}

\subsection{Model Hamiltonian}
\label{sec:hamiltonian}

The total Hamiltonian contains the coupling of the atom to the control field (laser or microwave) and the dipole--dipole interaction between the atom and the molecules, and reads
\begin{equation}
    H(t)=H_\mathrm{L,MW}(t)+\sum_\ell H^{(\ell)}_\mathrm{int},
\end{equation}
with $\ell=1$ for the molecule--atom pair and $\ell=1,2$ for the molecule--atom--molecule chain. The two terms are described below. We use the notation $\ket{ij} \equiv \ket{i}_M \ket{j}_A$ for a molecule--atom pair and $\ket{ijk} \equiv \ket{i}_M \ket{j}_A \ket{k}_M$ for a molecule--atom--molecule chain. The full Hilbert spaces have dimension $4^2=16$ and $4^3=64$, respectively. However, since $\ket{1'}_M$ is empty during the gate, the relevant spaces reduce to dimension $3\times4=12$ and $3\times4\times3=36$.\\

\textit{Drives.} We consider two types of control fields. In the gate protocols of Secs.~\ref{sec:2CZ}--\ref{sec:3CZZ}, a laser drives the atomic transition $\ket{1}_A \leftrightarrow \ket{r}_A$, with Hamiltonian
\begin{equation}
    H_\mathrm{L}(t) = \frac{\Omega(t)}{2} \ket{1}\bra{r}_A + \mathrm{h.c.}
    \label{eq:HL}
\end{equation}
In the spin-exchange protocol of Sec.~\ref{sec:spinex}, a microwave field drives instead the Rydberg transition $\ket{r}_A\leftrightarrow\ket{R}_A$. Since this transition has the same frequency and polarization as $\ket{1}_M\leftrightarrow\ket{2}_M$, the microwave field also drives the molecule, with the much smaller Rabi frequency $\Omega_M=(d_M/d_A)\,\Omega\approx5\times10^{-4}\,\Omega$, and the Hamiltonian reads
\begin{equation}
    H_\mathrm{MW}(t)=\frac{\Omega(t)}{2} \ket{R}\bra{r}_A + \frac{\Omega_M(t)}{2} \ket{1}\bra{2}_M+\mathrm{h.c.}
    \label{eq:HMW}
\end{equation}

\textit{Interactions.} From the dipole--dipole interaction we retain only the resonant exchange of Eq.~\eqref{eq:exchange}, with strength $V(R)=C_3/R^3$ [see Eq.~\eqref{eq:V} and Sec.~\ref{sec:dipole-dipole}], and the off-resonant van der Waals shifts $U_{ij}(R)=C_6^{ij}/R^6$ of the pair states $\ket{ij}$, with $j\in\{r,R\}$ [see Eq.~\eqref{eq:V_vdw(R)}]. For a molecule $\ell=1,2$ at distance $R_\ell$ from the atom, the interaction Hamiltonian then reads
\begin{align}
    H^{(\ell)}_\mathrm{int}={}&V_\ell \big(\ket{1r}\bra{2R}+\mathrm{h.c.}\big)_\ell + \delta\,\ket{2R}\bra{2R}_\ell \nonumber\\
    &+\sum_{i=0,1,2}\;\sum_{j=r,R} U_{ij}(R_\ell)\,\ket{ij}\bra{ij}_\ell ,
\label{eq:Hint}
\end{align}
where $V_\ell=V(R_\ell)$, the subscript $\ell$ indicates that the operators act on molecule $\ell$ and on the atom, and $\delta=(E^M_2+E^A_R)-(E^M_1+E^A_r)$ is the F\"orster defect of the exchange, which is nominally zero.\\

\textit{Energy scales.} The energy scales of the problem are well separated, i.e., $B_\mathrm{rot} \sim \mathrm{GHz} \gg V,\Omega \sim \mathrm{MHz} \gg U_{ij}, \Gamma, \delta \sim \mathrm{kHz}$. The gate dynamics is therefore determined by $V$ and by the maximal Rabi frequency $\Omega_\mathrm{max}$. For reference, two-photon Rabi frequencies to Rydberg states of $\Omega_\mathrm{max}\approx2\pi\times5\,\mathrm{MHz}$ have been demonstrated~\cite{Evered2023}. The van der Waals shifts $U_{ij}$ are small, but they are known and do not fluctuate from shot to shot, so we include them in the Hamiltonian used for the optimization. We do the same for the microwave cross-talk $\Omega_M$. For the molecule--atom--molecule gates, we neglect the direct dipole--dipole interaction between the two molecules, $V_{MM}\propto d_M^2/(2R)^3$. In fact, $V_{MM}/V=d_M/(8d_A)\approx6\times10^{-5}$, which gives $V_{MM}\approx2\pi\times80$~Hz at $R=1~\mu$m. This is about four orders of magnitude smaller than $V$ and $\Omega_\mathrm{max}$, and well below the largest van der Waals shifts $U_{1r}$ and $U_{2R}$. Moreover, $V_{MM}$ acts only when one of the molecules is in $\ket{2}_M$, so over a gate duration $T\approx1~\mu$s it produces a phase of at most $V_{MM}T\approx5\times10^{-4}$, which corresponds to a negligible infidelity of order $10^{-7}$.

\subsection{Molecular physics}
\label{sec:molecule}

In this section we review how the internal structure of the dipolar molecule in a single vibrational state (e.g. the ground state)  of the  ${}^1\Sigma$ electronic ground state is reconstructed. In particular we focus on the ${}^{23}$Na${}^{133}$Cs molecule. The total Hamiltonian reads as follows \cite{Blackmore2023}
\begin{equation}
    H_{\rm mol} = H_{\rm rot} + H_{\rm hf}  + H_{\rm ac} + H_{\rm dc} + H_{\rm z},
\end{equation}
with $H_{\rm rot}$ the rotational Hamiltonian, $H_{\rm hf}$ the hyperfine Hamiltonian, $H_{\rm ac}$ the Hamiltonian describing the interaction with an external ac electric field (e.g. light trap), $H_{\rm dc}$ the Hamiltonian describing the interaction with an external dc electric field (e.g. the field used to induce resonant interactions with the Rydberg atom), and $H_{\rm z}$ the Zeeman Hamiltonian describing the interaction with an external magnetic field (e.g. the one used to induce Feshbach resonance for magnetoassociation). Each term is described in more detail in the following sections.

\subsubsection{Rotational Hamiltonian}

The rotation of the diatomic molecule is described using a rigid rotor model, and in terms of the rotational angular momentum operator $\mathbf{N}$, the Hamiltonian reads
\begin{equation}
    H_{\rm rot} = B_{\rm rot} \mathbf{N}^2,\label{eq:Rot}
\end{equation}
where $B_{\rm rot}$ is the rotational constant, that for NaCs is $B_{\rm rot}^{\rm (NaCs)} = 2\pi\times 1.735\,{\rm GHz}$. The eigenstates of Eq.~\eqref{eq:Rot} are labeled by the rotational angular momentum quantum number $N=0,1,\dots$, and its projection $m_N=-N,-N+1,\dots,N-1,N$ onto the quantization axis, defined by the magnetic field, that in our coordinate frame corresponds to the $z$ axis. The corresponding eigenvalues are $H_{\rm rot}\ket{N,m_N}=E_N\ket{N,m_N}$, with $E_N=B_{\rm rot}N(N+1)$.
In the following we are interested in the manifolds in $N\leq N_{\rm max}=2$.

\subsubsection{Hyperfine Hamiltonian}

The hyperfine Hamiltonian $H_{\rm hf}$ describes interactions between the angular momentum of the two nuclei $\mathbf{I}_j$ (with $j=1,2$), and between each nucleus and the rotational angular momentum of the molecule $\mathbf{N}$. It reads
\begin{equation}
    H_{\rm hf} = H_{\rm quad} + H_{\rm spin-rot} + H_{\rm spin-spin}.
\end{equation}
Here, $H_{\rm quad}$ is the quadrupole interaction term representing the interaction between the nuclear electric quadrupole $\mathbf{Q}_j$ of the $j$th nucleus with the electric field gradient $\mathbf{q}_j$ due to the charge distribution
\begin{equation*}
    H_{\rm quad}=\sum_{j=1,2}e\mathbf{Q}_j \cdot \mathbf{q}_j.
\end{equation*}The term $H_{\rm spin-rot}$ is the spin-rotation interaction representing the coupling between the nuclear magnetic dipole moment $g_j\mu_N\mathbf{I}_j$ and the magnetic field of a rotating molecule $\propto\mathbf{N}$. It  reads
\begin{equation}
    H_{\rm spin-rot} = \sum_{j=1,2} c_j \mathbf{N} \cdot \mathbf{I}_j 
\end{equation}
Finally, $H_{\rm spin-spin}$ is the spin-spin interaction term representing the direct nuclear spin-spin interaction, i.e. the coupling between the nuclear magnetic moment of one nucleus and the magnetic field of the other nucleus. It reads
\begin{equation}
    H_{\rm spin-spin} = c_3 \mathbf{I}_1 \cdot \mathbf{T} \cdot \mathbf{I}_2 + c_4 \mathbf{I}_1 \cdot \mathbf{I}_2
\end{equation}
We note that one should in general consider also the interaction between the angular momentum of the two nuclei $\mathbf{I}_j$ and the electron spin magnetic field. However, this term vanishes for ${}^1\Sigma$ molecules with total electronic spin number $S=0$.

\subsubsection{ac field Hamiltonian}
\label{sec:ac_field_Hamiltonian}

The interaction of the molecule with an external off-resonant optical field with electric field $\mathbf{E}_{\rm ac}$ reads
\begin{equation}
    \label{eq:H_ac}
    H_{\rm ac} = -\frac{1}{4} \mathbf{E}_{\rm ac} \cdot \mathbf{\alpha} \cdot \mathbf{E}_{\rm ac},
\end{equation}
where $\mathbf{\alpha}$ is the polarizability tensor of the molecule, which depends on the wavelength of the light. The electric field is related to the intensity of the laser by $I_{\rm ac}=\epsilon_0c|\mathbf{E}_{\rm ac}|^2/2$, and in this work we use $I_{\rm ac}=85.4\,\mathrm{kW/cm^2}$.

In the molecular frame, the polarizability tensor of a linear molecule is diagonal, $\mathbf{\alpha}=\text{diag}[\alpha_\perp,\alpha_\perp,\alpha_\parallel]$, where $\alpha_\perp$ and $\alpha_\parallel$ are the polarizabilities perpendicular and parallel to the molecular axis, respectively. Equivalently, one can use the isotropic and anisotropic polarizabilities $\alpha_0=(\alpha_\parallel+2\alpha_\perp)/3$ and $\alpha_2=2(\alpha_\parallel-\alpha_\perp)/3$. For NaCs at $1064\,\mathrm{nm}$, $\alpha_0^{\rm(NaCs)}=2\pi\times41\,\mathrm{kHz/(kW/cm^2)}$ and $\alpha_2^{\rm(NaCs)}=2\pi\times40\,\mathrm{kHz/(kW/cm^2)}$~\cite{Zhang2024}.

The Hamiltonian of Eq.~\eqref{eq:H_ac} shifts the energy of the molecular states by an amount proportional to $I_{\rm ac}$, i.e., it produces a Stark shift, which is used to trap molecules in optical tweezers. Since the intensity of the beam is largest at its center, the light shift depends on the position of the molecule, and the resulting potential pulls the molecule towards the intensity maximum, where it is trapped.

Fluctuations of the laser intensity change the Stark shifts of the molecular states. 
Because molecules have anisotropic polarizability, different rotational states are shifted differently, and fluctuations of their energy differences lead to decoherence. The differential polarizability between the rotational ground state $N=0$ and the first rotational manifold $N=1$ can be canceled by trapping light with the magic elliptical polarization $\chi=\arccos(1/3)/2$~\cite{Rosenband2018}, i.e., $\mathbf{E}_{\rm ac}=\hat{\varepsilon}E_{\rm ac}$ with $\hat{\varepsilon}=\hat{x}\cos\chi + i\hat{y}\sin\chi$. This polarization couples states with different $m_N$, so the eigenstates are in general superpositions of several $m_N$. In particular, in the notation $\ket{N,m_N}$, at $\chi=\arccos(1/3)/2$ the state $(\ket{1,1}-\ket{1,-1})/\sqrt{2}$ has no differential light shift with respect to the ground state $\ket{0,0}$~\cite{Rosenband2018}. We therefore store the qubit states $\ket{0}_M$ and $\ket{1'}_M$ in $N=0$, and use the state $(\ket{1,1}-\ket{1,-1})/\sqrt{2}$ for the qubit state $\ket{1}_M$. In this way, the infidelity due to intensity fluctuations of the trapping beam is strongly reduced.

For the same value of $\chi$, the differential polarizability between $N=0$ and one state of the second rotational manifold $N=2$, namely $(\ket{2,1}+\ket{2,-1})/\sqrt{2}$, also vanishes. However, this state cannot be used as $\ket{2}_M$, since it is symmetric while $\ket{1}_M$ is antisymmetric, and the dipole coupling between them is zero. Among the eigenstates of the differential polarizability in $N=2$, the antisymmetric state $(\ket{2,1}-\ket{2,-1})/\sqrt{2}$, which is coupled to $\ket{1}_M$ by a large $\pi$ transition dipole moment, has the smallest differential light shift with respect to the ground state, $\Delta E=I_{\rm ac}\alpha_2/7$.

\subsubsection{dc field Hamiltonian}

Static electric fields couple to the rotation of the molecule through its electric dipole moment, and, if strong enough, they can be used to orient the molecule in the laboratory frame. The coupling between the static electric field $\mathbf{E}_{\rm dc}$ and the molecular electric dipole moment is described by the Hamiltonian
\begin{equation}
    H_{\rm dc} = - \mathbf{E}_{\rm dc}\cdot \mathbf{d}_M,
\end{equation}
where $\mathbf{d}_M=d_0\hat{n}$ is the dipole moment in the molecular frame, with $d_0\approx4.6\,\mathrm{D}\approx1.8\,ea_0$ for NaCs in its vibronic ground state \cite{Stevenson2023}.
In this work we consider electric fields along the quantization axis, $\mathbf{E}_{\rm dc}=E_{\rm dc}\hat{z}$, with amplitude $\sim30\,\mathrm{V/m}$. Since the rotational states $\ket{N,m_N}$ have definite parity, the diagonal matrix elements of $H_{\rm dc}$ vanish, and the energy shifts appear only at second order. They come from the coupling of $\ket{N,m_N}$ to $\ket{N\pm1,m_N}$, which has strength $\sim d_0E_{\rm dc}$ and detuning of the order of $B_{\rm rot}$. Since $B_{\rm rot}\sim\mathrm{GHz}$ while $d_0E_{\rm dc}\sim\mathrm{MHz}$, the energy shifts are of the order of $(d_0E_{\rm dc})^2/B_{\rm rot}\sim100\,\mathrm{Hz}$, i.e., much smaller than all the other energy differences of the problem. The Rydberg states, on the other hand, are much more sensitive to electric fields, and thus we use the static field mainly to tune the Rydberg transition into resonance with the rotational one.


\subsubsection{Zeeman Hamiltonian}

The interaction with an external  magnetic field $\mathbf{B}$ is described by the Hamiltonian
\begin{equation}
    H_{\rm z} = -g_{\rm rot} \mu_N \mathbf{N} \cdot \mathbf{B} - \sum_{j=1,2} g_j (1-\sigma_j) \mu_N \mathbf{I}_j\cdot \mathbf{B}
\end{equation}
where $g_{\rm rot}$ is the rotational $g$-factor (which we set to zero for NaCs), $\mu_N$ the nuclear magneton, while $g_j$, $\sigma_j$ and $\mathbf{I}_j$  the $g$-factor, the isotropic shielding factor and the spin of the $j$th nucleus \cite{Aldegunde2017}.

In our work we assume strong magnetic fields $B=864.1\,\mathrm{G}$, therefore the quantum numbers of the uncoupled hyperfine basis $\ket{I_1,m_1,I_2,m_2}$ become good quantum numbers to represent the eigenenergies.

\subsubsection{Choice of molecular states}
\label{sec:choice_mol_states}

The protocols proposed in the main text use four molecular states $\{\ket{0}_M,\ket{1'}_M,\ket{1}_M,\ket{2}_M\}$, which belong to the rotational ground state and to the first two excited rotational manifolds [see Fig.~\hyperref[fig:level_scheme]{\ref{fig:level_scheme}(a)}]. The specific hyperfine states are chosen as follows.

We first select the pair of molecular states $\ket{1}_M$, $\ket{2}_M$ that undergoes the resonant dipolar exchange with the Rydberg pair of the atom. Following Sec.~\ref{sec:design}, we consider all transitions $\ket{i}\leftrightarrow\ket{j}$ from the $N=1$ to the $N=2$ rotational manifold, computed at the experimental fields described above, and for each of them we compute the frequency $f_{ij}$ and the dipole moment $d_{ij}^q=\bra{j}d^{q}_M\ket{i}$ for each polarization $q=0,\pm1$. A transition $\ket{i}\leftrightarrow\ket{j}$ can be perturbed by the transitions $\ket{i}\leftrightarrow\ket{j'}$ ($j'\neq j$) and $\ket{i'}\leftrightarrow\ket{j}$ ($i'\neq i$), which share one state with it and are driven by the same polarization $q$, and which can cause unwanted energy shifts or leakage out of the computational subspace. Such a competing transition is harmful when its dipole moment $d_{i'j'}^q$ is large and its detuning $\Delta_{i'j'}^{ij}=|f_{i'j'}-f_{ij}|$ from the selected transition is small. We thus define the {\it isolation score} of transition $\ket{i}\leftrightarrow\ket{j}$ with polarization $q$ as
\begin{equation}
    \mathcal{I}_{ij}^q = \left[\max_{(i',j')}\left(\frac{|d_{i'j'}^q|}{|d_{ij}^q|}\,
    \frac{1}{\Delta_{i'j'}^{ij}}\right)\right]^{-1},
\end{equation}
where the maximum runs over competing transitions within $70$~MHz of $f_{ij}$. Among all $i\in\{N=1\}$, $j\in\{N=2\}$ and $q=0,\pm1$, we choose the transition with the largest isolation score, i.e., the one best isolated from the competing transitions. For NaCs and the experimental parameters described above, this is a $\pi$ ($q=0$) transition between
\begin{align}
    \nonumber
    \ket{1}_M \simeq& \frac{\ket{N=1,m_N=1}-\ket{N=1,m_N=-1}}{\sqrt{2}}\\
    \label{eq:states_1}
    &\otimes\ket{m_1=1/2,m_2=7/2},\\
    \nonumber
    \ket{2}_M \simeq& \frac{\ket{N=2,m_N=1}-\ket{N=2,m_N=-1}}{\sqrt{2}}\\
    \label{eq:states_2}
    &\otimes\ket{m_1=1/2,m_2=7/2},
\end{align}
with transition dipole moment $d_M=|d_{12}^0|\simeq0.45\,d_0=d_0/\sqrt{5}\approx0.8\,ea_0$. Its isolation score is about five times larger than that of the best $\sigma^\pm$ transition. For this reason the Rydberg pair $\ket{r}_A\leftrightarrow\ket{R}_A$ is also chosen with $\Delta m_j=0$, so that the resonant exchange is mediated by the $\pi$--$\pi$ component of the dipole-dipole interaction. The symbol $\simeq$ in Eqs.~\eqref{eq:states_1} and~\eqref{eq:states_2} indicates that the eigenstates $\ket{1}_M$ and $\ket{2}_M$ are not exactly described by these quantum numbers, since they contain a small admixture of other states. However, at the magnetic field used here their purity is larger than $0.998$.

We note that, for the polarization $\chi=\arccos(1/3)/2$ [see Sec.~\ref{sec:ac_field_Hamiltonian}], the state $\ket{1}_M$ is magically trapped, i.e., it has the same polarizability as the ground-state manifold, and it is not affected by decoherence from intensity fluctuations of the trapping laser. This is not the case for $\ket{2}_M$, which cannot be made magic at the same time. Intensity fluctuations therefore shift its energy, which leads to decoherence and to an additional F\"orster defect in the exchange with the atom [see Sec.~\ref{sec:errors}].

The molecular qubit states $\ket{0}_M$ and $\ket{1'}_M$, both in the rotational ground-state manifold $N=0$, are chosen to make the $\pi$ pulses $\ket{1'}_M \leftrightarrow \ket{1}_M$ at the beginning and at the end of the entangling gate efficient. We choose as $\ket{1'}$ the state with the largest transition dipole moment to $\ket{1}_M$, i.e., the hyperfine state with the same nuclear quantum numbers, and as $\ket{0}_M$ a state with a small transition dipole moment to $\ket{1}_M$, so that it is not perturbed by these $\pi$ pulses. This gives
\begin{align}
    \ket{0}_M &\simeq \ket{N=0,m_N=0,m_1=3/2,m_2=7/2},\\
    \ket{1'}_M &\simeq \ket{N=0,m_N=0,m_1=1/2,m_2=7/2}.
\end{align}

Finally, we comment on the choice of the rotational manifolds. We use the channel $\ket{1}_M\leftrightarrow\ket{2}_M$ between $N=1$ and $N=2$, and store the qubit in $N=0$. All the dipole-allowed transitions from $\ket{0}_M$ lead to the $N=1$ manifold, with frequencies close to $2B_\mathrm{rot}$. They are therefore detuned by about $2B_\mathrm{rot}\approx2\pi\times3.5$~GHz from the atomic transition $\ket{r}_A\leftrightarrow\ket{R}_A$, which is tuned to $4B_\mathrm{rot}$, i.e., to the frequency between the $N=1$ and $N=2$ manifolds. As a result, $\ket{0}_M$ acquires only small van der Waals shifts. If instead the channel $\ket{1}_M\leftrightarrow\ket{2}_M$ were formed by states of the $N=0$ and $N=1$ manifolds, $\ket{0}_M$ would also be dipole coupled to states in $N=1$, with transition frequencies that differ from the channel frequency only by the hyperfine and Zeeman structure. This detuning is much smaller than the megahertz scale of the atom--molecule interaction, so $\ket{0}_M$ would undergo a nearly resonant exchange with the atom and would no longer be a spectator. Note that this argument does not apply to the spin exchange, which involves only the channel states [see Sec. \ref{sec:spinex}], and for which we also consider a channel between $N=0$ and $N=1$ [see Sec.~\ref{sec:spinex_performance}].

\subsection{Atomic physics}
\label{sec:atom}
In this section we describe how we compute the Rydberg levels of an alkali atom, here $^{133}$Cs, and how we choose the pair of Rydberg states $\ket{r}_A$, $\ket{R}_A$.
The Hamiltonian of the valence electron reads
\begin{equation}
  H_{\rm atom}= H_0 + H_{\rm dc} + H_{\rm z} + H_{\rm dia},
  \label{eq:Hat}
\end{equation}
where $H_0$ is the field-free Hamiltonian, $H_{\rm dc}$ describes the interaction with an external static electric field, and $H_{\rm z}$ and $H_{\rm dia}$ are the paramagnetic (linear) and diamagnetic Zeeman Hamiltonians, which describe the interaction with a strong magnetic field, here $\mathbf{B}=B\hat z$.

We write all terms in the fine-structure basis $\ket{n,l,j,m_j}$, where $n$ is the principal quantum number, $l$ the orbital angular momentum quantum number, $j$ the total angular momentum quantum number and $m_j$ its projection onto the quantization axis. The total angular momentum is $\mathbf{j}=\mathbf{l}+\mathbf{s}$, with $\mathbf{l}$ the orbital angular momentum and $\mathbf{s}$ the electron spin.

We neglect the hyperfine structure of the Rydberg levels, since for the $nP$ and $nD$ states used here ($n\sim50$--$70$) it is a few tens of kHz or less, and it is not resolved by the Rydberg excitation lasers, whose Rabi frequencies are typically of the order of MHz. We also neglect the light shift of the atomic tweezer, since the tweezer is switched off during the Rydberg excitation pulses, i.e., for the whole duration of the gate.




\subsubsection{Field-free Hamiltonian}

For an alkali atom the Rydberg energies are hydrogen-like, and the effect of the ionic core is described by a quantum defect $\delta_{lj}(n)$. The eigenstates of the field-free Hamiltonian satisfy $H_0\ket{n,l,j,m_j}=E_{nlj} \ket{n,l,j,m_j}$, with
\begin{equation}
  E_{nlj}=-\frac{\mathrm{Ry}}{\left[n-\delta_{lj}(n)\right]^2},
  \label{eq:H0at}
\end{equation}
where $\mathrm{Ry}$ is the Rydberg constant corrected for the reduced mass, and $\delta_{lj}(n)=\delta_0+\delta_2/(n-\delta_0)^2+\dots$ is given by the Rydberg--Ritz formula, with the measured coefficients for Cs implemented in ARC~\cite{Sibalic2017, Robertson2021}. The quantum defects are large for $l\le2$ and depend on $j$, which gives rise to the fine-structure splitting. In this work, we compute the energies, the radial wavefunctions and the matrix elements with ARC~\cite{Sibalic2017, Robertson2021}.

 
\subsubsection{dc field Hamiltonian}

The valence electron has charge $-e$ and dipole moment $\mathbf{d}_A=-e\mathbf{r}$, and its coupling to the static field, here along the $z$ axis, $\mathbf{E}_{\rm dc}=E_{\rm dc}\hat z$, reads
\begin{equation}
  H_{\rm dc}=-\mathbf{E}_{\rm dc}\cdot\mathbf{d}_A=eE_{\rm dc}\,z,
  \label{eq:Hdcat}
\end{equation}
where $d^0_A=-ez$ is the $\pi$ component of the dipole moment, which couples states with $\Delta l=\pm1$ and $\Delta m_j=0$.
Compared with the molecule, the dipole moments between neighboring Rydberg states are large, $\bra{r}d^0_A\ket{R}\sim 10^3\,ea_0$, so that fields of a few tens of V/m shift the Rydberg levels by tens of MHz. In the following, we use this large polarizability to tune the atomic transition $\ket{r}_A\leftrightarrow\ket{R}_A$ into resonance with the molecular transition $\ket{1}_M\leftrightarrow\ket{2}_M$.
 
 
\subsubsection{Zeeman Hamiltonian}

A magnetic field $\mathbf{B}=B\hat{z}$ couples to the orbital angular momentum $\mathbf{L}$ and to the spin $\mathbf{S}$ of the valence electron, which produces an energy shift linear in $B$. This paramagnetic coupling is described by the Zeeman Hamiltonian
\begin{equation}
  H_{\rm z}=\mu_B B\left(L_z+g_sS_z\right),
  \label{eq:HZat}
\end{equation}
where $\mu_B=e/(2m_e)$ is the Bohr magneton, with $e$ the elementary charge and $m_e$ the electron mass, $g_s\approx2$ is the electron spin $g$-factor, and $L_z$ and $S_z$ are the orbital and spin angular momentum operators along the $z$ axis.
 

\subsubsection{Diamagnetic Hamiltonian}
 
In addition to the linear term in Eq. \eqref{eq:HZat}, the coupling of a magnetic field $\mathbf{B}=B\hat{z}$ with the electron's orbital motion produces also a quadratic energy shift described by the diamagnetic Hamiltonian 
\begin{equation}
  H_{\rm dia}=\frac{e^2B^2}{8m_e}\left(x^2+y^2\right)=\frac{e^2B^2}{8m_e}r^2\sin^2\theta,
  \label{eq:Hdia}
\end{equation}
where the first expression is in the cartesian coordinates $(x,y,z)$, while the second in the spherical coordinates $(r,\theta,\phi)$. The diamagnetic term becomes particularly relevant for Rydberg states, where the principal quantum number $n$ is large, since the distance from the nucleus of a Rydberg electron goes like $r\sim n^2a_0$, with $a_0$ the Bohr radius, especially for strong magnetic fields as the one considered in this work.

\subsubsection{Atomic qubit states}

The atomic qubit is encoded in two hyperfine levels $\{\ket{0}_A, \ket{1}_A\}$ of the electronic ground state $6S_{1/2}$. At $B=864.1\,\mathrm{G}$ the clock pair $\ket{F{=}4,m_F{=}0}\leftrightarrow\ket{F{=}3,m_F{=}0}$ becomes sensitive to the magnetic field, while other pairs are much less sensitive. For a field stability at the $\sim 5\,\mathrm{mG}$ level, the resulting error is negligible ($\sim10^{-4}$) on the microsecond timescale of the gates studied here. The state $\ket{1}_A$ is coupled to the Rydberg state $\ket{r}_A$ by a laser with Rabi frequency $\Omega(t)$, while $\ket{0}_A$ is not coupled to any field.


\subsubsection{Choice of the Rydberg states}
\label{sec:choice_atomic_states}

Once the molecular states $\ket{1}_M$ and $\ket{2}_M$ are chosen, we can determine the most convenient pair of Rydberg states. Following Sec.~\ref{sec:design}, the pair $\{\ket{r}_A,\ket{R}_A\}$ must have a large transition dipole moment $d_A$, the same polarization as the molecular transition, here $\Delta m_j=0$, a transition frequency close to the molecular one, $4B_\mathrm{rot}\simeq2\pi\times6.9\,\mathrm{GHz}$, so that the remaining mismatch can be canceled by a static electric field $E_\mathrm{dc}$, and long radiative lifetimes. We first look for pairs of states with principal quantum number $n\in[35,60]$, a large dipole moment $d_A$, and an energy gap close to that of the molecular pair. In this work we select the states
\begin{align}
    \label{eq:state_r}
    \ket{r}_A & = \ket{n=50,l=2,j=3/2,m_j=1/2},\\
    \label{eq:state_R}
    \ket{R}_A & = \ket{n=51,l=1,j=1/2,m_j=1/2},
\end{align}
where the labels refer to the zero-field states that are adiabatically connected to the eigenstates at $B=864.1\,\mathrm{G}$. At zero electric field the energy gaps of the atomic and molecular pairs do not coincide exactly, and we bring them into resonance with a static electric field $E_{\rm dc}$. This field shifts both the molecular and the atomic states, but the polarizability of the Rydberg states is much larger than that of the rotational states, so that by changing $E_{\rm dc}$ we essentially tune the atomic energy gap into resonance with the molecular one. Resonance is reached for $E_{\rm dc}=33\,\mathrm{V/m}$, where the transition dipole moment of the atomic pair is $d_A=1573.4\,ea_0$.

At $B=864.1\,\mathrm{G}$ the Zeeman energy $\mu_B B\approx2\pi\times1.2\,\mathrm{GHz}$ is comparable to or larger than the fine-structure splittings of the $nP$ and $nD$ levels at $n\approx50$, so $j$ is not a good quantum number. However, since $\mathbf{B}$ and $\mathbf{E}_{\rm dc}$ are both along $z$, $m_j$ remains a good quantum number, and we label each state by the zero-field state $\ket{nL_j,m_j}$ to which it is adiabatically connected. All energies and dipole moments, including $d_A$, are obtained by diagonalizing the full atomic Hamiltonian of Eq.~\eqref{eq:Hat}. A molecular pair with a lower transition frequency would be resonant with Rydberg states of larger $n$, which have longer lifetimes, as discussed in Sec.~\ref{sec:spinex_performance}. 

\subsubsection{Spontaneous emission}
\label{sec:atom_decay}

The Rydberg states have a finite lifetime, which is limited by spontaneous emission and, at room temperature, by transitions induced by black-body radiation. At $T_{\rm temp}=300\,\mathrm{K}$, the total decay rates of the states of Eqs.~\eqref{eq:state_r} and~\eqref{eq:state_R} are $\Gamma_r=2\pi\times3.39\,\mathrm{kHz}$ and $\Gamma_R=2\pi\times1.49\,\mathrm{kHz}$, respectively. The treatment of the decay in our simulations is described in Sec.~\ref{sec:errors}.


\subsection{Dipole-dipole interaction}
\label{sec:dipole-dipole}
In this section we discuss the dipole-dipole interaction, which gives rise to the resonant spin exchange and to the van der Waals interactions.

\subsubsection{Resonant interaction}

The dipole–dipole interaction $V_{\rm dd}(\mathbf{R})$ between two particles with dipoles $\mathbf{d}_\alpha$ ($\alpha = A, M$), separated by the vector $\mathbf{R}=R\hat{R}$, reads \cite{Chomaz2023, Emperauger2025}
\begin{equation}
    \label{eq:V_dd}
    V_{\rm dd}(\mathbf{R}) = \frac{\mathbf{d}_A \cdot \mathbf{d}_M - 3(\mathbf{d}_A \cdot \hat{R})(\mathbf{d}_M \cdot \hat{R})}{4\pi\epsilon_0R^3}.
\end{equation}
When the dipole operators are written in terms of their spherical components $d^{0}_\alpha$ and $d^{\pm1}_\alpha$, Eq.~\eqref{eq:V_dd} separates into terms that change the projections $m$ of the two particles by fixed amounts, with angular prefactors that depend on the orientation of $\mathbf{R}$ with respect to the quantization axis~\cite{Wall2015, Chomaz2023}. In particular, the term that couples two $\pi$ transitions is proportional to $d^0_Ad^0_M(1-3\cos^2\theta)$, with $\theta$ the angle between $\mathbf{R}$ and the $z$ axis.

As discussed in Sec.~\ref{sec:choice_mol_states}, the molecular states $\ket{1}_M$ and $\ket{2}_M$ are coupled by a $\pi$ transition dipole moment $d^0_M$, and the Rydberg states $\ket{R}_A$ and $\ket{r}_A$ are chosen to be coupled by a transition dipole moment $d^0_A$ with the same polarization [see Sec.~\ref{sec:choice_atomic_states}]. Within the relevant states, the only nonvanishing transition dipole moments are therefore
\begin{align}
    \bra{1} d^{0}_M \ket{2} = \bra{2} d^{0}_M \ket{1} \equiv d_M,\\
    \bra{r} d^{0}_A \ket{R} = \bra{R} d^{0}_A \ket{r} \equiv d_A,
\end{align}
and the dipole--dipole interaction contains a single resonant term, i.e., the exchange of Eq.~\eqref{eq:exchange}. For the states of ${}^{23}$Na${}^{133}$Cs and ${}^{133}$Cs chosen above, $d_M=0.8\,ea_0$ and $d_A=1573.4\,ea_0$, and the strength of the resonant exchange is
\begin{align}
    \label{eq:V(R)}
    V(\mathbf{R}) & = \bra{1r} V_{\rm dd}(\mathbf{R}) \ket{2R}\\
    & = \bra{2R} V_{\rm dd}(\mathbf{R}) \ket{1r}\\
    & = \frac{d_Ad_M(1-3\cos^2\theta)}{4\pi\epsilon_0R^3} .
\end{align}
In this work the quantization axis $z$ is defined by the magnetic field and is along the tweezer axis, while the particles are placed along $x$ [see Fig.~\hyperref[fig:level_scheme]{\ref{fig:level_scheme}(c)}]. The vector $\mathbf{R}$ is therefore perpendicular to the quantization axis, i.e., $\theta = \pi/2$, and
\begin{equation}
    V(R) = \frac{C_3}{R^3}
    \label{eq:V}
\end{equation}
with $C_3 = d_Ad_M/(4\pi\epsilon_0)$ the dispersion coefficient of the dipole-dipole interaction.
For the atomic and molecular states discussed above we obtain
\begin{equation}
    C_3=2\pi\times1.241\,\mathrm{MHz\,\mu m^3},
\end{equation}
which gives interaction strengths $V=2\pi\times(1.24$--$9.9)\,\mathrm{MHz}$ for interparticle distances $R=1$--$0.5~\mathrm{\mu m}$.

\subsubsection{van der Waals interactions}

Besides the resonant exchange $\ket{1r}\leftrightarrow\ket{2R}$ discussed above, the dipole-dipole interaction $V_{\rm dd}$ of Eq.~\eqref{eq:V_dd} also couples the pair states to off-resonant states, which leads to energy shifts, i.e., the van der Waals (vdW) interactions $V_{\rm vdW}(\mathbf{R})$. In second-order perturbation theory, the vdW shift of the pair state $\ket{m,a}$, with $m$ a molecular and $a$ an atomic state, reads
\begin{equation}
    \label{eq:V_vdw_perturbative}
    V_{\rm vdW}^{ma}(\mathbf{R}) = \sum_{m',a'} \frac{\left|\bra{m'a'} V_{\rm dd}(\mathbf{R}) \ket{ma} \right|^2}{\Delta_{m'a'}^{ma}},
\end{equation}
where $\Delta_{m'a'}^{ma}=E_{ma}-E_{m'a'}$ is the detuning between the pair states, with $E_{ma}$ the energy of $\ket{ma}$, and the sum runs over all Rydberg states $a'$ and molecular states $m'$ with sufficiently small detuning $\Delta_{m'a'}^{ma}$. As for the resonant exchange, we take $\theta=\pi/2$, and the vdW interaction can be written in terms of the dispersion coefficient $C_6^{ma}$ as
\begin{equation}
    \label{eq:V_vdw(R)}
    V_{\rm vdW}^{ma}(R) = \frac{C_6^{ma}}{R^6}.
\end{equation}
In the following we denote the vdW shifts of the pair states $\ket{ij}$, with $j\in\{r,R\}$, by $U_{ij}(R)=V_{\rm vdW}^{ij}(R)=C_6^{ij}/R^6$.
When computing $C^{1r}_6$, the state $\ket{2R}$ must be excluded from the sum in Eq.~\eqref{eq:V_vdw_perturbative}, since it is resonant with $\ket{1r}$ and would make the sum diverge. Its coupling to $\ket{1r}$ is already included exactly in the resonant exchange. The same holds for $\ket{1r}$ when computing $C^{2R}_6$.
For the states of ${}^{23}$Na${}^{133}$Cs and ${}^{133}$Cs discussed above, we obtain the dispersion coefficients $C_6^{0r,0R,1r,1R,2r,2R}=2\pi\times(0.8, -0.7, 4.4, 0.1,-0.1, 3.8)\,\mathrm{kHz\,\mu m^6}$.\\

Rydberg blockade due to the charge-dipole interaction between a neutral atom and a polar molecule was observed in Ref.~\cite{Guttridge2023}. However, in this work we consider distances of the order $R\sim1\,\mathrm{\mu m}$ and in this regime the charge-dipole term is a small perturbation compared with the resonant dipole-dipole exchange and the vdW shifts, therefore we neglect it. See Appendix~\ref{app:charge-dipole} for more details. In principle, it could also be included, and the Rydberg excitation lasers could be detuned to compensate for the energy shifts it produces.

\subsection{Error model}
\label{sec:errors}

The main sources of error in current experiments are the relative motion of the atom and the molecule, the decay of the Rydberg states, and imperfections of the F\"orster resonance condition~\cite{Holland2023, Bao2023, Picard2025, Ruttley2026}.

\paragraph{Motion.} The dominant coherent error is the fluctuation of the interparticle distance, which is due to the finite temperature of the particles in their traps and to the finite spatial spread of the motional ground state. Since the motion is slow on the timescale of the gate, we treat it as quasi-static, i.e., in each experimental shot the interaction takes the value $V(1+\delta V)$, with $\delta V$ constant during the pulse. Since $V=C_3/R^3$, to first order in the displacement $\Delta R$ the relative variation of the interaction strength is
\begin{equation}
    \label{eq:deltaV_deltaR}
    \delta V\simeq-3\,\frac{\Delta R}{R}.
\end{equation}
Here $\Delta R=x_A-x_M$, where $x_{A}$ and $x_{M}$ are the positions of the atom and of the molecule along the interparticle axis $x$, measured from the centers of their optical traps. For a particle of mass $m$ in a harmonic trap of frequency $\omega$ at temperature $T_{\rm th}$, the position and velocity distributions are Gaussian, with zero mean and widths~\cite{Bergonzoni2026}
\begin{align}
    \label{eq:sigma_x}
    \sigma_{x} &= \sqrt{\frac{1}{2m\omega}\coth\left(\frac{\omega}{2T_{\rm th}}\right)},\\
    \label{eq:sigma_v}
    \sigma_{v} &= \sqrt{\frac{\omega}{2m}\coth\left(\frac{\omega}{2T_{\rm th}}\right)},
\end{align}
which include both the thermal spread and the zero-point spread of the motional ground state. Here we use units where $\hbar=k_B=1$. For trap frequencies $\omega_{A}=\omega_{M}=2\pi\times100\,$kHz and $T_{\rm th}=3\,\mu$K, Eqs.~\eqref{eq:sigma_x}--\eqref{eq:sigma_v} give $\sigma_{x_M}=22.1\,$nm for the NaCs molecules, and $\sigma_{x_A}=23.9\,$nm and $\sigma_{v_A}=15.0\,$mm/s for the Cs atom. The molecules remain trapped during the pulse, while the atom moves freely once its tweezer is switched off at the start of the pulse. Since the motion is slow compared with the gate dynamics, we freeze the positions at mid-pulse. Assuming that the positions of the atom and of the molecule are uncorrelated, the width of the $\Delta R$ distribution is then
\begin{equation}
    \label{eq:sigma_R^2}
    \sigma_R^2(T)=\sigma_{x_M}^2+\sigma_{x_A}^2+\left(\sigma_{v_A}\,T/2\right)^2 ,
\end{equation}
which grows with the pulse duration $T$. For example, $\sigma_R\approx32.6\,\mathrm{nm}$ for $T\to0$ [Sec.~\ref{sec:spinex}], $33.5\,\mathrm{nm}$ for $T\approx1\,\mu$s [Secs.~\ref{sec:2CZ}--\ref{sec:3CZ}], and $48.8\,\mathrm{nm}$ for the longest pulse considered here, $T=4.8\,\mathrm{\mu s}$ [Sec.~\ref{sec:3CZZ}]. In the molecule--atom--molecule chain, the atomic displacement enters the two distances with opposite signs, so that $R_1$ and $R_2$ are anticorrelated. From Eq.~\eqref{eq:deltaV_deltaR}, $\delta V$ is also a Gaussian variable, with zero mean and width $\sigma_V=3\sigma_R/R$, e.g., $\sigma_V\approx0.1$ for $\sigma_R\approx33\,\mathrm{nm}$ at $R=1\,\mathrm{\mu m}$. The odd moments of a Gaussian distribution with zero mean vanish, $\langle\delta V^{2n+1}\rangle=0$ with $n\in\mathbb{N}$, while the even moments are
\begin{align}
    \langle \delta V^{2n}\rangle & = \int \frac{{\rm d} (\delta V)}{\sqrt{2\pi}\,\sigma_V}\, \delta V^{2n} e^{-\delta V^2/(2\sigma_V^2)}\\
    \label{eq:deltaV_moments}
    & = (2n-1)!!\,\sigma_V^{2n}.
\end{align}
We make the pulses robust against $\delta V$ with the methods of Sec.~\ref{sec:motion_robustness}. In particular, the $K$th-order derivative method gives pulses whose infidelity is insensitive to motional errors up to order $2K+1$, i.e., $(1-F)_{\rm mot}\propto\delta V^{2K+2}$, so that, from Eq.~\eqref{eq:deltaV_moments}, the shot-averaged motional infidelity scales as $\langle1-F\rangle_{\rm mot}\propto(2K+1)!!\,\sigma_V^{2K+2}$. We use the classical quasi-static approximation both in the robust optimization and in the final test of the pulses. We have checked it against a full quantum treatment of the motion, in which the tweezers are described as harmonic oscillators and the displacement $\Delta R$ as a quantum operator, and we find good agreement [see Secs.~\ref{sec:quantum_motion} and~\ref{sec:2CZ_performance}].

\paragraph{Rydberg decay.} We include the decay of $\ket{r}_A$ and $\ket{R}_A$, with the room-temperature rates $\Gamma_r$ and $\Gamma_R$ given in Sec.~\ref{sec:atom_decay}, through the non-Hermitian term
\begin{equation}
    H_\Gamma=-\frac{i}{2}\sum_{j=r,R}\Gamma_j|j\rangle\langle j|_A .
    \label{eq:Hdecay}
\end{equation}
In this description every decay event is treated as a loss, so the time evolution is not unitary and the norm of the state is not preserved. This gives a conservative estimate of the fidelity, since a decay event could in principle bring the atom back to the computational space, i.e., to $\ket{0}_A$ or $\ket{1}_A$. To a good approximation $(1-F)_\mathrm{decay}\simeq\Gamma_r\tau_r+\Gamma_R\tau_R$, where $\tau_{r,R}$ are the times spent in the Rydberg states. Robust pulses are longer than time-optimal ones, so in general they also spend more time in the Rydberg states and have larger decay errors, although this is not always the case [see, e.g., Sec.~\ref{sec:2CZ}]. The best protocol is therefore a compromise between motional and decay errors.

\paragraph{Förster defect.} The protocols presented in this work assume that the atomic and molecular transitions are resonant, i.e., that the F\"orster defect $\delta=(E^M_2+E^A_R)-(E^M_1+E^A_r)$ vanishes. In practice, fluctuations of the external fields shift the atomic and molecular energies, and the defect becomes nonzero. We model this as a quasi-static F\"orster defect $\delta$ in Eq.~\eqref{eq:Hint}, drawn from a Gaussian distribution with zero mean and width $\sigma_\delta=2\pi\times50\,\mathrm{kHz}$. A known static offset $\bar{\delta}\neq0$ can instead be included directly in the optimization and compensated.

The width $\sigma_\delta$ has three independent contributions, from the static electric field, from the trapping light and from the magnetic field, which we add in quadrature,
\begin{equation}
    \sigma_\delta^2=\sigma_{\rm dc}^2+\sigma_{\rm ac}^2+\sigma_{\rm mag}^2 .
\end{equation}

The static electric and magnetic fields shift mainly the Rydberg levels. We therefore write $\sigma_{\rm dc}=\kappa\,\sigma_{E_{\rm dc}}$ and $\sigma_{\rm mag}=\kappa'\,\sigma_{B}$, where $\sigma_{E_{\rm dc}}$ and $\sigma_{B}$ are the standard deviations of the fields, and
\begin{align}
    \kappa&=|\partial\delta/\partial E_{\rm dc}|\approx2\pi\times6.83\,\mathrm{MHz/(V/m)},\\
    \kappa'&=|\partial\delta/\partial B|\approx2\pi\times0.69\,\mathrm{MHz/G}
\end{align}
are the sensitivities of the defect. Both are determined by the atomic energies, i.e., $\kappa\approx|\partial(E^A_R-E^A_r)/\partial E_{\rm dc}|$ and $\kappa'\approx|\partial(E^A_R-E^A_r)/\partial B|$, since the molecular transition is about six orders of magnitude less sensitive, with $\partial(E^M_2-E^M_1)/\partial E_{\rm dc}\approx2\pi\times2.07\times10^{-6}\,\mathrm{MHz/(V/m)}$ and $\partial(E^M_2-E^M_1)/\partial B\approx2\pi\times9.22\times10^{-7}\,\mathrm{MHz/G}$.

The trapping light, on the other hand, affects only the molecule, through the differential light shift of the non-magic state $\ket{2}_M$ [see Sec.~\ref{sec:ac_field_Hamiltonian}], which gives
\begin{equation}
    \sigma_{\rm ac}=\alpha_2\sigma_{I_{\rm ac}}/7,
\end{equation}
with $\sigma_{I_{\rm ac}}$ the standard deviation of the intensity.

The field stabilities that we assume and the resulting contributions are summarized in Table~\ref{tab:forster_budget}. The static electric field gives the largest contribution, followed by the trapping light, while the magnetic field contributes only a few kilohertz.

\begin{table}[t]
    \begin{ruledtabular}
    \begin{tabular}{lcc}
    Source & Stability & $\sigma/2\pi$ (kHz) \\
    \hline
    Electric field & $\sigma_{E_{\rm dc}}=6\,\mathrm{mV/m}$ & $41$ \\
    Trap intensity & $\sigma_{I_{\rm ac}}=5\,\mathrm{kW/cm^2}$ & $28.6$ \\
    Magnetic field & $\sigma_{B}=5\,\mathrm{mG}$ & $3.45$ \\
    \hline
    Total ($\sigma_\delta$) & & $50$ \\
    \end{tabular}
    \end{ruledtabular}
    \caption{Contributions to the width $\sigma_\delta$ of the F\"orster defect distribution. The intensity stability corresponds to a $5.9\%$ fluctuation of $I_{\rm ac}=85.4\,\mathrm{kW/cm^2}$.}
    \label{tab:forster_budget}
\end{table}

For $\sigma_\delta\ll V$ we find $\langle1-F\rangle_{\rm F\ddot{o}rster}\propto\sigma_\delta^2$. For the spin exchange of Sec.~\ref{sec:spinex} this can be shown analytically, since in a single shot $(1-F)_{\rm F\ddot{o}rster}=\delta^2/(4V^2)+\mathcal{O}((\delta/V)^4)$. For all the gates presented in this work we verify it numerically, at least up to $\sigma_{\delta}\sim2\pi\times100\,\mathrm{kHz}$. The F\"orster contributions in Tables~\ref{tab:spinex_infidelity_budget}--\ref{tab:3CZZ_infidelity_budget} can therefore be rescaled to other values of $\sigma_\delta$.

\section{Numerical optimization}
\label{sec:numerical_optimization}

In this section we describe the numerical optimization methods used in this work in order to find time-optimal and robust pulses. In Sec.~\ref{sec:grape} we present GRAPE, the optimal control algorithm used in this work, which efficiently finds optimal pulses starting from a piecewise-constant ansatz. In Sec.~\ref{sec:time_optimal} we discuss how to find the time-optimal pulses, i.e., the shortest pulses that implement the target unitary. In Sec. \ref{sec:motion_robustness} we discuss how to include in the optimization the robustness constraint, in particular with respect to atomic and molecular motion. We present two methods. The first, the derivative method, cancels the first $K$ orders of the perturbative expansion of the final state; here we extend it systematically to high orders. The second, the sampling method, is based on the optimization of the pulse in a neighborhood of the expected uncertain parameter. 

\subsection{GRAPE}
\label{sec:grape}

The main method used in this work is GRAPE (Gradient Ascent Pulse Engineering) introduced for the design of NMR pulse sequences \cite{Khaneja2005} and since applied across essentially every quantum computing platform \cite{Glaser2015, Koch2022, Jandura2022}.

The GRAPE algorithm is based on the discretization of the control fields; in this work there is a single control field, the phase $\phi(t)$ of the Rabi frequency of the Rydberg excitation laser (or of the microwave drive). The pulse duration $[0,T]$ is divided into $N$ intervals of length $\Delta t=T/N$, and each control field is assumed to be constant within each interval, such that $\phi(t)=\phi_j$ for $t \in [j\Delta t,\,(j+1)\Delta t]$, with $j=0,\dots,N-1$. Any regular control function can be approximated arbitrarily well by this piecewise-constant parametrization as $N\to\infty$. In practice, in all the optimizations performed in this work we set $N=200$. In this way, the cost functional $\mathcal{C}[\phi(t)]$ becomes an ordinary function of the $N$ real parameters $\{\phi_j\}$, and we only need to find the set that minimizes the cost $\mathcal{C}$. To facilitate the search for the minimum of the cost, the GRAPE algorithm provides an efficient way to evaluate the gradient. A naive finite-difference estimate of all $N$ partial derivatives costs $O(N^2)$ matrix--vector products, which is prohibitive for the $N \sim 10^2$ time steps needed to resolve a smooth pulse. GRAPE instead reduces this cost to $O(N)$. Here we use the BFGS method \cite{Virtanen2020} to find the set of  parameters $\{\phi_j\}$ that minimize the cost functional.

\subsection{Time-optimal pulses}
\label{sec:time_optimal}

Among all the pulses that implement a target unitary $U_T$, shorter ones are preferable for several reasons. The most immediate is that many error mechanisms tend to accumulate over time. On the Rydberg platform, spontaneous emission is particularly detrimental and the associated infidelity is related to the time spent in the Rydberg manifold, $\tau_{\mathrm{Ryd}}$, and is hence bounded by the gate duration $T$, i.e. $(1-F)_{\rm decay} \simeq \Gamma \tau_{\mathrm{Ryd}} \leq \Gamma T$. The same logic applies to detuning errors (such as imperfections in the F\"orster resonance condition), relative atom–molecule motion during the gate, and slow drifts of the experimental parameters.

However, the gate duration cannot be reduced indefinitely. In general, the amplitudes of the control fields, such as the Rabi frequency $\Omega_{\rm max}$ and the dipole-dipole interaction strength $V$, set the relevant energy scale and hence the timescale of the gate, while being bounded by experimental constraints such as the available laser intensity or microwave power or how close the particles can be positioned. Once such a bound is imposed, the question becomes how to shape the control fields so as to implement a target unitary $U_T$ in the shortest possible time $T$.

In this section we define the cost functional as the infidelity only, since the main goal is to achieve the fastest possible high-fidelity controls without imposing any additional constraints, such that
\begin{equation}
    \mathcal{C}_{\rm to}[\phi(t),T] = (1- F)[\phi(t),T].
\end{equation}
Considering pulses of duration $T$, we define the minimal achievable cost as a function of the pulse duration as
\begin{equation}
  \mathcal{C}_{\rm to}(T) \;=\; \min_{\phi(t)} \; \mathcal{C}_{\rm to}[\phi(t),T\,].
  \label{eq:Cstar}
\end{equation}
Empirically, and for every gate studied in this work using the GRAPE optimization described in Sec.~\ref{sec:grape}, $\mathcal{C}_{\rm to}(T)$ displays the same characteristic behavior: it decreases monotonically with $T$, (numerically) vanishes at a critical duration $T^*$, and remains zero for all $T > T^*$ [see Fig. \hyperref[fig:3CZ_pulses]{\ref{fig:3CZ_pulses}(b)}]. We define the \emph{time-optimal pulse} as the pulse obtained at $T = T^*$, i.e. the shortest pulse that achieves (numerically) vanishing cost. The critical time $T^*$ is a quantum speed limit for the gate, conditioned on the available controls and their amplitude bound.

\subsection{Motion-robust pulses}
\label{sec:motion_robustness}

Time-optimal pulses allow quantum gates to be realized in the shortest possible time and typically also improve the fidelity by reducing the time during which noise mechanisms can act. However, the time-optimal cost functional and optimization procedure rely on the idealized assumption that the physical parameters, such as the interaction strength $V$, are known exactly. If a parameter is subject to unknown random relative fluctuations $\delta V$, e.g., due to motion, these fluctuations can be incorporated directly into the optimization to design pulses that are robust against this error mechanism by construction. This can be achieved through different approaches. In Sec.~\ref{sec:derivative_method_rob} we extend a perturbative approach, in which the robustness requirement consists of canceling the contributions of the noise up to a given order $K$ to the final target state~\cite{Propson2022, Koch2022, Jandura2023, Mohan2023, Bergonzoni2025}, and in Sec.~\ref{sec:robust_sampling} a sampling method based on optimizing the pulse in a neighborhood of the expected value of the parameter $V$~\cite{Khaneja2005, Chen2014, Goerz2014, Hughes2020, Rembold2020, Giudici2025, Bergonzoni2026bus}.

\subsubsection{Derivative method}
\label{sec:derivative_method_rob}

This section introduces a precise definition and measure of robustness, based on a \emph{derivative} (or \emph{perturbative}) approach. In this approach, robustness up to order $K$ with respect to noise on a given system or control parameter refers to the realization of a final quantum state that is insensitive, up to order $K$ in a perturbative expansion, to variations of that parameter~\cite{VanDamme2017,Propson2022,Puzzuoli2023,Jandura2023,Mohan2023,Dridi2024}. In the following, we focus on noise on the interaction strength $V$ only, although the approach can be straightforwardly extended to noise in other physical parameters or control fields~\cite{Hughes2020, Jandura2023}.

We assume the uncertainty $\delta V$ to be quasi-static, hence the interaction strength takes the value $V(1 + \delta V)$, where $\delta V$ is unknown and generally varies between experimental realizations, but remains constant, or at least slowly varying, over the duration of a single gate. We can think of $\delta V$ as being drawn independently for each shot from some distribution, e.g., a normal distribution $\delta V \sim \mathcal{N}(0,\sigma_{V}^2)$ with zero mean and standard deviation $\sigma_V$.

Our goal is to eliminate at least the first-order effects of noise $\delta V$ on $V$, using standard perturbation theory. The discussion can be then extended to a generic order $K$. The total Hamiltonian $H$ can be expanded in powers of $\delta V$ in a perturbative approach as
\begin{equation}
    \label{eq:H_decomposition}
    H(t) = H^{(0)}(t) + \delta V H^{(1)} + \mathcal{O}(\delta V^2),
\end{equation}
where $H^{(0)}$ and $H^{(1)}=\left.\partial H/\partial (\delta V)\right|_{\delta V=0}$ are the zeroth- and first-order Hamiltonians in the perturbation $\delta V$, respectively. The perturbative approach applied to a generic state $\ket{\psi(t)}$ describing the system at time $t$ reads
\begin{equation}
    \label{eq:psi_decomposition}
    \ket{\psi(t)} = \ket{\psi^{(0)}(t)} + \delta V \ket{\psi^{(1)}(t)} + \mathcal{O}(\delta V^2).
\end{equation}
The time-evolution of the state is governed by the Schr\"odinger equation
\begin{equation}
    \label{eq:sch_eq}
    \frac{d\ket{\psi(t)}}{dt} = -i H(t) \ket{\psi(t)}.
\end{equation}
Taking into account the perturbative expansion of Hamiltonian $H$ of Eq.~\eqref{eq:H_decomposition} and of the state $\ket{\psi}$ of Eq.~\eqref{eq:psi_decomposition} in terms of  $\delta V$, the Schr\"odinger equation \eqref{eq:sch_eq} can be written in matrix form as
\begin{equation} 
    \label{eq:sch_eq2}
        i\frac{d}{dt}
        \begin{pmatrix}
            \ket{\psi^{(0)}(t)}\\
            \ket{\psi^{(1)}(t)}
        \end{pmatrix}
         =
         \begin{pmatrix}
             H^{(0)}(t) & 0 \\
             H^{(1)} & H^{(0)}(t)
         \end{pmatrix}
         \begin{pmatrix}
            \ket{\psi^{(0)}(t)}\\
            \ket{\psi^{(1)}(t)}
        \end{pmatrix}.
\end{equation}
We assume that the system is initially prepared in a state $\ket{q}\in \mathcal{Q}$, where $\mathcal{Q}=\{\ket{q}\}$ is the computational basis (for the population exchange in Sec.~\ref{sec:spinex} this corresponds to a single state, $\ket{1r}$). One can further assume that the corresponding first-order state $\ket{\psi^{(1)}_q(t=0)}$ is zero. Solving Eq. \eqref{eq:sch_eq2} we can compute the states $\ket{\psi^{(0)}_q(T)}$ and $\ket{\psi^{(1)}_q(T)}$ at the final time $T$ for each $q\in\mathcal{Q}$. From the definition of a robust gate given at the beginning of this section, the robustness $\mathcal{R}$ with respect to the parameter $V$ can be defined as the sum of the squared norms of the first-order states $\mathbb{P}\ket{\psi_q^{(1)}(T)}$ as
\begin{equation}
    \label{eq:R-def}
    \mathcal{R} = \sum_{q\in \mathcal{Q}} \bra{\psi_q^{(1)}(T)}\mathbb{P}\ket{\psi_q^{(1)}(T)}.
\end{equation}
For the gates of Secs.~\ref{sec:2CZ}--\ref{sec:3CZZ}, $\mathbb{P}=\mathbb{I}$, since any first-order change of the final states, including their phases, affects the gate fidelity. For the state transfer of Sec.~\ref{sec:spinex}, whose fidelity depends only on the population of the target state $\ket{\psi_T}$, $\mathbb{P}=\mathbb{P}_\perp=\mathbb{I}-\ket{\psi_T}\bra{\psi_T}$ removes the component along $\ket{\psi_T}$, which only changes the phase of the transferred amplitude.
A robust gate will correspond to a gate for which $\mathcal{R}=0$, i.e. the norm of the first-order state $\mathbb{P}\ket{\psi_q^{(1)}(T)}$ at the end of the pulse ($t=T$) vanishes for any possible initial basis state $\ket{q}$ \cite{Jandura2023, Bergonzoni2025}.

Robustness beyond first order has been obtained for single qubits with the Pontryagin maximum principle~\cite{VanDamme2017} and with inverse geometric optimization~\cite{Dridi2024}, and arbitrary-order perturbative terms can be computed numerically~\cite{Puzzuoli2023}. Within GRAPE, the derivative method has so far been applied mainly at first order~\cite{Jandura2023, Mohan2023}. Here we extend it to an arbitrary order $K>1$ and apply it to multilevel entangling gates. The Schr\"odinger equation that generalizes Eq.~\eqref{eq:sch_eq2} for the $K$th-order reads
\begin{equation}
    i \frac{d\ket{\psi^{(k)}}}{dt} = \sum_{k'=0}^k H^{(k')} \ket{\psi^{(k-k')}}
\end{equation}
with $k=0,1,\dots,K$ and initial conditions $\ket{\psi^{(k)}(0)}=0$ for $k\geq1$. In our quasi-static model the noise $\delta V$ enters into the Hamiltonian only at the first two orders, thus  $H^{(k)}=0$ for $k>2$, where the $H^{(2)}$ contribution comes only from the vdW interactions and it is very small, since $V\gg U_{ij}$. The definition of robustness in Eq.~\eqref{eq:R-def} becomes
\begin{equation}
    \label{eq:R_K-def}
    \mathcal{R}_K = \sum_{k=1}^K\sum_{q\in \mathcal{Q}} \bra{\psi_q^{(k)}(T)}\mathbb{P}\ket{\psi_q^{(k)}(T)}.
\end{equation}
By doing so, one introduces more stringent constraints that the controls must satisfy. As a result, when transitioning to numerical optimization, one typically obtains pulses that, while more robust to noise, tend to be longer. Namely, the condition $\mathcal{R}_K=0$ gives an infidelity growing as $\delta V^{(2K+2)}$ [see Sec.~\ref{sec:analytic_estimate_infidelity}].

If we combine the fidelity $F$ with the robustness condition, this yields the composite cost functional 
\begin{equation}
  \mathcal{C}_{\rm rob}^{\rm D,K}[\phi(t)] = 1 - F[\phi(t)] + \mathcal{R}_K[\phi(t)].
  \label{eq:cost-robust}
\end{equation}
Driving $\mathcal{C}_{\rm rob}$ to zero guarantees simultaneously that the target gate is implemented exactly, i.e. $1-F=0$, and that it is insensitive to variations of $V$ up to order $K$, i.e. $\mathcal{R}_K=0$. Both terms are non-negative, so there is no risk of a spurious cancellation between them; the relative weight can be tuned if the two terms converge on different scales, but in practice unit weights work well, since we want both to cancel exactly to zero.

\subsubsection{Sampling method}
\label{sec:robust_sampling}

One of the most widely used alternatives to the perturbative approach of Sec.~\ref{sec:derivative_method_rob} is the \emph{sampling}, or \emph{ensemble}, method~ \cite{Khaneja2005, Chen2014, Goerz2014, Hughes2020, Rembold2020, Giudici2025, Bergonzoni2026bus}. Instead of constraining a derivative, one optimizes the average performance over an explicitly sampled ensemble of parameter values
\begin{equation}
  \mathcal{C}_{\mathrm{rob}}^{\rm S}[\phi(t)] = \sum_{m=0}^{M} w_m \Big( 1 - F\big[\phi(t),V(1 + \delta V_m)\big] \Big),
  \label{eq:ensemble-cost}
\end{equation}
where $F[\phi(t),V(1+\delta V_m)]$ is the fidelity the pulse described by $\phi(t)$ would achieve if the unknown parameter took the value $V(1+\delta V_m)$, and the $M+1$ relative deviations $\delta V_m$ are deterministically placed across the expected uncertainty window, and weighted with the normalized weight $w_m$. In the applications of following sections we sample uniformly on $[-0.1, 0.1]$, matching the variations expected from thermal motion, using equal weights $w_m=1/(M+1)$. More sophisticated choices of the sampling weights are possible, such as Gaussian weighting, in order to assign greater weight to small displacements, which are generally more probable.

\begin{figure*}
    \centering
    \includegraphics[width=0.9\linewidth]{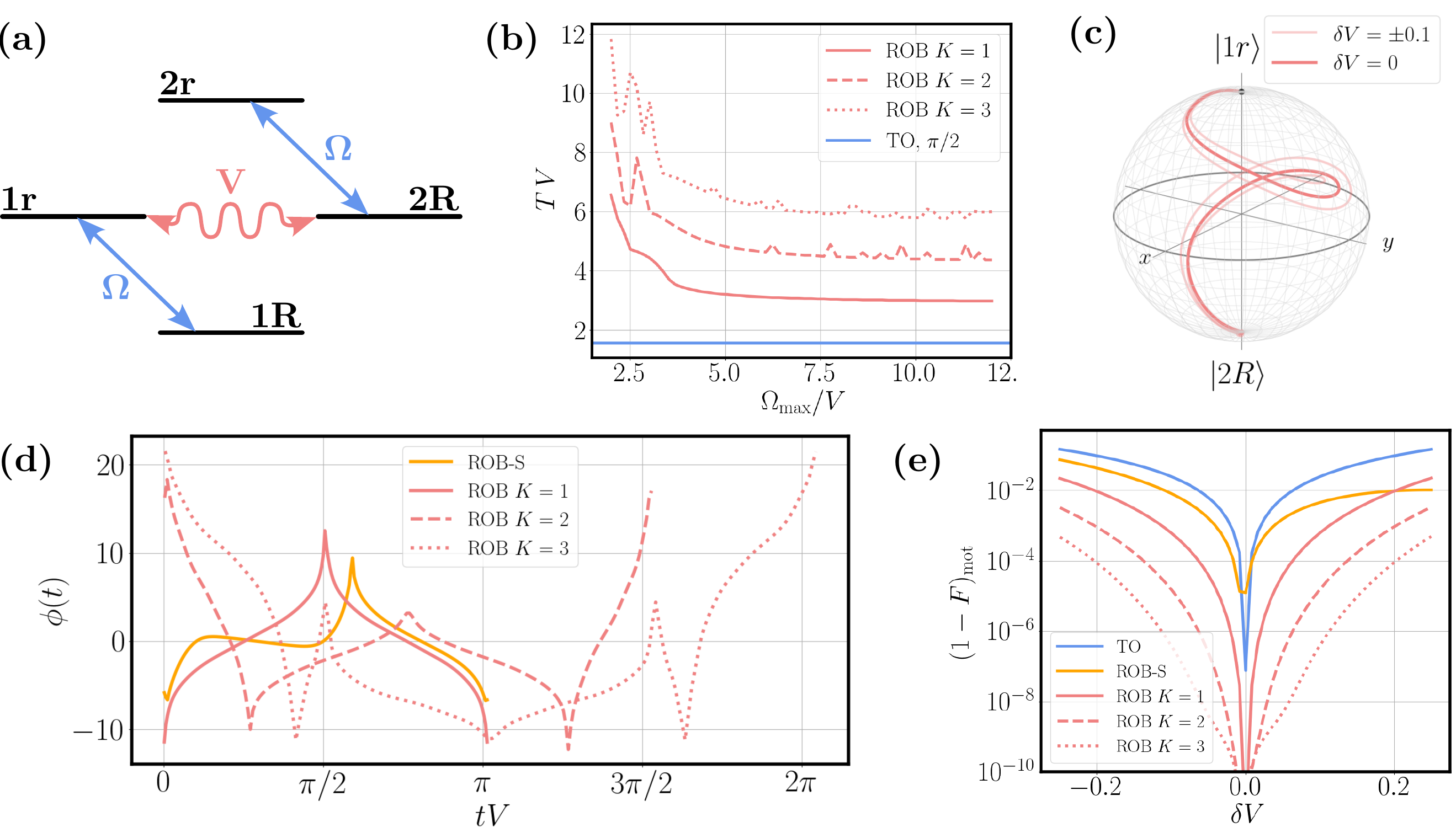}
    \caption{Molecule-atom spin exchange. \textbf{(a)} Two-particle level diagram of the molecule-atom system, showing the dipole interaction $V$ and the atomic microwave drive $\Omega$. \textbf{(b)} Duration $T$ of the $K=1,2,3$ robust pulses as a function of the ratio $\Omega_{\rm max}/V$. \textbf{(c)} Evolution on the Bloch sphere within the subspace $\{\ket{1r},\ket{2R}\}$ during the $K=1$ robust pulse. \textbf{(d)} Phase $\phi$ of the robust pulses optimized using the sampling (ROB-S) and $K$th-order perturbative (ROB $K$) methods, for $\Omega_{\rm max}/V=5$.  \textbf{(e)} Infidelity $1-F$ as a function of the relative interaction-strength fluctuation $\delta V$ for the time-optimal (TO) and robust (ROB) pulses, for $\Omega_{\rm max}/V=5$, without spontaneous emission. }
    \label{fig:spinex_pulses}
\end{figure*}

\section{Molecule-atom spin exchange}
\label{sec:spinex}

In this section, we discuss the realization of a motion-robust spin exchange between molecular rotational states and atomic Rydberg states. Section~\ref{sec:spinex_protocol} presents the spin-exchange protocol, identifies the main sources of error, and defines the fidelity used as the figure of merit throughout the section. Section~\ref{sec:spinex_robust_pulses} introduces a set of motion-robust pulses that reduce the sensitivity of the spin-exchange fidelity to interaction fluctuations by several orders of magnitude. Section~\ref{sec:analytic_estimate_infidelity} provides an analytical estimate of the impact of relative atom–molecule motion and spontaneous emission on the fidelity, allowing also to establish an optimal parameter regime. Section~\ref{sec:spinex_performance} discusses the performance of these pulses in the presence of motion, spontaneous emission, and F\"orster resonance errors, showing that infidelities $1-F<3\times10^{-3}$ are achievable by choosing molecular states in the $N=0$ and $N=1$ manifold (down to $1-F=2.14\times10^{-3}$).

\subsection{Protocol and figure of merit}
\label{sec:spinex_protocol}

We consider a spin-exchange protocol between rotational states of the molecule and Rydberg states of the atom, based on the scheme of Ref.~\cite{Ruttley2026} and adapted to the level structure introduced in Sec.~\ref{sec:framework}. The protocol consists of four steps. \textit{(i)} The system is prepared in the non-interacting state $\ket{1R}$, by transferring the molecule from the ground state $\ket{0}_M$ to $\ket{1}_M$ with a microwave pulse and by exciting the atom from its ground state to $\ket{R}_A$. \textit{(ii)} A microwave pulse with Rabi frequency $\Omega\gg V$ flips the atom from $\ket{R}_A$ to $\ket{r}_A$, which prepares the state $\ket{1r}$, resonant with the pair state $\ket{2R}$. \textit{(iii)} The system evolves for a time $T=\pi/(2V)$ under the Hamiltonian
\begin{equation}
    H_0 =
    \begin{pmatrix}
         0 & V  \\
         V & 0  
    \end{pmatrix},
\end{equation}
in the basis $\{\ket{1r},\ket{2R}\}$, and the population is completely transferred from $\ket{1r}$ to $\ket{2R}$. \textit{(iv)} The atomic transition $\ket{R}_A\to\ket{r}_A$ is driven to stop the spin-exchange dynamics, and the internal states of both particles are measured.
Experiments have shown that the performance of step (iii) is limited by fluctuations of the interaction strength $V$, in particular by its relative variations $\delta V$~\cite{Ruttley2026}. One of the main goals of this work is to reduce this limitation.

To reduce the sensitivity to fluctuations of the interaction, we apply a time-dependent microwave drive $\Omega(t)$ on the atomic transition $\ket{r}_A\leftrightarrow\ket{R}_A$ during the dipole-dipole interaction, with a phase optimized for robustness using the methods of Sec.~\ref{sec:numerical_optimization}. In the optimization we also include the van der Waals (vdW) shifts $U_{ij}$ of the pair states $\ket{ij}$~\cite{Giudici2025} and the molecular drive $\Omega_M(t)$. The latter is present because the atomic transition $\ket{r}_A\leftrightarrow\ket{R}_A$ has the same frequency and polarization as the molecular transition $\ket{1}_M\leftrightarrow\ket{2}_M$. Since the atom and the molecule are only $\sim1\,\mathrm{\mu m}$ apart, the microwave field that drives the atom also drives the molecule, with Rabi frequency $\Omega_M=d_M\Omega/d_A$, where $d_M$ and $d_A$ are the molecular and atomic transition dipole moments, respectively. For the NaCs and Cs states considered above, $d_M/d_A\approx5\times10^{-4}$, so to first approximation the effect of the microwave drive on the molecule is negligible. However, it can be included in the optimization, so that even this small perturbation is compensated directly in the design of the pulse. A constant detuning $\bar{\delta}$ from the F\"orster resonance of the transition $\ket{1r}\leftrightarrow\ket{2R}$~\cite{Ruttley2026} can also be included in the optimization in the same way. With all these effects, the Hamiltonian during the spin exchange reads
\begin{equation}
    \label{eq:H_spinex_noisy}
    H =
    \begin{pmatrix}
        U_{1R} & \Omega/2 & \Omega_M/2 & 0 \\
        \Omega^*/2 & U_{1r} & V(1+\delta V) & \Omega_M/2 \\
        \Omega_M^*/2 & V(1+\delta V) & U_{2R} & \Omega/2 \\
        0 & \Omega_M^*/2 & \Omega^*/2 & U_{2r}
    \end{pmatrix},
\end{equation}
in the basis $\{\ket{1R},\ket{1r},\ket{2R},\ket{2r}\}$ [see Fig.~\hyperref[fig:spinex_pulses]{\ref{fig:spinex_pulses}(a)}]. The decay of the Rydberg states is not included in the optimization, but we include it when we evaluate the final fidelity.

The fidelity of the spin exchange at the end of the pulse, at time $T$, is
\begin{equation}
    \label{eq:fidelity_spinex}
    F=|\bra{2R}U(T)\ket{1r}|^2,
\end{equation} 
where $U(T)$ is the propagator generated by the Hamiltonian $H$ of Eq.~\eqref{eq:H_spinex_noisy}. In the bare spin-exchange protocol ($\Omega=0$) the duration is $TV=\pi/2$, while the robust protocols in general require longer durations, $TV>\pi/2$.

\subsection{Motion-robust pulses}
\label{sec:spinex_robust_pulses}

The control parameter optimized in this protocol is the Rabi frequency $\Omega(t)=|\Omega(t)|\exp[i\phi(t)]$ of the microwave drive. We fix the amplitude at $|\Omega(t)|=\Omega_{\rm max}$ and optimize the phase $\phi(t)$ with the GRAPE algorithm described in Sec.~\ref{sec:numerical_optimization}. Since the interaction strength $V$ is the natural energy scale of the spin exchange, in this section we express both the pulse duration and the amplitude of the Rabi frequency in units of $V$. We consider amplitudes $\Omega_{\rm max}\in[2,12]V$, which is a reasonable range since, for the states specified in Sec.~\ref{sec:framework}, $V=1$--$10\,\mathrm{MHz}$ at interparticle distances $R=0.5$--$1\,\mathrm{\mu m}$. The relevant level scheme is shown in Fig.~\hyperref[fig:spinex_pulses]{\ref{fig:spinex_pulses}(a)}. The dipole-dipole interaction couples the resonant pair states $\ket{1r}$ and $\ket{2R}$, while the microwave drive couples each of them to a third state, $\ket{1R}$ and $\ket{2r}$, respectively.\\ 

We first verify that the microwave drive $\Omega$ cannot speed up the bare spin exchange, so that its duration $TV=\pi/2$ is the quantum speed limit. We then optimize motion-robust pulses. The optimal phase profile and the optimal pulse duration depend on the ratio $\Omega_{\rm max}/V$. Figure~\hyperref[fig:spinex_pulses]{\ref{fig:spinex_pulses}(b)} shows the optimal pulse duration $T$ as a function of $\Omega_{\rm max}/V$ for the perturbative orders $K=1,2,3$. For all $K$ the duration decreases with increasing $\Omega_{\rm max}/V$ and then saturates, at $TV\approx3.0$, $4.4$ and $6.0$ for $K=1$, $2$ and $3$, respectively, i.e., about two, three and four times the duration $TV=\pi/2$ of the bare spin exchange (blue line). This behavior can be understood from the role of the drive discussed below: the drive changes the relative phase of the two pair states, while the population transfer is due only to $V$. For $\Omega_{\rm max}\gg V$ the phase changes are fast compared with the exchange, and the duration is set by the total rotation produced by $V$, which does not depend on $\Omega_{\rm max}$. For $\Omega_{\rm max}\lesssim3V$, instead, the phase changes take a time comparable to the exchange, and the pulses become longer. In this region the curves are also irregular, and small fluctuations remain at larger $\Omega_{\rm max}/V$, which we attribute to the optimization converging to different local minima. In the following we fix $\Omega_{\rm max}/V=5$, which is close to the onset of the saturation for $K=1$, and we use both methods of Sec.~\ref{sec:numerical_optimization}, i.e., the sampling method and the $K$th-order derivative method with $K=1,2,3$. Figure~\hyperref[fig:spinex_pulses]{\ref{fig:spinex_pulses}(d)} shows the optimized phases $\phi(t)$, and Fig.~\hyperref[fig:spinex_pulses]{\ref{fig:spinex_pulses}(e)} the corresponding infidelities $(1-F)_{\rm mot}$ as a function of the relative variation of the interaction $\delta V$, without other sources of error such as decay and F\"orster defect.

For a fair comparison with the $K=1$ robust pulse, we fix the duration of the sampling-based pulse to the same value, $TV=3.19$, which is about twice the duration of the bare spin exchange. The two phase profiles in Fig.~\hyperref[fig:spinex_pulses]{\ref{fig:spinex_pulses}(d)} are similar. In particular, the phase of the $K=1$ pulse is symmetric with respect to the middle of the pulse, with a single sharp maximum at $t=T/2$, while for the sampling-based pulse the maximum is shifted to later times and the profile is asymmetric. At $\delta V=0.1$, the bare protocol gives an infidelity $(1-F)_{\rm mot}=2.5\times10^{-2}$, while the sampling-based pulse gives $4.5\times10^{-3}$ and the $K=1$ derivative pulse $6.2\times10^{-4}$. The two methods also lead to curves of different shape in Fig.~\hyperref[fig:spinex_pulses]{\ref{fig:spinex_pulses}(e)}. The derivative method imposes that the infidelity and its first $2K+1$ derivatives vanish at $\delta V=0$, so the infidelity is exactly zero for the nominal interaction and grows as $\delta V^{2K+2}$ around it. The sampling method, instead, minimizes the infidelity averaged over a set of values of $\delta V$. As a result, its infidelity does not vanish at $\delta V=0$, where it is about $10^{-5}$, but it grows more slowly at large $|\delta V|$, and it becomes lower than that of the $K=1$ pulse for $|\delta V|\gtrsim0.2$. For $|\delta V|\lesssim0.1$, instead, the derivative method gives an infidelity almost one order of magnitude lower than the sampling method. We have checked that this is also the case for $K>1$, i.e., at equal duration the sampling-based pulse performs worse than the derivative-based one. In the following we therefore focus mainly on the derivative method.

Figure~\hyperref[fig:spinex_pulses]{\ref{fig:spinex_pulses}(c)} shows the evolution of the resonant pair $\{\ket{1r},\ket{2R}\}$ on the Bloch sphere under the $K=1$ robust pulse, starting from $\ket{1r}$ at the north pole. The dark line is the evolution without noise ($\delta V=0$), and the lighter lines correspond to $10\%$ variations of the interaction strength ($\delta V=\pm0.1$). Instead of moving directly from the north to the south pole, as in the bare exchange, the noiseless trajectory first reaches the equator, makes a loop around it, and only then continues towards $\ket{2R}$. The perturbed trajectories separate from the noiseless one during the first half of the pulse, with the largest separation around the loop, but they converge again at the end close to $\ket{2R}$, with $(1-F)_{\rm mot}\leq6.2\times10^{-4}$, i.e., the protocol is insensitive to first order to fluctuations of the interaction strength. This robustness can be understood as follows. The dipole-dipole interaction rotates the pair $\{\ket{1r},\ket{2R}\}$ about the $x$ axis at a rate set by $V$, so a relative error $\delta V$ corresponds to an over- or under-rotation, which in the bare exchange accumulates during the whole pulse. The microwave drive on the atom changes the relative phase between $\ket{1r}$ and $\ket{2R}$, i.e., it acts as a rotation about $z$, and it can therefore change the direction of the rotation axis of the exchange within the $xy$ plane. By alternating the direction of this axis during the pulse, the error accumulated in the second half of the pulse cancels the one accumulated in the first half. In the trajectory of Fig.~\hyperref[fig:spinex_pulses]{\ref{fig:spinex_pulses}(c)} this change of direction corresponds to the loop, and in the phase of Fig.~\hyperref[fig:spinex_pulses]{\ref{fig:spinex_pulses}(d)} to the sharp maximum at $t=T/2$. To cancel higher orders, more such changes of direction and a longer total rotation are needed, which is why the pulse duration increases with $K$. Consistently, the phases of the $K=2$ and $K=3$ pulses in Fig.~\hyperref[fig:spinex_pulses]{\ref{fig:spinex_pulses}(d)} show more sharp features, which are also placed symmetrically with respect to $t=T/2$.

The derivative method at higher orders, $K>1$, further improves the robustness against motion. In Fig.~\hyperref[fig:spinex_pulses]{\ref{fig:spinex_pulses}(e)}, each increase of $K$ makes the infidelity curve steeper around $\delta V=0$, and at $\delta V=0.1$ it lowers the infidelity by more than one order of magnitude. For $K=3$ the infidelity at $\delta V=0.1$ is $(1-F)_{\rm mot}=3.9\times10^{-7}$, almost five orders of magnitude lower than for the bare protocol. However, the pulses become longer, e.g., the $K=3$ pulse has duration $TV=6.4$, more than four times that of the bare spin exchange. Longer pulses are also more affected by the decay of the Rydberg states, which is not included in Fig.~\hyperref[fig:spinex_pulses]{\ref{fig:spinex_pulses}(e)}. There is therefore a trade-off between robustness against motion and pulse duration, which we discuss in the next section.

\subsection{Analytical estimate of the infidelity}
\label{sec:analytic_estimate_infidelity}

In the spin exchange protocol the main sources of infidelity are spontaneous emission from the Rydberg state and fluctuations of the molecule-atom distance due to motion, in this section we give an analytical estimate of their impact on the fidelity.

\subsubsection{Infidelity from spontaneous emission}

The infidelity due to spontaneous emission can be estimated as
\begin{equation}
    \label{eq:1-F_decay}
    (1-F)_{\rm decay} = \bar{\Gamma}\,T(\Omega_{\rm max},V,K)
\end{equation}
where $\bar{\Gamma}=(\Gamma_r+\Gamma_R)/2$ is the average decay rate of the Rydberg states, and $T(\Omega_{\rm max},V,K)$ is the duration of the pulse. Since all the states involved in the dynamics contain a Rydberg state, $T$ is also the time spent in the Rydberg manifold. The duration depends on the Rabi frequency $\Omega_{\rm max}$, on the interaction strength $V$, and on the order $K=1,2,3$ of the perturbative robustness imposed in the optimization. We estimate it by scanning the parameters as in Fig.~\hyperref[fig:spinex_pulses]{\ref{fig:spinex_pulses}(b)} and fitting the optimal durations, which gives
\begin{equation}
    \label{eq:T_scaling}
    T(\Omega_{\rm max}/V,K)\,V = T_K\left(\frac{\Omega_{\rm max}}{V}\right)^{-p} + T_\infty(K)
\end{equation}
with the fitted parameters $p=2.42$, $T_K=19,\,22.2,\,29.5$ for $K=1,2,3$, respectively, and $T_\infty(K)=1.39+1.49K$. Note that Eq.~\eqref{eq:T_scaling} is not exact, and is only meant to give a qualitative description of the pulse duration.


\subsubsection{Infidelity from motion}
\label{sec:motion-infid}

The infidelity due to motion $(1-F)_{\rm mot}(\delta V,K)$ depends on the perturbative order $K$ and on the relative variation of the interaction $\delta V$. We expand the final state in powers of the perturbation, $\ket{\psi}=\sum_k\ket{\psi^{(k)}}\delta V^k$ [cf.~Eq.~\eqref{eq:psi_decomposition}]. For a target state $\ket{\psi_T}$, we define the projector onto the orthogonal subspace, $\mathbb{P}_\perp=\mathbb{I}-\ket{\psi_T}\bra{\psi_T}$, and we decompose each perturbative state as $\ket{\psi^{(k)}}=a_k\ket{\psi_T}+\ket{c_k}$, where the first term is parallel to the target state and the second, $\ket{c_k}=\mathbb{P}_\perp\ket{\psi^{(k)}}$, is orthogonal to it. Since the evolution is unitary, the norm of $\ket{\psi}$ is preserved, and
\begin{align}
    1 & = \braket{\psi|\psi} =\bra{\psi}\big(\ket{\psi_T}\bra{\psi_T} +\mathbb{P}_\perp\big)\ket{\psi}\\
    \label{eq:fid_spinex_unitary}
    & = F + \braket{\psi|\mathbb{P}_\perp|\psi},
\end{align}
where we used the definition of the fidelity, $F=|\braket{\psi_T|\psi}|^2$ [cf.~Eq.~\eqref{eq:fidelity_spinex}]. The infidelity due to motion is therefore
\begin{align}
    (1-F)_{\rm mot}& = \braket{\psi|\mathbb{P}_\perp|\psi}\\
    & = \sum_{k,k'=0}^\infty \braket{\psi^{(k')}|\mathbb{P}_\perp|\psi^{(k)}}\delta V^{k+k'}\\
    \label{eq:1-F_sum_ck}
    & = \sum_{k,k'=0}^\infty \braket{c_{k'}|c_k}\delta V^{k+k'}.
\end{align}
For a pulse optimized to be robust up to order $K$, the states $\ket{\psi^{(k)}}$ with $0<k\leq K$ have no component orthogonal to $\ket{\psi_T}$, i.e., $\ket{c_k}=0$, while their components $a_k$ along the target can be nonzero, since they only change the phase of the transferred amplitude. The infidelity of Eq.~\eqref{eq:1-F_sum_ck} then reads
\begin{align}
    \label{eq:1-F_mot_c_expansion}
    (1-F)_{\rm mot} = & \braket{c_0|c_0} + \sum_{k,k'=K+1}^{\infty}\braket{c_{k'}|c_k}\delta V^{k+k'}\\
    \nonumber
    =&C_K+ A_K\delta V^{2K+2}\\
    \label{eq:1-F_mot_expansion}
    &+ B_K \delta V^{2K+3} + \mathcal{O}(\delta V^{2K+4}),
\end{align}
where the three coefficients have a simple meaning. The constant $C_K=\braket{c_0|c_0}=1-|a_0|^2$ is the infidelity at $\delta V=0$, which is nonzero only because of the finite precision of the optimization, and is typically smaller than $10^{-8}$. The coefficient $A_K = \braket{c_{K+1}|c_{K+1}}$ is the norm of the first nonvanishing orthogonal component, and it determines the leading error term. Finally, $B_K = 2\mathrm{Re}(\braket{c_{K+1}|c_{K+2}})$ comes from the interference between the first two nonvanishing orders, and gives the next correction.

In Eq.~\eqref{eq:1-F_mot_c_expansion} we neglected the mixed terms $2\mathrm{Re}(\braket{c_0|c_k})\delta V^{k}$ between the zeroth order and the higher orders, as their prefactors are bounded by $2\sqrt{C_K}\sqrt{\braket{c_k|c_k}}$, and are therefore small, since $C_K$ is small.

We obtain the coefficients $A_K$ and $B_K$ by fitting the curves of Fig.~\hyperref[fig:spinex_pulses]{\ref{fig:spinex_pulses}(e)}. For $K=0,1,2,3$ we find $A_K = 2.4,\,6.1,\,15.3,\,38.9$ and $B_K=0,\,0.3,\,1.2,\,4.3$, respectively, where $K=0$ denotes the time-optimal pulse, which is not robust. The coefficient $A_K$ increases with $K$, but it multiplies a higher power of $\delta V$, so for $|\delta V|<1$ the robust pulses still give a lower infidelity. For example, at $\delta V=0.1$ the leading term decreases from $A_0\delta V^2\approx2\times10^{-2}$ for $K=0$ to $A_3\delta V^8\approx4\times10^{-7}$ for $K=3$.


As discussed in Sec.~\ref{sec:errors}, $\delta V$ is a Gaussian variable with zero mean and width $\sigma_V=3\sigma_R/R$. To obtain the average infidelity, we therefore need the moments of $\delta V$ that appear in Eq.~\eqref{eq:1-F_mot_expansion}. The odd moments vanish, $\langle\delta V^{2K+3}\rangle=0$, so the $B_K$ term does not contribute on average. The even moment is instead $\langle \delta V^{2K+2}\rangle= (2K+1)!!\sigma_V^{2K+2}$ [see Eq.~\eqref{eq:deltaV_moments}]. Averaging Eq.~\eqref{eq:1-F_mot_expansion}, we obtain
\begin{equation}
    \label{eq:1-F_mot}
    \langle1-F\rangle_{\rm mot} = C_K + (2K+1)!!\, A_K\left(\frac{3\sigma_R}{R}\right)^{2K+2}.
\end{equation}
This result holds for any protocol optimized with the derivative method, and shows how $K$ controls the suppression of the motional error, each additional order adds a factor $\sim(2K+3)\sigma_V^2$, at the cost of a longer pulse. The motional infidelity thus depends on the ratio $\sigma_R/R$ between the spread of the interparticle distance and the distance itself, raised to the power $2K+2$. The width $\sigma_R(T)$ is given by Eq.~\eqref{eq:sigma_R^2}, and it increases with the pulse duration $T(\Omega_{\rm max},V,K)$, since the atom moves freely during the pulse. For NaCs and Cs with $\omega_{M,A}=2\pi\times100\,\mathrm{kHz}$ and $T_{\rm th}=3\,\mathrm{\mu K}$, and for $T/2\approx0.5\,\mathrm{\mu s}$, we have $\sigma_R\approx33\,\mathrm{nm}$. At $R=1\,\mathrm{\mu m}$ this gives $\sigma_V\approx0.1$. 

Finally, we comment on the motion induced by the interaction itself. The dipole-dipole interaction produces a force on the atom, $F_A=|\partial V/\partial R|=3V/R$, and hence an acceleration $F_A/m_A$, which acts during the whole pulse duration $T(\Omega_{\rm max},V,K)$. A complete description of this effect would also have to include the coupling to the internal states of the molecule, since the force depends on the state of the pair. However, in our parameter regime the resulting displacement of the atom is only a few nanometers, i.e., much smaller than the thermal spread $\sigma_R\approx33\,\mathrm{nm}$, and we neglect it to a first approximation.

\subsubsection{Optimal parameters}

The total infidelity can be obtained by combining the expressions for spontaneous emission and motion in Eqs.~\eqref{eq:1-F_decay} and \eqref{eq:1-F_mot}, respectively, such that $1-F=(1-F)_{\rm decay} + \langle1-F\rangle_{\rm mot}$. This expression depends on a large number of parameters. Some of them are determined by the atomic physics, the applied experimental fields, and the results of the numerical optimization (e.g., $\bar{\Gamma}$, $T_K$, $p$, $T_{\infty}(K)$, $C_K$, $A_K$, and $\sigma_R$). Others can be fine-tuned to find the optimal trade-off between all terms, which maximizes the fidelity; examples are the Rabi frequency $\Omega_{\rm max}$, the interparticle distance $R$, and the perturbative order $K$. A numerical optimization of this analytic expression shows that the optimal parameter regime is in the range $R\approx0.75$--$1\,\mathrm{\mu m}$ and $\Omega_{\rm max}/V\approx 7$ for all $K=1,2,3$. These analytical estimates are tested against the exact simulations in the next section.

\begin{table*}[t]
    \centering
    \begin{tabular}{c|ccc|ccc|c|cc}
        \hline\hline
        Pulse & $TV$ & $R$ ($\mu$m) & $V/2\pi$ (MHz) & $\langle1-F\rangle_{\rm mot}$ & $(1-F)_{\rm decay}$ & $\langle1-F\rangle_{\rm F\ddot{o}rster}$ & $(1-F)_{\rm tot}$ & $\mathrm{(Q/C)_{ mot}}$ & $\mathrm{(Q/C)_{ tot}}$\\
        \hline
        \multirow{2}{*}{TO}      & \multirow{2}{*}{$\pi/2$} & $1$    & $1.24$ & $2.39\times10^{-2}$ & $3.08\times10^{-3}$ & $4.11\times10^{-4}$  & $2.73\times10^{-2}$ & $0.99$ & $0.99$ \\
                                   &                          & $0.75$ & $2.94$ & $4.25\times10^{-2}$ & $1.30\times10^{-3}$ & $7.37\times10^{-5}$ & $4.38\times10^{-2}$ & $0.99$ & $0.99$\\
        \multirow{2}{*}{ROB $K=1$} & \multirow{2}{*}{$3.06$}  & $1$    & $1.24$ & $1.96\times10^{-3}$ & $5.99\times10^{-3}$ & $4.06\times10^{-4}$ & $8.32\times10^{-3}$ & $1.23$ & $1.06$ \\
                                   &                          & $0.75$ &  $2.94$ & $6.32\times10^{-3}$ & $2.53\times10^{-3}$ & $7.24\times10^{-5}$ & $8.91\times10^{-3}$ & $1.05$ & $1.03$ \\
        \multirow{2}{*}{ROB $K=2$} & \multirow{2}{*}{$4.53$}  & $1$    & $1.24$ & $3.06\times10^{-4}$ & $8.85\times10^{-3}$ & $1.88\times10^{-3}$  & $1.10\times10^{-2}$ & $6.10$ & $1.15$ \\
                                   &                          & $0.75$ & $2.94$ & $1.78\times10^{-3}$ & $3.74\times10^{-3}$ &  $3.36\times10^{-4}$ & $5.84\times10^{-3}$ & $1.59$  & $1.18$  \\
        \multirow{2}{*}{ROB $K=3$} & \multirow{2}{*}{$6.33$}  & $1$    & $1.24$ & $7.68\times10^{-5}$ & $1.24\times10^{-2}$ & $3.14\times10^{-3}$ & $1.54\times10^{-2}$ & $60.49$ & $1.30$ \\
                                   &                          & $0.75$ & $2.94$ & $7.51\times10^{-4}$ & $5.24\times10^{-3}$ & $5.61\times10^{-4}$ & $6.52\times10^{-3}$ & $3.75$ & $1.32$ \\
        \hline
                \multirow{2}{*}{\renewcommand{\arraystretch}{0.5}\begin{tabular}{@{}c@{}}ROB $K=3$\\ $\ket{N=0}\leftrightarrow\ket{N=1}$\end{tabular}} & \multirow{2}{*}{$6.44$}  & $1$    & $2.69$ & $6.59\times10^{-5}$ & $3.09\times10^{-3}$ & $6.12\times10^{-4}$ & $3.74\times10^{-3}$ & $11.73$ & $1.19$ \\
                                   &                          & $0.75$ & $6.37$ & $7.27\times10^{-4}$ & $1.31\times10^{-3}$ & $1.13\times10^{-4}$ & $2.14\times10^{-3}$ & $1.01$ & $1.01$\\
        \hline\hline
    \end{tabular}
    \caption{Optimal parameters and infidelity budget for the different spin exchange pulses, all with  $\Omega_{\rm max}/V=7$. The first four pulses use the molecular pair $\ket{N=1}\leftrightarrow\ket{N=2}$ with Rydberg states $n\sim50$, the last one $\ket{N=0}\leftrightarrow\ket{N=1}$, with Rydberg states $n\sim65$. The infidelities are estimated with Monte Carlo simulations that include motion ($\sigma_R\approx33\,\mathrm{n m}$), spontaneous emission ($\Gamma_r=2\pi\times3.39\,\mathrm{kHz}$ and $\Gamma_R=2\pi\times1.49\,\mathrm{kHz}$), and the F\"orster defect ($\sigma_\delta=2\pi\times50\,\mathrm{kHz}$). The last two columns show the ratios between the infidelity computed with a full quantum description of motion (Q) and the one estimated with a classical quasi-static Monte Carlo technique (C), for both the motion alone and the total budget.}
    \label{tab:spinex_infidelity_budget}
\end{table*}

\subsection{Performance}
\label{sec:spinex_performance}

To evaluate the fidelity of our protocol in a realistic scenario, we perform Monte Carlo simulations of the pulse optimized for $\Omega_{\rm max}/V=7$ at two interparticle distances, $R=1\,\mathrm{\mu m}$ and $R=0.75\,\mathrm{\mu m}$. According to the analytical estimates of the previous section, this is the regime where the best solutions are expected. In the simulations we include the decay of the Rydberg states and shot-to-shot noise on two parameters, i.e., the F\"orster defect $\delta=(E_2^M+E_R^A)-(E_1^M+E_r^A)$ of the channel $\ket{1r}\leftrightarrow\ket{2R}$ and the interparticle distance. Both are sampled from Gaussian distributions, with widths $\sigma_\delta=2\pi\times50\,\mathrm{kHz}$ and $\sigma_R\approx33\,\mathrm{nm}$ [see $\sigma_R(T)$ of Eq.~\eqref{eq:sigma_R^2}], respectively.

The results are summarized in Table~\ref{tab:spinex_infidelity_budget}. The robust pulses reduce the error due to motion to $\sim10^{-3}$, or below for $K>1$, even at short distances, and the total error is $1-F<10^{-2}$ for $R=0.75\,\mathrm{\mu m}$. The main remaining limitation of the robust pulses is spontaneous emission, since they are longer than the bare spin exchange. For the same reason, at longer distances, where the effect of motion is smaller, more robust pulses such as $K=3$ perform worse overall than less robust, e.g. $K=1$.

This limitation is due to our choice of Rydberg states with relatively low principal quantum number, $n=50,51$, which have short lifetimes. It can be reduced in two ways, both of which allow Rydberg states with larger $n$ and thus smaller decay rates, $\Gamma\sim n^{-3}$. The first is to use a different pair of molecular states, e.g., from the $N=0$ and $N=1$ manifolds, which have a lower transition frequency. The second is to use a different atomic species, whose energy levels are more widely spaced.

As an example of the first option, we keep the same species as in this work, NaCs and Cs, and use a pair of molecular states from the $N=0$ and $N=1$ manifolds, such as $\ket{N=0,m_N=0}$ and $\ket{N=1,m_N=0}$. The molecular transition dipole moment increases by $28\%$, to $d_M=1.0\,ea_0$, and the transition frequency decreases to $2\pi\times3.47\,\mathrm{GHz}$. Rydberg states with larger $n$ can then be used, e.g., $\ket{r}=\ket{64D_{3/2},m_j=1/2}$ and $\ket{R}=\ket{65P_{1/2},m_j=1/2}$, which are resonant with the molecular pair at $E_{\rm dc}\approx 35\,\mathrm{V/m}$. This Rydberg pair has a transition dipole moment $d_A=2637\,ea_0$, i.e., $68\%$ larger than before, and decay rates $\Gamma_r=2\pi\times1.74\,\mathrm{kHz}$ and $\Gamma_R=2\pi\times0.86\,\mathrm{kHz}$, i.e., almost half of the previous ones. Both effects reduce the decay error: the larger dipole moments give a larger interaction strength $V$, and hence shorter pulses, and the Rydberg states live longer. With this choice, we obtain smaller total infidelities, e.g., $1-F=2.14\times10^{-3}$ at $R=0.75\,\mathrm{\mu m}$, which are still limited by decay.

\subsection{Quantum treatment of the atom--molecule motion}
\label{sec:quantum_motion}

The robustness conditions of Sec.~\ref{sec:motion_robustness} are derived assuming that the relative motion of the molecule and the atom is quasi-static, i.e., that in each shot the interaction takes a constant value $V(1+\delta V)$, sampled from a distribution whose width is given by Eq.~\eqref{eq:sigma_R^2}. The simulations of the previous section use the same quasi-static error model. However, this picture neglects two effects. First, the interparticle distance $R(t)$ changes during the pulse, since the atom moves freely and the molecule oscillates in its tweezer. Second, the positions of the two particles are quantum operators, and so is $\delta V$, which depends on them. During the dipolar interaction the internal and motional states therefore become entangled, and once the motion is traced out, this entanglement leads to dephasing of the internal state. To test the quasi-static picture, we treat the motion along the interparticle axis as a quantum degree of freedom and describe the optical traps as harmonic oscillators, following Refs.~\cite{Bergonzoni2025,Bergonzoni2026}.

Let $x_M$ and $x_A$ be the position operators of the molecule and of the atom along the interparticle axis $x$, measured from the centers of their traps. The deviation from the nominal interparticle distance is $\Delta R=x_A-x_M$, so the distance is $R+\Delta R$, and to first order the relative variation of the interaction strength is $\delta V\approx-3\Delta R/R$. Including the motional degrees of freedom, the Hamiltonian reads
\begin{align}
    \nonumber
    H = & H_{\rm MW}(t) + H_\Gamma + \delta\ket{2R}\bra{2R}\\
    \nonumber
    & + V\left(\ket{1r}\bra{2R} + \mathrm{h.c.}\right) f_3(\Delta R)\\
    \nonumber
    & + \sum_{i,j} U_{ij} \ket{ij}\bra{ij} f_6(\Delta R)\\
    &+ \frac{p_M^2}{2m_M} + \frac{1}{2}m_M\omega_M^2x_M^2 +  \frac{p_A^2}{2m_A}  ,
    \label{eq:Hquantum}
\end{align}
where $H_{\rm MW}$ is the microwave drive of Eq.~\eqref{eq:HMW}, $H_\Gamma$ is the decay term of Eq.~\eqref{eq:Hdecay}, $V$ and $U_{ij}$ are evaluated at the nominal distance $R$, and
\begin{equation}
    f_n(\Delta R)=\left(\frac{R}{R+\Delta R}\right)^{n}\approx1-n\frac{\Delta R}{R}+\mathcal{O}\left(\left(\Delta R/R\right)^2\right)
    \label{eq:fn}
\end{equation}
describes the dependence of the interactions on the distance. In the simulations we use the exact function of the operator $\Delta R$, not its expansion.

The last line of Eq.~\eqref{eq:Hquantum} describes the motion. Here $p_\alpha$ is the momentum along $x$ and $m_\alpha$ the mass of the molecule ($\alpha=M$) and of the atom ($\alpha=A$). Since the molecule remains trapped, while the atom is released at the start of the pulse, only the molecule has a trapping potential, $m_M\omega_M^2x_M^2/2$. We write the position operators as $x_\alpha = (a_\alpha+a_\alpha^\dagger) / \sqrt{2m_\alpha\omega_\alpha}$, in the Fock basis $\{\ket{n_\alpha}\}$ of the respective tweezer. In this basis, the motion of the molecule is described by $\omega_M a_M^\dagger a_M$, up to a constant. The kinetic energy of the free atom instead reads $p_A^2/(2m_A)=(\omega_A/4)(2a_A^\dagger a_A+1-a_A^2-a_A^{\dagger 2})$, which couples Fock states that differ by two quanta.

We assume that both particles start in a thermal state of their tweezers, with the internal state in the pure state $\ket{1r}$. The initial state of the spin exchange is then
\begin{equation}
    \rho_0=\sum_{n_M,n_A} b_{n_M}b_{n_A}\ket{1r}\bra{1r} \otimes \ket{n_M n_A}\bra{n_M n_A},
    \label{eq:rho0}
\end{equation}
with the Boltzmann factors
\begin{equation}
    b_n=\left(1-e^{-\omega/T_{\rm th}}\right)e^{-n\omega/T_{\rm th}},
\end{equation}
where $T_{\rm th}$ is the temperature and $\omega=\omega_M,\omega_A$ the trap frequency of the respective particle.

For each initial pair $\ket{n_Mn_A}$, we propagate the state with the Hamiltonian of Eq.~\eqref{eq:Hquantum} and the robust pulses of Sec.~\ref{sec:spinex_robust_pulses}, with propagator $U(T)$. At the end of the pulse we trace out the motion. The resulting internal state is mixed, and we compare it with the pure target state $\ket{2R}$. To do so, we use the Uhlmann fidelity, which generalizes Eq.~\eqref{eq:fidelity_spinex} to mixed states~\cite{Jozsa1994,Bergonzoni2026}. Since the target is pure, the Uhlmann fidelity reduces to the average fidelity
\begin{equation}
    \langle F\rangle=\sum_{n_M,n_A} b_{n_M}b_{n_A}F_{n_Mn_A},
    \label{eq:Fquantum}
\end{equation}
where $F_{n_Mn_A}$ is the fidelity of the pulse for the initial motional state 
\begin{equation}
F_{n_Mn_A}=\sum_{n_M',n_A'}\left|\bra{ 2R;n_M'n_A'}U(T)\ket{1r;n_Mn_A}\right|^2.
\end{equation}
Because of $H_\Gamma$, the propagator $U(T)$ is not unitary, and, as in the classical simulations, the population lost by decay counts as infidelity. The F\"orster defect $\delta$ does not depend on the motion, and we keep it as a quasi-static Gaussian variable of width $\sigma_\delta$.

In the simulations we use $T_{\rm th}=3\,\mu\mathrm{K}$ and $\omega_M=\omega_A=2\pi\times100\,\mathrm{kHz}$, which correspond to a mean occupation $\bar n\approx0.25$ for both particles. The two particles are initially uncorrelated, each in a thermal state of its own trap, and each oscillator is truncated to $10$ Fock levels.

The results are shown in the last two columns of Table~\ref{tab:spinex_infidelity_budget}. There we give the ratio Q/C between the infidelity obtained with the quantum treatment of the motion (Q) and the one obtained with the classical quasi-static Monte Carlo method (C), including either only the motion (mot) or all sources of error (tot).

For the time-optimal pulses and for the $K=1$ robust pulses, we find $\mathrm{(Q/C)_{mot}}\approx1$, within $\sim20\%$, in all the cases considered. The quasi-static approximation, which we use both in the optimization and in the final evaluation of the fidelity, is therefore accurate.

For $K>1$, instead, $\mathrm{(Q/C)_{mot}}$ increases, in particular for the longest pulses, i.e., at $R=1\,\mathrm{\mu m}$ and for the $\ket{N=1}\leftrightarrow\ket{N=2}$ channel. Since the robustness conditions of Sec.~\ref{sec:motion_robustness} assume a static $\delta V$, this means that for $K>1$ the quasi-static assumption is no longer accurate, and the higher robustness orders are only partially effective. In the quantum treatment, the motional error saturates at $\sim2\times10^{-3}$ for $K\geq1$, and it even increases for $K = 3$ at $R=1\,\mathrm{\mu m}$, where the pulse is longest and $\mathrm{(Q/C)_{mot}}>10$.

However, the ratio of the total infidelities remains close to $1$ for all pulses, $\mathrm{(Q/C)_{tot}}<1.5$. The main limitation of the robust pulses is therefore still the decay, whose contribution is the same in both simulations. Note also that the large values of $\mathrm{(Q/C)_{mot}}$ for $K>1$ are mainly due to the very small motional infidelities $\langle1-F\rangle_{\rm mot}\sim10^{-5}$--$10^{-4}$ obtained with the classical method, which appear in the denominator. The absolute difference between the motional infidelities of the two methods is smaller than the decay error, and it does not change the conclusions on the optimal $K$.

\section{Molecule-Atom CZ gate}
\label{sec:2CZ}

In this section, we discuss the realization of a motion-robust CZ gate between an atom and a molecule, relying on resonant dipole-dipole interactions. Section~\ref{sec:2CZ_preliminary} presents the protocol, the decomposition of the Hamiltonian, and defines the fidelity used as the figure of merit throughout the section. Section~\ref{sec:2CZ_pulses} introduces a set of time-optimal and motion-robust pulses that reduce the sensitivity of the CZ fidelity to interaction fluctuations by several orders of magnitude, giving also a physical intuition of how they work. Section~\ref{sec:2CZ_analytic} provides an analytical understanding of the time-optimal and robust pulse durations as a function of the ratio of the two relevant energy scales, $V/\Omega_{\rm max}$.  Section~\ref{sec:2CZ_performance} discusses the performance of these pulses in the presence of motion, spontaneous emission, and F\"orster resonance errors, showing that infidelities $1-F\lesssim 10^{-2}$ are achievable (down to $1-F=1.64\times10^{-3}$).

\subsection{Protocol and figure of merit}
\label{sec:2CZ_preliminary}

Consider a molecule and an atom separated by a distance $R$. The goal of this section is to design a protocol that realizes a full entangling gate between an atom and a molecule, in particular a CZ gate.

\begin{figure*}
    \centering
    \includegraphics[width=\linewidth]{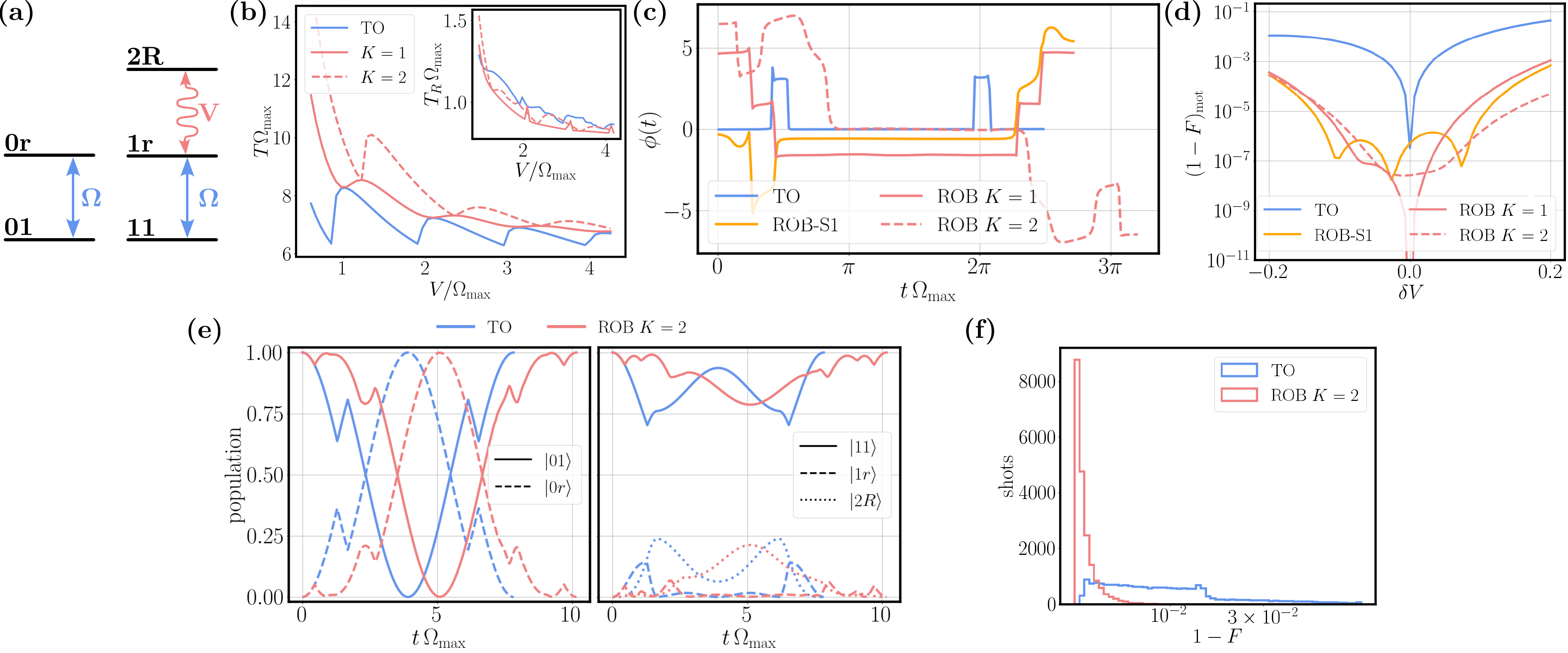}
    \caption{Molecule-Atom CZ gate pulses for $R=1\,\mathrm{\mu m}$ and $\Omega_{\rm max}=2\pi\times1\,\mathrm{MHz}$. \textbf{(a)} Level schemes of the two subspaces in which the full Hamiltonian decouples.  \textbf{(b)} Optimal pulse duration $T$ as a function of the interaction strength $V$, both in $\Omega_{\rm max}$ units. In the inset, the time spent in the Rydberg states $\ket{r}$ and $\ket{R}$, i.e.  $T_R=\tau_r+\tau_R$. \textbf{(c)} The time-optimal (TO) and robust (ROB) pulses. \textbf{(d)} Infidelity $1-F$ as a function of relative variations $\delta V$ of the dipole interaction strength for the time-optimal and robust pulses. \textbf{(e)} State population evolution in the two subspaces, and under the time-optimal and $K=2$ robust pulses.   \textbf{(f)} Distribution of the infidelity in a Monte Carlo simulation with 20000 shots.}
    \label{fig:2CZ_pulses}
\end{figure*}

From the scheme in Fig.~\hyperref[fig:2CZ_pulses]{\ref{fig:2CZ_pulses}(a)}, we can see that the dynamics of the computational states is governed by a block-diagonal Hamiltonian with two independent subspaces. In the following $\Omega$ denotes the Rabi frequency of the laser addressing resonantly the atomic transition $\ket{1}_A\leftrightarrow\ket{r}_A$, $V$ the coupling strength of the resonant dipole-dipole interaction and $U_{ij}$ the vdW interactions for the molecule-atom pair state $\ket{ij}$. The subspace $\{\ket{01}, \ket{0r}\}$ [see Fig.~\hyperref[fig:2CZ_pulses]{\ref{fig:2CZ_pulses}(a)}] evolves according to
\begin{equation}
    \label{eq:H_01_2CZ}
    H_{01} =
    \begin{pmatrix}
    0 & \Omega/2 \\
    \Omega^*/2 & U_{0r}
    \end{pmatrix}.
\end{equation}
The subspace $\{\ket{11}, \ket{1r}, \ket{2R}\}$ [see Fig.~\hyperref[fig:2CZ_pulses]{\ref{fig:2CZ_pulses}(a)}] evolves according to
\begin{equation}
    \label{eq:H_11_2CZ}
    H_{11} =
    \begin{pmatrix}
    0 & \Omega/2 & 0 \\
    \Omega^*/2 & U_{1r} & V \\
    0 & V & U_{2R} 
    \end{pmatrix},
\end{equation}

The target unitary is a CZ gate between the molecule and the atom. The action of such a gate on a basis state $\ket{ma}$, with $m,a\in\{0,1\}$ denoting the states of the molecule and the atom respectively, is
\begin{equation}
    \label{eq:target_2CZ}
    \ket{ma}\to\exp[ima\pi+i\theta a]\ket{ma}
\end{equation}
for an arbitrary phase on the atom qubit $\theta\in[0,2\pi]$. As a figure of merit for how closely our pulse reproduces the target dynamics, we use the Bell-state fidelity
\begin{equation}
    \label{eq:bell_fidelity_2CZ}
    F=\frac{1}{16}\left|\sum_{m,a}\braket{\psi_T^{m,a}|U(T)|ma}\right|^2,
\end{equation}
where $\ket{\psi_T^{m,a}}$ is precisely the target state in Eq.~\eqref{eq:target_2CZ} and $U(T)$ is the evolution operator obtained by propagating the Hamiltonians in Eqs.~\eqref{eq:H_01_2CZ} and~\eqref{eq:H_11_2CZ} for a given choice of the driving field. The Bell-state fidelity in Eq.~\eqref{eq:bell_fidelity_2CZ} evolves each state $\ket{ma}$ of the computational basis independently and checks its overlap with the target state $\ket{\psi_T^{m,a}}$, also ensuring that they all pick up the same phase, and thus that superpositions of basis states are preserved.

\subsection{Time-optimal and robust pulses}
\label{sec:2CZ_pulses}

The control parameters optimized in this protocol are the Rabi frequency $\Omega(t)=|\Omega(t)|\exp[i\phi(t)]$ of the laser drive and the phase $\theta$ [see Eq.~\eqref{eq:target_2CZ}]. We fix the amplitude at $|\Omega(t)|=\Omega_{\rm max}$ and optimize the phases $\phi(t)$ and $\theta$ with the GRAPE algorithm described in Sec.~\ref{sec:numerical_optimization}. The Rabi frequency $\Omega_{\rm max}$ sets the natural energy scale of the Rydberg excitation, and hence of the generation of entanglement. In this section we therefore express both the pulse duration and the interaction strength in units of $\Omega_{\rm max}$. We consider interaction strengths $V\in[0.5,5]\,\Omega_{\rm max}$, which is a reasonable range since, for the states specified in Sec.~\ref{sec:framework}, $V=2\pi\times1$--$10\,\mathrm{MHz}$ at interparticle distances $R=0.5$--$1\,\mathrm{\mu m}$.

We first optimize time-optimal pulses, without any robustness constraint. The optimal pulse duration is the shortest time for which GRAPE converges to a pulse with (numerically) zero infidelity~\cite{Jandura2022}. Both the optimal phase profile and the optimal duration depend on the ratio $V/\Omega_{\rm max}$. Figure~\hyperref[fig:2CZ_pulses]{\ref{fig:2CZ_pulses}(b)} shows the optimal pulse duration $T$ as a function of $V/\Omega_{\rm max}$. The duration is not monotonic in $V/\Omega_{\rm max}$, but it generally decreases as the interaction increases. In the blockade regime, $V/\Omega_{\rm max}\gg1$, it converges to $T\Omega_{\rm max}=2\pi$.

As an example, we fix $V/\Omega_{\rm max}=1.24$, which for our choice of states corresponds to a molecule-atom distance $R=1\,\mathrm{\mu m}$ and a Rabi frequency $\Omega_{\rm max}=2\pi\times1\,\mathrm{MHz}$. The time-optimal pulse has duration $T\Omega_{\rm max}=7.83$, and its phase is shown in Fig.~\hyperref[fig:2CZ_pulses]{\ref{fig:2CZ_pulses}(c)} (blue line).

The phase of this pulse is simple. It is constant, except for two short intervals in which it jumps by $\pi$, and this allows us to understand how the pulse works. Reference~\cite{Zhang2022} showed that in the blockade regime, $V\gg\Omega_{\rm max}$, a CZ gate in a similar setup is essentially a $2\pi$ pulse on the atomic transition $\ket{1}_A\leftrightarrow\ket{r}_A$. This pulse gives a phase $-1$ to the state $\ket{01}$ [see Sec.~\ref{sec:2CZ_analytic} for more details]. In the $\ket{11}$ subspace, instead, the relevant state is the dark eigenstate $\ket{v_0}\propto-2V\ket{11}+\Omega\ket{2R}$ [see Eq.~\eqref{eq:H_11_2CZ}], which has zero eigenvalue and therefore does not acquire any phase during the evolution. For $V\gg\Omega_{\rm max}$, the computational state coincides with the dark state, $\ket{11}\approx\ket{v_0}$, and it does not acquire any phase either.

In this work, however, $V$ is not much larger than $\Omega_{\rm max}$, and the computational state $\ket{11}$ only partially overlaps with the dark state $\ket{v_0}$, e.g., by $86\%$ for $V=1.24\,\Omega_{\rm max}$. The state $\ket{11}$ also has components along the other two eigenstates, which have nonzero eigenvalues. It therefore acquires an unwanted phase, and part of its population leaks to $\ket{1r}$ and $\ket{2R}$. Both effects are canceled by changing the sign of $\Omega$, similarly to a spin echo. The $\pi$ jumps of the phase in Fig.~\hyperref[fig:2CZ_pulses]{\ref{fig:2CZ_pulses}(c)} (blue line) correspond exactly to $\Omega\to-\Omega$. During each of the two inversions, which last a time $\tau$, the evolution of the unwanted components is reversed. Each inversion thus cancels the evolution of a time $\tau$ in addition to its own duration, so the total duration is $T\Omega_{\rm max}=2\pi+4\tau$. This is consistent with $T\Omega_{\rm max}=7.83$, with $\tau\Omega_{\rm max}\approx0.39$.

Since the protocol operates outside the blockade regime, it is also sensitive to fluctuations $\delta V$ of the interaction strength. To reduce this sensitivity, we optimize motion-robust pulses with the sampling and derivative methods of Sec.~\ref{sec:numerical_optimization}. Figure~\hyperref[fig:2CZ_pulses]{\ref{fig:2CZ_pulses}(c)} shows the $K=1$ derivative pulse (red line) and the sampling pulse (orange line), both with duration $T\Omega_{\rm max}=8.55$. These pulses are $9\%$ longer than the time-optimal one, but they are much more robust against fluctuations of the interaction strength, as shown in Fig.~\hyperref[fig:2CZ_pulses]{\ref{fig:2CZ_pulses}(d)}. For example, for $\delta V=0.1$, i.e., a $10\%$ increase of $V$, the infidelity of the time-optimal pulse is $(1-F)_{\rm mot}=1.1\times10^{-2}$, while for the derivative and sampling pulses it is $(1-F)_{\rm mot}=3.3\times10^{-5}$ and $(1-F)_{\rm mot}=4.7\times10^{-6}$, respectively, i.e., more than two orders of magnitude lower.

Unlike in the spin exchange [see Sec.~\ref{sec:spinex_robust_pulses}], here the sampling and derivative methods give a similar robustness [see Fig.~\hyperref[fig:2CZ_pulses]{\ref{fig:2CZ_pulses}(d)}], with the sampling method slightly better at larger $\delta V$. The two infidelity curves also have a different shape. The derivative pulse has its minimum at $\delta V=0$, while the infidelity of the sampling pulse has two minima, at $\delta V\approx\pm0.07$, and a small maximum at $\delta V=0$. On the other hand, the derivative pulse has a simpler phase profile [see Fig.~\hyperref[fig:2CZ_pulses]{\ref{fig:2CZ_pulses}(c)}].

\subsection{Analytical understanding of the pulse duration}
\label{sec:2CZ_analytic}

In this section we give an analytical explanation of the behavior of the time-optimal and robust pulses in Fig.~\hyperref[fig:2CZ_pulses]{\ref{fig:2CZ_pulses}(b)}. We explain two features. First, a simple $2\pi$ pulse implements a CZ gate exactly for a discrete set of ratios $V/\Omega_{\rm max}\approx0.87,\,1.94,\,2.96,\,3.97,\dots$. Second, the maxima of the curve for perturbative order $K$ coincide with the minima of the curve for order $K+1$. Here $K=0$ denotes the time-optimal pulse of Sec.~\ref{sec:time_optimal}, and $K=1,2,\dots$ the robust pulses of Sec.~\ref{sec:derivative_method_rob}.

We consider the molecule-atom configuration. The total Hamiltonian is block diagonal, and only two sectors evolve nontrivially, i.e., $\{\ket{01}, \ket{0r}\}$ and $\{\ket{11}, \ket{1r}, \ket{2R}\}$, with the Hamiltonians $H_{01}$ of Eq.~\eqref{eq:H_01_2CZ} and $H_{11}$ of Eq.~\eqref{eq:H_11_2CZ}, respectively. To realize a CZ gate, the phases $\theta_{ij}$ acquired by the computational states $\ket{ij}$ must satisfy $\Phi_{\rm CZ}=\theta_{11}-\theta_{10}-\theta_{01}+\theta_{00}=\pi \,\mathrm{mod}\,2\pi$. Since the states $\ket{00}$ and $\ket{10}$ do not evolve, we set $\theta_{00}=\theta_{10}=0$, and we require $\theta_{01}=\pi$ and $\theta_{11}=0$.

The first condition is fulfilled by a $2\pi$ pulse, i.e., a pulse with constant amplitude $\Omega_{\rm max}$ and duration $T\Omega_{\rm max}=2\pi$. This pulse excites $\ket{01}$ to $\ket{0r}$ and brings it back to $\ket{01}$ with a phase $-1$, so that $\theta_{01}=\pi$.

To discuss the second condition, we need the eigenvectors and eigenvalues of $H_{11}$,

\begin{align}
    \label{eq:v_0}
    \ket{v_0} &= \frac{-2V\ket{11} + \Omega_{\rm max} \ket{2R}}{\mathcal{N}}, \quad \lambda_0=0\\
    \ket{v_\pm} &= \frac{\Omega_{\rm max}}{\sqrt{2}\mathcal{N}}\ket{11} \pm \frac{1}{\sqrt{2}} \ket{1r} + \frac{\sqrt{2}V}{\mathcal{N}}\ket{2R}, \quad \lambda_\pm=\pm\frac{\mathcal{N}}{2}
\end{align}
with $\mathcal{N}=\sqrt{\Omega_{\rm max}^2+4V^2}$. In this basis, the computational state reads
\begin{equation}
    \ket{11} = -\frac{2V}{\mathcal{N}}\ket{v_0} + \frac{\Omega}{\sqrt{2}\mathcal{N}}\left(\ket{v_+} + \ket{v_-} \right).
\end{equation}
During a pulse of constant amplitude and duration $T$, the states $\ket{v_\pm}$ acquire the phases $\exp(- i\lambda_{\pm}T)=\exp(\mp i \mathcal{N}T/2)$, while the dark state $\ket{v_0}$, which has zero eigenvalue, acquires no phase.

In the blockade regime, $V\gg\Omega$, the computational state is almost equal to the dark state, $\ket{11}\approx\ket{v_0}$. It therefore stays in this eigenstate during the evolution and acquires no phase, i.e., the excitation to the Rydberg states is suppressed by the energy shift due to the dipole-dipole interaction. The same holds if the Rabi frequency is switched on adiabatically. In both cases $\theta_{11}=0$, and the pulse implements a CZ gate.

Outside the blockade regime, $V/\Omega\sim1$, the state $\ket{11}$ also has components along $\ket{v_\pm}$, and in general it acquires a phase. However, if $\exp(- i\lambda_{\pm}T)=1=\exp(i2k\pi)$, with $k\in\mathbb{Z}$, the states $\ket{v_\pm}$ also return to themselves without any phase, and again $\theta_{11}=0$. For a $2\pi$ pulse, $T=2\pi/\Omega_{\rm max}$, the condition $\lambda_\pm T=2k\pi$ gives
\begin{equation}
    \label{eq:V/Omega=minima}
    \frac{V}{\Omega_{\rm max}} = \frac{\sqrt{4k^2-1}}{2}.
\end{equation}
There is therefore a discrete set of finite ratios $V/\Omega_{\rm max}$ for which a simple $2\pi$ pulse implements an exact CZ gate. These ratios correspond to the minima of the time-optimal curve (blue line) in Fig.~\hyperref[fig:2CZ_pulses]{\ref{fig:2CZ_pulses}(b)}, which are located at $V/\Omega_{\rm max}\approx0.85,\,1.90,\,2.95,\,3.94,\dots$ for $k=1,2,3,4,\dots$. The small differences with respect to Eq.~\eqref{eq:V/Omega=minima} are due to the vdW shifts, which are included in the optimization but not in Eq.~\eqref{eq:V/Omega=minima}. A similar result was found in Ref.~\cite{Wang2022} for an atom-mediated iSWAP gate between molecules at finite $V/\Omega_{\rm max}$.

The local maxima of the time-optimal curve correspond to longer pulses, and one would naively expect them to be less favorable than the minima of Eq.~\eqref{eq:V/Omega=minima}. However, they turn out to be more favorable, because the time-optimal pulses at these points are already robust to first order. At a local maximum the curve is flat, so to first order the duration, and also the shape, of the pulse does not change with $V/\Omega_{\rm max}$, and hence with the motion. The numerical results confirm this. The solid red line in Fig.~\hyperref[fig:2CZ_pulses]{\ref{fig:2CZ_pulses}(b)} shows the duration of the $K=1$ robust pulses, and its minima coincide with the local maxima of the time-optimal curve. In the same way, the local maxima of the $K=1$ curve coincide with the local minima of the $K=2$ curve.

\subsection{Performance}
\label{sec:2CZ_performance}

To evaluate the fidelity of our protocol in a realistic scenario, we perform Monte Carlo simulations of the pulse optimized for $V/\Omega_{\rm max}=1.24$ at an interparticle distance $R=1\,\mathrm{\mu m}$. In the simulations we include the decay of the Rydberg states and shot-to-shot noise on two parameters, i.e., the F\"orster defect $\delta=(E_2^M+E_R^A)-(E_1^M+E_r^A)$ of the channel $\ket{1r}\leftrightarrow\ket{2R}$ and the interparticle distance. Both are sampled from Gaussian distributions, with widths $\sigma_\delta=2\pi\times50\,\mathrm{kHz}$ and $\sigma_R\approx33$--$35\,\mathrm{nm}$ [see $\sigma_{R}(T)$ in Eq.~\eqref{eq:sigma_R^2}], respectively.

Figure~\hyperref[fig:2CZ_pulses]{\ref{fig:2CZ_pulses}(f)} shows the distribution of the infidelity over the Monte Carlo shots for the different pulses, and the average infidelities are given in Table~\ref{tab:2CZ_infidelity_budget}.

For the time-optimal pulse, the average infidelity is $1-F>10^{-2}$. Most of it, $68\%$, is due to motion. The motion also makes the distribution broad, with a long tail towards large infidelities [blue line in Fig.~\hyperref[fig:2CZ_pulses]{\ref{fig:2CZ_pulses}(f)}].

The $K=1$ robust pulse reduces the infidelity by a factor of three, to $1-F=3.94\times10^{-3}$. The motional contribution almost disappears from the error budget, $\langle1-F\rangle_{\rm mot}=3.02\times10^{-4}$, and the distribution becomes narrow [red line in Fig.~\hyperref[fig:2CZ_pulses]{\ref{fig:2CZ_pulses}(f)}]. The main remaining source of error is then the decay of the Rydberg states.

The decay error is almost the same for the two pulses, since they spend similar times in the Rydberg states. For the time-optimal pulse, $\tau_r\Omega_{\rm max}=0.96$ and $\tau_R\Omega_{\rm max}=0.21$, and for the $K=1$ robust pulse, $\tau_r\Omega_{\rm max}=0.86$ and $\tau_R\Omega_{\rm max}=0.18$. The decay rates $\Gamma_r$ and $\Gamma_R$ are relatively large, since we use Rydberg states with low principal quantum number, $n\sim50$. The decay therefore sets a lower bound $\tau_r\Gamma_r+\tau_R\Gamma_R$ on the infidelity of the robust pulses, which is visible as the left edge of the distribution in Fig.~\hyperref[fig:2CZ_pulses]{\ref{fig:2CZ_pulses}(f)}.

The infidelity can be reduced further by increasing the interaction strength $V$, i.e., by reducing the interparticle distance $R$. At shorter distances the effect of motion is larger, but it can be compensated by the robust pulses, and at the same time the pulses become shorter [see Fig.~\hyperref[fig:2CZ_pulses]{\ref{fig:2CZ_pulses}(b)}]. As an example, we consider $R=0.75\,\mathrm{\mu m}$ and $\Omega_{\rm max}=2\pi\times2.19\,\mathrm{MHz}$, i.e., $V/\Omega_{\rm max}=1.34$. This value corresponds to a local maximum of the $K=2$ curve (dashed red line in Fig.~\hyperref[fig:2CZ_pulses]{\ref{fig:2CZ_pulses}(b)}), and hence to a local minimum of the $K=3$ curve (not shown). The robust pulse has duration $T\Omega_{\rm max}=10.8$ and a total infidelity $1-F=1.64\times10^{-3}$. Placing the particles even closer to each other, and increasing the Rabi frequency at the same time, can further improve the fidelity.

Finally, as in Sec.~\ref{sec:quantum_motion} for the spin exchange, we also treat the molecule--atom motion quantum mechanically. The optical traps are described as harmonic oscillators, and $\delta V$ is a quantum operator that depends on the positions of the molecule and of the atom, not a quasi-static scalar parameter. The last two columns of Table~\ref{tab:2CZ_infidelity_budget} give the ratio Q/C between the infidelity obtained with the quantum treatment of the motion (Q) and the one obtained with the classical quasi-static Monte Carlo method (C), including either only the motion (mot) or all sources of error (tot).

For most pulses, $\mathrm{(Q/C)_{mot}}\approx1$. The quasi-static approximation, which we use both in the optimization and in the final evaluation of the fidelity, is therefore accurate.

Larger deviations, e.g., $\mathrm{(Q/C)_{mot}}\approx2$, appear for $K>1$ at $R=1\,\mathrm{\mu m}$. In these cases the classical motional infidelity in the denominator is very small, $\langle1-F\rangle_{\rm mot}\sim10^{-5}$--$10^{-4}$. The absolute difference between the two estimates is therefore small compared with the decay error, and the ratio of the total infidelities remains close to one, $\mathrm{(Q/C)_{tot}}\approx1$, for all protocols.

For some pulses, e.g., $K=2$ at $R=0.75\,\mathrm{\mu m}$, we even find $\mathrm{(Q/C)_{mot}}<1$, i.e., the classical simulation slightly overestimates the effect of motion.

\begin{table*}[t]
    \centering
    \begin{tabular}{ccccc|ccc|c|cc}
        \hline\hline
        $V/\Omega_{\rm max}$ &  $R$ ($\mu$m) & $\Omega_{\rm max}/2\pi$ (MHz) & Pulse & $T\Omega_{\rm max}$ & $\langle1-F\rangle_{\rm mot}$ & $(1-F)_{\rm decay}$ & $\langle1-F\rangle_{\rm F\ddot{o}rster}$ & $(1-F)_{\rm tot}$ & $\mathrm{(Q/C)_{mot}}$ & $\mathrm{(Q/C)_{tot}}$ \\
        \hline
        \multirow{5}{*}{$1.24$}  & \multirow{5}{*}{$1$} & \multirow{5}{*}{$1$} & TO & $7.83$ & $8.63\times10^{-3}$ & $3.58\times10^{-3}$ & $6.3\times10^{-4}$  & $1.26\times10^{-2}$ & 1.01 & 1.01 \\
               & & & ROB-S & $8.55$ & $2.06\times10^{-4}$ & $3.24\times10^{-3}$ & $3.38\times10^{-4}$ & $3.83\times10^{-3}$ & 1.36 & 1.02 \\
               & & & ROB $K=1$ & $8.55$ & $3.02\times10^{-4}$ & $3.24\times10^{-3}$ & $3.37\times10^{-4}$ & $3.94\times10^{-3}$ & 1.30 & 1.02 \\
               & & & ROB $K=2$ & $10.16$ & $2.89\times10^{-5}$ & $3.32\times10^{-3}$ & $2.92\times10^{-4}$ & $3.68\times10^{-3}$ & 2.03 & 1.01 \\
               & & & ROB $K=3$ & $10.61$ & $5.06\times10^{-5}$ & $3.49\times10^{-3}$ & $2.64\times10^{-4}$ & $3.85\times10^{-3}$ & 1.63 & 1.01 \\
        \hline
        \multirow{4}{*}{$1.34$}  & \multirow{4}{*}{$0.75$} & \multirow{4}{*}{$2.19$} & TO & $7.57$ &  $1.81\times10^{-2}$ & $1.63\times10^{-3}$ & $1.36\times10^{-4}$  & $1.98\times10^{-2}$ & 1.01 & 1.01 \\
                & & & ROB $K=1$ & $8.44$ & $2.04\times10^{-3}$ & $1.46\times10^{-3}$ & $5.25\times10^{-5}$ & $3.57\times10^{-3}$ & 0.99 & 0.99 \\
                & & & ROB $K=2$ & $10.31$ & $5.20\times10^{-4}$ & $1.58\times10^{-3}$ & $4.26\times10^{-5}$ & $2.15\times10^{-3}$ & 0.85 & 0.97 \\
                & & & ROB $K=3$ & $10.8$ & $5.03\times10^{-5}$ & $1.55\times10^{-3}$ & $5.62\times10^{-5}$ & $1.64\times10^{-3}$ & 1.33 & 1.01 \\
        \hline\hline
    \end{tabular}
    \caption{Optimal parameters and infidelity budget for the different molecule-atom CZ pulses. The infidelities are estimated with Monte Carlo simulations that include motion ($\sigma_R\approx33$--$35\,\mathrm{n m}$), spontaneous emission ($\Gamma_r=2\pi\times3.39\,\mathrm{kHz}$ and $\Gamma_R=2\pi\times1.49\,\mathrm{kHz}$), and the F\"orster defect ($\sigma_\delta=2\pi\times50\,\mathrm{kHz}$). The last two columns show the ratios between the infidelity computed with a full quantum description of motion (Q) and the one estimated with a classical quasi-static Monte Carlo technique (C), for both the motion alone and the total budget.}
    \label{tab:2CZ_infidelity_budget}
\end{table*}

\section{Molecule-Atom-Molecule CZ gate}
\label{sec:3CZ}

In this section we discuss a motion-robust CZ gate between two molecules, mediated by a Rydberg atom placed between them and based on resonant dipole-dipole interactions. In Sec.~\ref{sec:3CZ_preliminary} we describe the protocol and the decomposition of the Hamiltonian, and we define the fidelity used throughout the section. In Sec.~\ref{sec:3CZ_pulses} we present time-optimal and motion-robust pulses, and show that the robust pulses reduce the sensitivity of the fidelity to fluctuations of the interaction by several orders of magnitude. In Sec.~\ref{sec:3CZ_performance} we evaluate the performance of these pulses in the presence of motion, Rydberg decay and fluctuations of the F\"orster resonance, and we show that infidelities $1-F\lesssim 10^{-2}$ can be reached (down to $1-F=4.00\times10^{-3}$).

\subsection{Protocol and figure of merit}
\label{sec:3CZ_preliminary}

Consider two molecules separated by a distance $2R$, with an atom placed exactly in the middle and initialized in the state $\ket{1}_A$. The molecules can interact directly with each other via dipole-dipole interactions, but due to their limited dipole moments, the time required to build up entanglement is long, of the order of milliseconds. The goal of this section is to design a protocol that uses the intermediate ancillary atom to mediate strong interactions and enable fast entanglement~\cite{Bergonzoni2026bus}.

From the scheme in Fig.~\hyperref[fig:level_scheme]{\ref{fig:level_scheme}(c)}, we can see that the dynamics of the computational states is governed by a block-diagonal Hamiltonian with three independent subspaces. In the following $\Omega$ denotes the Rabi frequency of the laser addressing resonantly the atomic transition $\ket{1}_A\leftrightarrow\ket{r}_A$, $V$ the coupling strength of the resonant dipole-dipole interaction and $U_{ij}$ the vdW interactions for the molecule-atom pair state $\ket{ij}$.

\begin{figure*}
    \centering
    \includegraphics[width=\linewidth]{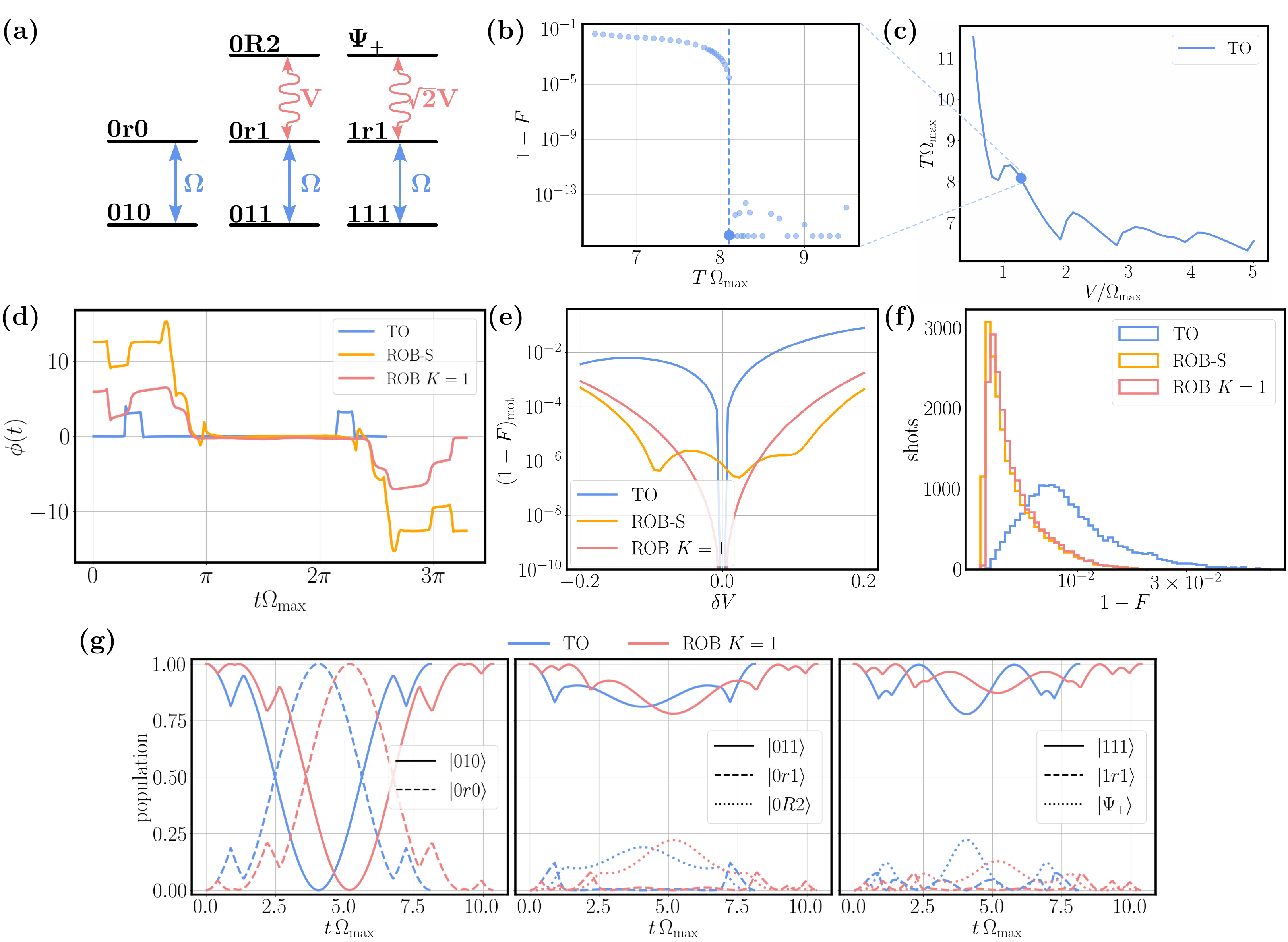}
    \caption{Molecule-Atom-Molecule CZ pulses with $R=1\,\mathrm{\mu m}$ and $\Omega_{\rm max}=2\pi\times1\,\mathrm{MHz}$. \textbf{(a)} Level schemes of the three subspaces in which the full Hamiltonian decouples.  \textbf{(b)} Infidelity $1-F$ as a function of the pulse duration $T$. \textbf{(c)} Optimal pulse duration $T$ as a function of the interaction strength $V$.  \textbf{(d)} The time-optimal (TO) and robust (ROB) pulses. \textbf{(e)} Infidelity $1-F$ as a function of relative variations $\delta V$ of the dipole interaction strength for the time-optimal and robust pulses. \textbf{(f)} Distribution of the infidelity in a Monte Carlo simulation with 20000 shots. \textbf{(g)} State population evolution in the three subspaces, and under the time-optimal and $K=1$ robust pulses.}
    \label{fig:3CZ_pulses}
\end{figure*}

The subspace $\{\ket{010}, \ket{0r0}\}$ [see Fig.~\hyperref[fig:3CZ_pulses]{\ref{fig:3CZ_pulses}(a)}] evolves according to
\begin{equation}
    \label{eq:H_010_3CZ}
    H_{010} =
    \begin{pmatrix}
    0 & \Omega/2 \\
    \Omega^*/2 & 2U_{0r}
    \end{pmatrix}.
\end{equation}
The subspace $\{\ket{011}, \ket{0r1}, \ket{0R2}\}$ [see Fig. \hyperref[fig:3CZ_pulses]{\ref{fig:3CZ_pulses}(a)}] evolves according to
\begin{equation}
    \label{eq:H_011_3CZ}
    H_{011} =
    \begin{pmatrix}
    0 & \Omega/2 & 0 \\
    \Omega^*/2 & U_{0r}+U_{1r} & V \\
    0 & V & U_{0R} + U_{2R}
    \end{pmatrix},
\end{equation}
and is equivalent to the dynamics in the subspace $\{\ket{110}, \ket{1r0}, \ket{2R0}\}$, described by $H_{110}=H_{011}$. Finally, the subspace $\{\ket{111}, \ket{1r1}, \ket{\Psi_+} \}$, with $\ket{\Psi_+}=(\ket{2R1} + \ket{1R2})/\sqrt{2}$ [see Fig. \hyperref[fig:3CZ_pulses]{\ref{fig:3CZ_pulses}(a)}] evolves according to
\begin{equation}
    \label{eq:H_111_3CZ}
    H_{111} =
    \begin{pmatrix}
    0 & \Omega/2 & 0 \\
    \Omega^*/2 & 2U_{1r} & \sqrt{2}V \\
    0 & \sqrt{2}V & U_{2R}+U_{1R}
    \end{pmatrix}.
\end{equation}

The target unitary is a CZ gate between the molecules, while the atom begins the evolution in the state $\ket{1}_A$, and we require it to return to its initial state. The action of such a gate on a basis state $\ket{m_11m_2}$, with $m_1,m_2\in\{0,1\}$ denoting the states of the two molecules, is
\begin{equation}
    \label{eq:target_3CZ}
    \ket{m_11m_2}\to\exp[im_1m_2\pi+i\theta(m_1+m_2)]\ket{m_11m_2}
\end{equation}
for an arbitrary $\theta\in[0,2\pi]$. As a figure of merit for how closely our pulse reproduces the target dynamics, we use the Bell-state fidelity
\begin{equation}
    \label{eq:bell_fidelity_3CZ}
    F=\frac{1}{16}\left|\sum_{m_1,m_2}\braket{\psi_T^{m_1,m_2}|U(T)|m_11m_2}\right|^2,
\end{equation}
where $\ket{\psi_T^{m_1,m_2}}$ is precisely the target state in Eq.~\eqref{eq:target_3CZ} and $U(T)$ is the evolution operator obtained by propagating the Hamiltonians in Eqs.~\eqref{eq:H_010_3CZ}--\eqref{eq:H_111_3CZ} for a given choice of the driving field. The Bell-state fidelity in Eq.~\eqref{eq:bell_fidelity_3CZ} evolves each state $\ket{m_11m_2}$ of the computational basis independently and checks its overlap with the target state $\ket{\psi_T^{m_1,m_2}}$, also ensuring that they all pick up the same phase, and thus that superpositions of basis states are preserved. Moreover, the condition $F=1$ also requires no population leaking out of the computational subspace, in particular the atom returning to $\ket{1}_A$.

\subsection{Time-optimal and motion-robust pulses}
\label{sec:3CZ_pulses}

The optimization follows the same procedure as for the molecule-atom CZ gate [see Sec.~\ref{sec:2CZ}]. We fix the amplitude of the laser drive at $|\Omega(t)|=\Omega_{\rm max}$, and we optimize its phase $\phi(t)$ and the single-qubit phase $\theta$ of Eq.~\eqref{eq:target_3CZ} with GRAPE. As before, we express the pulse duration and the interaction strength in units of $\Omega_{\rm max}$, and we consider $V\in[0.5,5]\,\Omega_{\rm max}$.

The dynamics decouples into the three subspaces shown in Fig.~\hyperref[fig:3CZ_pulses]{\ref{fig:3CZ_pulses}(a)}. In the subspace of $\ket{010}$, neither molecule is in $\ket{1}_M$, and the laser only drives the atom between $\ket{010}$ and $\ket{0r0}$. In the subspace of $\ket{011}$, one molecule is in $\ket{1}_M$, and the dynamics is the same as for the computational state $\ket{11}$ of the molecule-atom pair, with the exchange $\ket{0r1}\leftrightarrow\ket{0R2}$ of strength $V$. The subspace of $\ket{110}$ is equivalent to it. The new element is the subspace of $\ket{111}$, in which the atom is coupled to both molecules. The atom can exchange its excitation with either of them, and the state $\ket{1r1}$ is coupled only to the symmetric combination $\ket{\Psi_+}=(\ket{2R1} + \ket{1R2})/\sqrt{2}$, with the collectively enhanced strength $\sqrt{2}V$ [see Eq.~\eqref{eq:H_111_3CZ}].\\

\textit{Time-optimal pulses.} We first optimize time-optimal pulses, without any robustness constraint. Figure~\hyperref[fig:3CZ_pulses]{\ref{fig:3CZ_pulses}(b)} shows how the time-optimal duration is determined, for $V/\Omega_{\rm max}=1.24$. For each duration $T$ we optimize the pulse and record the lowest infidelity reached by GRAPE. For short durations the infidelity decreases only slowly with $T$, while at $T\Omega_{\rm max}=8.12$ (dashed line) it drops abruptly by many orders of magnitude, down to the numerical precision. For longer durations it remains at this level. This sharp threshold defines the time-optimal duration $T^*$ [see Sec.~\ref{sec:numerical_optimization}]. Repeating this procedure for different interaction strengths gives the curve of Fig.~\hyperref[fig:3CZ_pulses]{\ref{fig:3CZ_pulses}(c)}, where the dot marks $V/\Omega_{\rm max}=1.24$.

As for the molecule-atom gate, the duration generally decreases with $V/\Omega_{\rm max}$ and approaches $T\Omega_{\rm max}=2\pi$ in the blockade regime [see also Ref.~\cite{Zhang2022}], and it has local minima close to the values of Eq.~\eqref{eq:V/Omega=minima} [see Sec.~\ref{sec:2CZ_analytic} and Ref.~\cite{Wang2022}]. Unlike for the pair, however, these minima lie slightly above $T\Omega_{\rm max}=2\pi$. This can be understood from the argument of Sec.~\ref{sec:2CZ_analytic}. A constant $2\pi$ pulse implements the gate exactly only if all the computational states return to themselves with the correct phases. Equation~\eqref{eq:V/Omega=minima} ensures this for $\ket{011}$ and $\ket{110}$, but not for $\ket{111}$, whose ladder has coupling $\sqrt{2}V$. Both conditions cannot be fulfilled at the same time, so the pulse must be slightly longer than $2\pi$.

For $V/\Omega_{\rm max}=1.24$, i.e., $R=1\,\mathrm{\mu m}$ and $\Omega_{\rm max}=2\pi\times1\,\mathrm{MHz}$, the time-optimal pulse is shown in Fig.~\hyperref[fig:3CZ_pulses]{\ref{fig:3CZ_pulses}(d)} (blue line). Its phase is constant except for two jumps by $\pi$, as for the molecule-atom gate, and the same spin-echo argument applies [see Sec.~\ref{sec:2CZ}]. With $T\Omega_{\rm max}=2\pi+4\tau$, each inversion lasts $\tau\Omega_{\rm max}\approx0.46$, slightly longer than for the pair, since here inversions must cancel the unwanted phases in both the $\ket{011}$ and the $\ket{111}$ subspaces.

The populations during the time-optimal pulse are shown in Fig.~\hyperref[fig:3CZ_pulses]{\ref{fig:3CZ_pulses}(g)} (blue lines). In the subspace of $\ket{010}$ [left panel], the atom is fully excited to $\ket{0r0}$ at the middle of the pulse and brought back, as for a $2\pi$ pulse, and the two $\pi$ jumps appear as kinks in the populations. In the subspace of $\ket{011}$ [central panel], the population of $\ket{011}$ remains large during the whole pulse. Part of it is transferred to $\ket{0R2}$, since the dark state $\ket{v_0}\propto-2V\ket{011}+\Omega\ket{0R2}$ contains this state, while the population of $\ket{0r1}$ remains small. The subspace of $\ket{111}$ [right panel] behaves similarly, with the state $\ket{\Psi_+}$ playing the role of $\ket{0R2}$. At the end of the pulse all populations return to the computational states, as required.

\textit{Robust pulses.} Since the protocol operates outside the blockade regime, it is sensitive to fluctuations $\delta V$ of the interaction strength. We therefore optimize motion-robust pulses with the sampling and derivative methods. Figure~\hyperref[fig:3CZ_pulses]{\ref{fig:3CZ_pulses}(d)} shows the $K=1$ derivative pulse (solid red line) and the sampling pulse (orange line), both with duration $T\Omega_{\rm max}=10.37$, i.e., $28\%$ longer than the time-optimal pulse. Both robust pulses keep the main feature of the time-optimal one, i.e., a long central interval in which the phase is almost constant. They differ from it at the beginning and at the end of the pulse, where the phase changes in several steps. These additional phase changes are what makes the pulses insensitive to $\delta V$. The sampling pulse has larger phase excursions than the derivative pulse, while the two have a similar overall structure.

Figure~\hyperref[fig:3CZ_pulses]{\ref{fig:3CZ_pulses}(e)} shows the infidelity as a function of $\delta V$. For the time-optimal pulse the infidelity vanishes only at $\delta V=0$ and rises steeply around it, reaching $(1-F)_{\rm mot} = 1.9\times10^{-2}$ at $\delta V=0.1$. The curve is also asymmetric, since an increase of the interaction is more harmful than a decrease of the same size. For the robust pulses, the infidelity at $\delta V=0.1$ is $(1-F)_{\rm mot} = 3.2\times10^{-5}$ for the derivative pulse and $(1-F)_{\rm mot}= 1.7\times10^{-6}$ for the sampling pulse. The two methods lead to curves of different shape, as for the molecule-atom gate. The derivative pulse has a zero at $\delta V=0$, around which the infidelity grows as $\delta V^4$. The sampling pulse does not vanish at $\delta V=0$, but it has two minima at finite $\delta V$, and it stays below $\sim10^{-5}$ over a wider range of $\delta V$. The sampling method is therefore slightly better at larger $|\delta V|$, while the derivative method is better close to $\delta V=0$.

The robust pulses also change the shape of the infidelity distribution in the Monte Carlo simulations of Sec.~\ref{sec:3CZ_performance}, shown in Fig.~\hyperref[fig:3CZ_pulses]{\ref{fig:3CZ_pulses}(f)}. For the time-optimal pulse the distribution is broad, with a long tail towards large infidelities due to the shots with large $|\delta V|$. For the two robust pulses, instead, the distribution is narrow and concentrated at small infidelities, and it is almost the same for the sampling and derivative methods. Its left edge is set by the decay of the Rydberg states, which does not depend on $\delta V$.

The populations during the $K=1$ robust pulse are shown in Fig.~\hyperref[fig:3CZ_pulses]{\ref{fig:3CZ_pulses}(g)} (red lines). They follow the same pattern as for the time-optimal pulse, but over a longer time and with additional small oscillations at the beginning and at the end, which correspond to the additional phase steps in Fig.~\hyperref[fig:3CZ_pulses]{\ref{fig:3CZ_pulses}(d)}.

Robust pulses with $K>1$ would further suppress the motional error, but they are longer. Since decay is already the main source of error [see Sec.~\ref{sec:3CZ_performance}], they slightly worsen the total fidelity at $R=1\,\mu$m, and they improve it only moderately at shorter distances, where the residual motional error of the $K=1$ pulse is larger [see Table~\ref{tab:3CZ_infidelity_budget}].

\begin{table*}[t]
    \centering
    \begin{tabular}{c|cccc|ccc|c}
        \hline\hline
        $V/\Omega_{\rm max}$ &  $R$ ($\mu$m) & $V/2\pi$ (MHz) & Pulse & $T\Omega_{\rm max}$ & $\langle1-F\rangle_{\rm mot}$ & $(1-F)_{\rm decay}$ & $\langle1-F\rangle_{\rm F\ddot{o}rster}$ & $(1-F)_{\rm tot}$ \\
        \hline
        \multirow{4}{*}{$1.24$}  & \multirow{4}{*}{$1$}    & \multirow{4}{*}{$1.24$} & TO & $8.12$ & $4.91\times10^{-3}$ & $4.05\times10^{-3}$ & $1.73\times10^{-3}$  & $1.06\times10^{-2}$ \\
               & & & ROB-S & $10.37$ & $2.76\times10^{-5}$ & $3.90\times10^{-3}$ & $1.49\times10^{-3}$ & $5.38\times10^{-3}$ \\
               & & & ROB $K=1$ & $10.37$ & $5.85\times10^{-5}$ & $4.00\times10^{-3}$ & $1.50\times10^{-3}$ & $5.53\times10^{-3}$ \\
               & & & ROB $K=2$ & $12.4$ & $1.05\times10^{-5}$ & $4.23\times10^{-3}$ & $1.41\times10^{-3}$ & $5.62\times10^{-3}$ \\
        \hline
        \multirow{3}{*}{$1.9$}  & \multirow{3}{*}{$0.87$}    & \multirow{3}{*}{$1.90$} & TO & $6.60$ &  $3.79\times10^{-2}$ & $3.77\times10^{-3}$ & $1.19\times10^{-3}$  & $4.22\times10^{-2}$ \\
               & & & ROB $K=1$ & $8.38$ & $1.27\times10^{-3}$ & $3.34\times10^{-3}$ & $5.38\times10^{-4}$ & $5.17\times10^{-3}$ \\
               & & & ROB $K=2$ & $10.4$ & $9.8\times10^{-5}$ & $3.39\times10^{-3}$ & $5.27\times10^{-4}$ & $4.00\times10^{-3}$ \\
        \hline\hline
    \end{tabular}
    \caption{Infidelity budget for the different molecule-atom-molecule CZ pulses, with $\Omega_{\rm max}=2\pi\times1\,\mathrm{MHz}$. The infidelities are estimated with Monte Carlo simulations that include motion ($\sigma_R\approx34$--$35\,\mathrm{n m}$), spontaneous emission ($\Gamma_r=2\pi\times3.39\,\mathrm{kHz}$ and $\Gamma_R=2\pi\times1.49\,\mathrm{kHz}$), and the F\"orster defect ($\sigma_\delta=2\pi\times50\,\mathrm{kHz}$).}
    \label{tab:3CZ_infidelity_budget}
\end{table*}

\subsection{Performance}
\label{sec:3CZ_performance}

To evaluate the fidelity of the protocol in a realistic scenario, we perform Monte Carlo simulations of the pulses optimized for $V/\Omega_{\rm max}=1.24$ ($1.9$) at an interparticle distance $R=1\,(0.87)\,\mathrm{\mu m}$. As for the molecule-atom gate, we include the decay of the Rydberg states and shot-to-shot noise on the F\"orster defect $\delta=(E_2^M+E_R^A)-(E_1^M+E_r^A)$ of the channel $\ket{1r}\leftrightarrow\ket{2R}$ and on the interparticle distance. Both are sampled from Gaussian distributions, with widths $\sigma_\delta=2\pi\times50\,\mathrm{kHz}$ and $\sigma_R\approx34$--$35\,\mathrm{nm}$ [see $\sigma_R(T)$ in Eq.~\eqref{eq:sigma_R^2}], respectively.

In the chain, the fluctuations of the distances break the symmetry between the two molecules. Since the displacement of the atom enters the two distances with opposite signs [see Sec.~\ref{sec:errors}], in each shot the atom interacts differently with the two molecules, $V_1\neq V_2$. The subspace of $\ket{111}$ then no longer reduces to the symmetric state $\ket{\Psi_+}$ of Eq.~\eqref{eq:H_111_3CZ}, and we propagate it in the full basis $\{\ket{111},\ket{1r1},\ket{2R1},\ket{1R2}\}$. In the same way, we propagate $\ket{011}$ and $\ket{110}$ separately, with the Hamiltonian of Eq.~\eqref{eq:H_011_3CZ} with $V_1$ and $V_2$, respectively.

The distribution of the infidelity over the Monte Carlo shots is shown in Fig.~\hyperref[fig:3CZ_pulses]{\ref{fig:3CZ_pulses}(f)}, and the average infidelities are given in Table~\ref{tab:3CZ_infidelity_budget}.

We first consider $R=1\,\mathrm{\mu m}$ and $\Omega_{\rm max}=2\pi\times1\,\mathrm{MHz}$, i.e., $V/\Omega_{\rm max}=1.24$. For the time-optimal pulse the average infidelity is $1-F>10^{-2}$. The largest contribution, $46\%$ of the total, is due to motion, which also makes the distribution broad [blue line in Fig.~\hyperref[fig:3CZ_pulses]{\ref{fig:3CZ_pulses}(f)}].

The robust pulse reduces the infidelity by a factor of two, to $1-F=5.5\times10^{-3}$. The motional contribution almost disappears, $\langle1-F\rangle_{\rm mot}<10^{-4}$, and the distribution becomes narrow. As for the molecule-atom gate, the remaining error is mainly due to the decay of the Rydberg states. The time-optimal and robust pulses spend similar times in the Rydberg states, $\tau_r\Omega_{\rm max}\approx1$ and $\tau_R\Omega_{\rm max}\approx0.5$, so the decay sets a lower bound $\tau_r\Gamma_r+\tau_R\Gamma_R$ on the infidelity of the robust pulses, which is visible as the left edge of the distribution in Fig.~\hyperref[fig:3CZ_pulses]{\ref{fig:3CZ_pulses}(f)}. This bound is relatively high, since the Rydberg states have a low principal quantum number, $n\sim50$.

The infidelity can be reduced further by decreasing the interparticle distance, and hence increasing $V$. The effect of motion becomes larger, but it is compensated by the robust pulses, and the pulses become shorter [see Fig.~\hyperref[fig:3CZ_pulses]{\ref{fig:3CZ_pulses}(c)}]. For example, keeping $\Omega_{\rm max}=2\pi\times1\,\mathrm{MHz}$ and reducing the distance to $R=0.87\,\mathrm{\mu m}$, we reach the local minimum of Fig.~\hyperref[fig:3CZ_pulses]{\ref{fig:3CZ_pulses}(c)} at $V/\Omega_{\rm max}=1.9$. Here the robust pulse has duration $T\Omega_{\rm max}=8.38$ and total infidelity $1-F=5.17\times10^{-3}$, and the $K=2$ pulse reduces it further to $4.00\times10^{-3}$ [see Table~\ref{tab:3CZ_infidelity_budget}]. Even shorter distances, together with larger Rabi frequencies, can further improve the fidelity.

It is interesting to compare our pulses with the scheme of Ref.~\cite{Zhang2022}. That scheme relies on adiabatic following of the dark state during a smooth $2\pi$ pulse with a sine envelope, $\Omega(t)=\Omega_{\max}\sin(\pi t/T)$, of duration $T\Omega_{\max}=\pi^2\approx9.87$. At equal peak Rabi frequency, our time-optimal pulses are shorter for all $V/\Omega_{\max}\gtrsim0.75$ [see Fig.~\hyperref[fig:3CZ_pulses]{\ref{fig:3CZ_pulses}(c)}], and our first-order robust pulses have comparable durations, $T\Omega_{\max}=10.37$ and $8.38$ at $V/\Omega_{\max}=1.24$ and $1.9$, respectively. Moreover, our pulses are exact, i.e., they implement the target gate with numerically zero infidelity. The adiabatic protocol, instead, has a non-adiabatic error~\cite{Zhang2022}, which at our working point $V/\Omega_{\max}=1.24$ is $\sim3\times10^{-2}$ [see Table~\ref{tab:comparison}]. Finally, in our pulses the robustness to fluctuations of $V$ is imposed explicitly in the optimization. In the adiabatic scheme, it can only be improved by increasing $V/\Omega_{\max}$, so that the evolution becomes more adiabatic.

We have not performed simulations with a quantum treatment of the motion for the molecule--atom--molecule gate. However, we expect the robust pulses to improve the fidelity also in this case. Their durations and the position uncertainties $\sigma_R$ are similar to those of the molecule-atom CZ gate of Sec.~\ref{sec:2CZ}, for which the classical quasi-static and the quantum simulations give compatible results [see Table~\ref{tab:2CZ_infidelity_budget}].

\subsection{Comparison with previous protocols}
\label{sec:comparison}

Unlike the other protocols presented in this work, molecule-atom-molecule two-qubit gates have already been proposed, in particular the CZ gate of Ref.~\cite{Zhang2022} and the iSWAP gate of Ref.~\cite{Wang2022}. The CZ gate of Ref.~\cite{Zhang2022} uses an adiabatic $2\pi$ pulse, $\Omega(t)=\Omega\sin(\pi t / T)$, with duration $T=\pi^2/\Omega$. During this pulse the state $\ket{010}$ acquires a phase $-1$, while $\ket{011}$ and $\ket{111}$ follow the zero-eigenvalue eigenstates (cf.~$\ket{v_0}$ in Eq.~\eqref{eq:v_0}) and acquire no phase. The protocol is therefore robust to fluctuations of $V$ as long as the evolution is adiabatic, but it suffers from non-adiabatic transitions out of the zero-eigenvalue states. These errors decrease for longer pulses, which however suffer more from decay. The iSWAP gate of Ref.~\cite{Wang2022}, instead, uses a $2\pi$ pulse, which can even be a square pulse, at the specific values of $V/\Omega_{\rm max}$ given by Eq.~\eqref{eq:V/Omega=minima} with $V\to\sqrt{2}V$, since the molecules exchange through the symmetric state $\ket{\Psi_+}$, coupled with strength $\sqrt{2}V$. For these values one can show analytically that the excitation is exchanged between the molecules. This protocol is exact, i.e., free of non-adiabatic errors, and faster than the adiabatic one, but it is sensitive to fluctuations of the distance, since it works only at specific values of the interaction strength.

For a fair comparison with our GRAPE pulses, we consider the same system for all protocols, i.e., NaCs molecules and Cs atoms with the states chosen in Secs.~\ref{sec:molecule} and~\ref{sec:atom}, the corresponding interaction strength, and the same error model. Note that, to obtain the exchange dynamics of the iSWAP gate of Ref.~\cite{Wang2022}, both molecular qubit states must take part in the interaction. We therefore relabel the molecular states, so that $\ket{0}$ and $\ket{1}$ correspond to the states $\ket{2}$ and $\ket{1}$ of Fig.~\hyperref[fig:level_scheme]{\ref{fig:level_scheme}(a)}, respectively. As in the previous sections, we include decay and shot-to-shot noise on the F\"orster defect $\delta$ and on the interparticle distance, sampled from Gaussian distributions with widths $\sigma_\delta=2\pi\times50\,\mathrm{kHz}$ and $\sigma_R\approx34$--$35\,\mathrm{nm}$ [see $\sigma_R(T)$ in Eq.~\eqref{eq:sigma_R^2}], respectively.

The results of the Monte Carlo simulations are given in Table~\ref{tab:comparison}. Note that the durations of the two reference protocols are not fixed. For the adiabatic pulse, the $2\pi$ area only imposes $\Omega=\pi^2/T$, so $T=\pi^2/\Omega_{\rm max}$ is the shortest duration compatible with the available Rabi frequency, but not necessarily the best one, because of the non-adiabatic errors. For the iSWAP protocol, the duration depends on the integer $k$, $T=\pi\sqrt{2k^2-1/2}/V$. For each protocol we therefore scan several durations and keep the one that minimizes the total infidelity, as discussed below.

\begin{table*}[t]
    \begin{ruledtabular}
        \begin{tabular}{lcc|cccc|c}
        Gate  & $T\Omega_{\rm max}$ & $\Omega/(2\pi)$ (MHz) & noiseless & $\langle1-F\rangle_{\rm mot}$ & $(1-F)_{\rm decay}$ & $\langle 1-F \rangle_{\rm F\ddot{o}rster}$ & $\langle 1-F\rangle_{\rm tot}$ \\
        \hline
        ROB-S & 10.37 & $1.00$  & $7.07\times10^{-7}$ & $2.76\times10^{-5}$ & $3.90\times10^{-3}$ & $1.49\times10^{-3}$ & $5.38\times10^{-3}$ \\
        CZ~\cite{Zhang2022}, $T=\pi^2/\Omega_{\rm max}$ & $9.87$ & $1.00$ & $2.81\times10^{-2}$ & $2.47\times10^{-2}$ & $3.16\times10^{-2}$ & $2.95\times10^{-2}$ & $2.97\times10^{-2}$ \\
        CZ~\cite{Zhang2022}, optimal $T$ & $17.24$ & $0.57$ & $2.94\times10^{-4}$ & $1.55\times10^{-3}$ & $5.82\times10^{-3}$ & $1.58\times10^{-3}$ & $8.16\times10^{-3}$ \\
        iSWAP~\cite{Wang2022}, $k=1$ &  $3.10$ & $2.03$ & $2.00\times10^{-5}$ & $2.03\times10^{-2}$ & $3.95\times10^{-3}$ & $5.74\times10^{-3}$ & $2.98\times10^{-2}$ \\
        iSWAP~\cite{Wang2022}, $k=2$ &  $6.93$ & $0.91$ & $7.35\times10^{-5}$ & $2.38\times10^{-2}$ & $6.75\times10^{-3}$ & $3.20\times10^{-2}$ & $6.16\times10^{-2}$ \\
        \end{tabular}
    \end{ruledtabular}
    \caption{Average infidelity of the three families of protocols for NaCs molecules and a Cs atom at $R=1\,\mu$m ($V=2\pi\times1.24\,\mathrm{MHz}$), averaged over Monte Carlo shots with $T_{\rm th}=3\,\mathrm{\mu K}$, $\sigma_\delta=2\pi\times50\,\mathrm{kHz}$ and the Rydberg lifetimes of Sec.~\ref{sec:atom_decay}. The gate duration $T$ is in units of the maximum Rabi frequency $\Omega_{\rm max}=2\pi\times1\,\mathrm{MHz}.$ The column $\Omega$ indicates either the constant Rabi frequency used for that pulse (ROB-S and iSWAP) or the maximum reached during the adiabatic pulse (CZ). The column ``noiseless'' is the infidelity of the noise-free, decay-free gate at the nominal molecule-atom distance, i.e. the residual error of the protocol due to non-adiabatic transitions and vdW interactions.}
    \label{tab:comparison}
\end{table*}
 The optimized pulses perform better than both protocols [see Tables~\ref{tab:3CZ_infidelity_budget}--\ref{tab:comparison}]. The best robust pulse (ROB-S) reaches $\langle 1-F\rangle=5.4\times10^{-3}$ in $1.65\,\mathrm{\mu s}$. This infidelity is a factor $1.5$ lower than for the best realization of the CZ gate of Ref.~\cite{Zhang2022}, with a gate $1.7$ times shorter, and a factor $5.5$ lower than for the iSWAP gate of Ref.~\cite{Wang2022}.

The adiabatic CZ gate is limited by the duration needed to be adiabatic. At the shortest duration compatible with the available Rabi frequency, $T\Omega_{\rm max}=\pi^2$, the peak Rabi frequency is $\Omega_{\rm max}=0.8\,V$, and the evolution is far from adiabatic. The infidelity is $3.0\times10^{-2}$, almost entirely due to non-adiabatic transitions out of $\ket{v_0}$. To suppress them, a duration $T\Omega_{\rm max}\approx17$ is needed. There the non-adiabatic error is reduced to $3\times10^{-4}$, but the gate is limited by decay, which gives $71\%$ of the total error. The optimal duration is therefore set by the competition between the non-adiabatic error, which decreases as $T^{-4}$, and the decay error, which grows linearly with $T$~\cite{Zhang2022}, and it is $1.7$ times longer than that of the robust GRAPE pulses.

As expected, the iSWAP gate of Ref.~\cite{Wang2022} is exact at each resonance of Eq.~\eqref{eq:V/Omega=minima} with $V\to\sqrt{2}V$, up to the small vdW shifts, and it is the fastest of the three protocols. In Table~\ref{tab:comparison} we give the results for $k=1$ and $k=2$. Note that $k=1$ requires a Rabi frequency $\Omega_{\rm max}=2.03\,\mathrm{MHz}$, larger than the value $\Omega_{\rm max}=1\,\mathrm{MHz}$ used elsewhere in this section, but the results are qualitatively the same. The main limitation of this protocol is that it requires a specific ratio between $\Omega$ and $V$, so any fluctuation of the interparticle distance directly detunes the exchange from resonance.

In summary, the adiabatic protocol of Ref.~\cite{Zhang2022} is robust to fluctuations of $V$ because it remains in the zero-eigenvalue eigenstate $\ket{v_0}$, i.e., because it is slow. The optimized pulses reach the same robustness by shaping the phase, at $T\Omega_{\rm max}=10.4$ instead of $17.2$, and the factor $1.5$ in fidelity essentially reflects the ratio of the decay errors at the two durations. Optimal control thus reaches the same robustness at a much lower cost in gate time, and therefore in decay. The iSWAP protocol, instead, is not robust to $\delta V$ by construction, and no choice of its only free parameter, $k$, can make it robust.

\section{Molecule-Atom-Molecule CZZ gate}
\label{sec:3CZZ}
In this section we discuss a motion-robust three-qubit CZZ gate between two molecules (targets) and one atom (control), based on resonant dipole-dipole interactions. This gate is useful for syndrome extraction in quantum error-correcting codes. In Sec.~\ref{sec:3CZZ_preliminary} we describe the protocol and its application to the measurement of stabilizers, we give the decomposition of the Hamiltonian, and we define the fidelity used throughout the section. In Sec.~\ref{sec:3CZZ_pulses} we present time-optimal and motion-robust pulses, the latter optimized to reduce the sensitivity of the fidelity to fluctuations of the interaction. In Sec.~\ref{sec:3CZZ_performance} we evaluate the performance of these pulses in the presence of motion, Rydberg decay and fluctuations of the F\"orster resonance. We find that the infidelity remains above $10^{-2}$, and we show that the CZZ gate can instead be implemented robustly as a sequence of two of the molecule-atom CZ gates of Sec.~\ref{sec:2CZ}.

\subsection{Protocol and figure of merit}
\label{sec:3CZZ_preliminary}

We consider two molecules at a distance $2R$, with an atom placed exactly in the middle, and we design a protocol for a three-qubit CZZ gate in which the atom is the control qubit and the two molecules are the target qubits. Such a gate is of particular interest for quantum error correction with molecules as physical data qubits, owing to their long coherence times~\cite{Park2017,Gregory2021,Ruttley2025}, and atoms as ancilla qubits, which are easier to read out~\cite{Zhang2022, Wang2022, Singh2022, Cornish2024, Bluvstein2024}. A logical qubit can be encoded in an array of molecules, and physical errors can be detected by measuring stabilizers~\cite{Gottesman1997} and corrected after decoding. Measuring the stabilizers requires multi-qubit gates between the data molecules and the ancilla atoms. For example, in the surface code~\cite{Kitaev2003, Dennis2002,Fowler2012} each ancilla must perform a CZ gate with each of its four neighboring data qubits~\cite{Fowler2012}. Reference~\cite{Pecorari2025} showed, for dual-species atomic arrays, that this operation can be made faster, without loss of logical performance or fault tolerance, by replacing the sequence of four two-qubit gates with two three-qubit CZZ gates. Here we consider the same gate between two molecules and an atom.

Unlike in the previous section, where the atom was only a mediator initialized in $\ket{1}_A$, here the atom is a qubit, which can be in $\ket{0}_A$ or $\ket{1}_A$, and the Hilbert space is therefore larger. From the scheme in Fig.~\hyperref[fig:level_scheme]{\ref{fig:level_scheme}(c)}, the computational states $\ket{000}$, $\ket{001}$, $\ket{100}$ and $\ket{101}$, in which the atom is in $\ket{0}_A$, are not coupled to any other state and evolve trivially. The remaining states evolve in the same three independent subspaces as for the molecule-atom-molecule CZ gate [see Sec.~\ref{sec:3CZ_preliminary}]. The subspace $\{\ket{010}, \ket{0r0}\}$ evolves with the Hamiltonian $H_{010}$ of Eq.~\eqref{eq:H_010_3CZ}, the subspaces $\{\ket{011}, \ket{0r1}, \ket{0R2}\}$ and $\{\ket{110}, \ket{1r0}, \ket{2R0}\}$ with $H_{011}$ of Eq.~\eqref{eq:H_011_3CZ}, and the subspace $\{\ket{111}, \ket{1r1}, \ket{\Psi_+} \}$, with $\ket{\Psi_+}=(\ket{2R1} + \ket{1R2})/\sqrt{2}$, with $H_{111}$ of Eq.~\eqref{eq:H_111_3CZ}.\\

The target unitary is a CZZ gate with the atom as control and the two molecules as targets. On a basis state $\ket{m_1am_2}$, where $a\in\{0,1\}$ denotes the state of the atom and $m_1,m_2\in\{0,1\}$ the states of the two molecules, it acts as
\begin{equation}
    \label{eq:target_3CZZ}
    \ket{m_1am_2}\to\exp[i\theta_aa+i(\theta_m+a\pi)(m_1+m_2)]\ket{m_1am_2}
\end{equation}
for arbitrary $\theta_a,\theta_m\in[0,2\pi]$. As figure of merit we use the Bell-state fidelity
\begin{equation}
    \label{eq:bell_fidelity_3CZZ}
    F = \frac{1}{64} \left|\sum_{m_1,a,m_2} \braket{\psi_T^{m_1,a,m_2}|U(T)|m_1am_2} \right|^2,
\end{equation}
where $\ket{\psi_T^{m_1,a,m_2}}$ is the target state of Eq.~\eqref{eq:target_3CZZ} and $U(T)$ is the evolution operator obtained by propagating the Hamiltonians of Eqs.~\eqref{eq:H_010_3CZ}--\eqref{eq:H_111_3CZ} for a given drive. The fidelity of Eq.~\eqref{eq:bell_fidelity_3CZZ} evolves each computational basis state $\ket{m_1am_2}$ independently and compares it with the target state $\ket{\psi_T^{m_1,a,m_2}}$. Since the overlaps are summed before taking the modulus, $F=1$ also requires that all basis states acquire the same global phase, so that superpositions of basis states are preserved.

\begin{figure*}
    \centering
    \includegraphics[width=\linewidth]{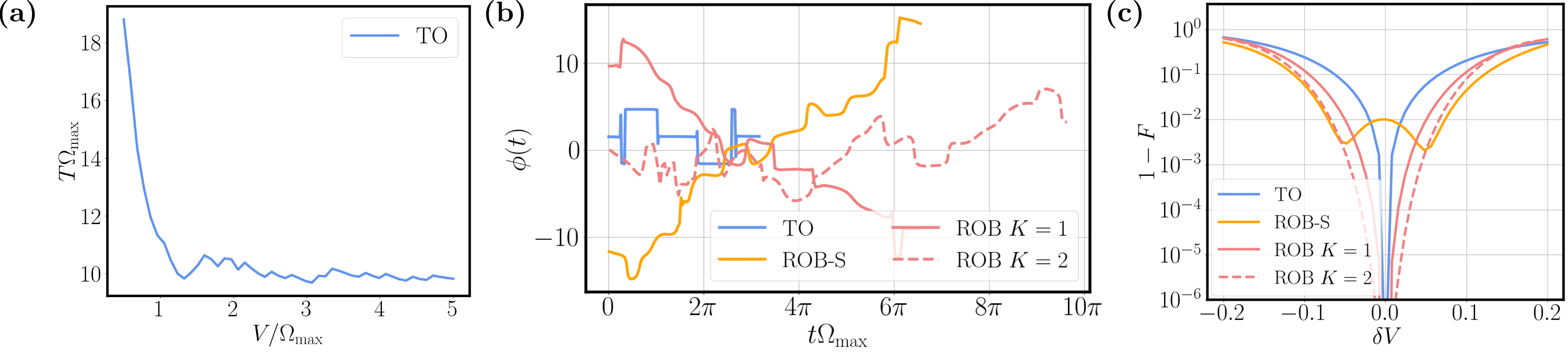}
    \caption{Molecule-Atom-Molecule CZZ gate. \textbf{(a)} Optimal pulse duration $T$ as a function of the interaction strength $V$. \textbf{(b)} The time-optimal (TO) and robust (ROB) pulses. \textbf{(c)} Infidelity $1-F$ as a function of relative variations $\delta V$ of the dipole interaction strength for the time-optimal and robust pulses.}
    \label{fig:3CZZ_pulses}
\end{figure*}

\subsection{Time-optimal and motion-robust pulses}
\label{sec:3CZZ_pulses}

The optimization follows the same procedure as for the CZ gates [see Secs.~\ref{sec:2CZ} and~\ref{sec:3CZ}]. We fix the amplitude of the laser drive at $|\Omega(t)|=\Omega_{\rm max}$, and we optimize its phase $\phi(t)$, together with the phases $\theta_{m,a}$ of Eq.~\eqref{eq:target_3CZZ}, with GRAPE. As before, we express the pulse duration and the interaction strength in units of $\Omega_{\rm max}$, and we consider $V\in[0.5,5]\,\Omega_{\rm max}$.\\

\textit{Time-optimal pulses.} We first optimize time-optimal pulses, without any robustness constraint. Their duration is shown in Fig.~\hyperref[fig:3CZZ_pulses]{\ref{fig:3CZZ_pulses}(a)} as a function of $V/\Omega_{\rm max}$. For small interaction strengths the duration decreases rapidly with $V/\Omega_{\rm max}$, but for $V/\Omega_{\rm max}\gtrsim1.3$ it saturates at $T\Omega_{\rm max}\approx10$, with only small oscillations. This is a first difference with respect to the CZ gates, whose duration approaches $T\Omega_{\rm max}=2\pi$ in the blockade regime [see Fig.~\hyperref[fig:3CZ_pulses]{\ref{fig:3CZ_pulses}(c)}]. For the CZZ gate there is no such shortcut, since the blockade gives the same phase to the states $\ket{011}$ and $\ket{111}$, while the target requires different phases, as we discuss below.

For $V/\Omega_{\rm max}=1.24$, i.e., $R=1\,\mathrm{\mu m}$ and $\Omega_{\rm max}=2\pi\times1\,\mathrm{MHz}$, the time-optimal pulse has duration $T\Omega_{\rm max}=9.98$ and is shown in Fig.~\hyperref[fig:3CZZ_pulses]{\ref{fig:3CZZ_pulses}(b)} (blue line). Like the CZ pulses, its phase is piecewise constant, but it has more jumps, which reflects the more demanding target.\\

\textit{Robust pulses.} Since the protocol operates outside the blockade regime, $V/\Omega_{\rm max}\sim1$, it is sensitive to fluctuations $\delta V$ of the interaction strength, e.g., due to motion. We therefore optimize motion-robust pulses with the sampling and derivative methods of Sec.~\ref{sec:numerical_optimization}. Figure~\hyperref[fig:3CZZ_pulses]{\ref{fig:3CZZ_pulses}(b)} shows the $K=1$ derivative pulse (solid red line) and the sampling pulse (orange line), both with duration $T\Omega_{\rm max}=20.65$, and the $K=2$ derivative pulse (dashed red line), with $T\Omega_{\rm max}=30.35$. The robust pulses are more than twice and three times longer than the time-optimal one, respectively, while for the CZ gates the first-order robust pulses were only $9\%$ and $28\%$ longer. Their phases also have no simple structure, with large and irregular excursions during the whole pulse.

Despite their length, the robust pulses are only moderately more robust, as shown in Fig.~\hyperref[fig:3CZZ_pulses]{\ref{fig:3CZZ_pulses}(c)}. The time-optimal pulse is very sensitive to $\delta V$. Its infidelity grows much faster with $|\delta V|$ than for the CZ gates, and it approaches $1-F\sim1$ for $|\delta V|=0.2$. The $K=1$ pulse reduces the infidelity at $\delta V=0.1$ by less than one order of magnitude, and the $K=2$ pulse improves it further, but much less than for the CZ gate of Sec.~\ref{sec:3CZ}. The sampling method also struggles. Its infidelity has two minima at $\delta V\approx\pm0.05$, but it remains at the level of $10^{-2}$ at $\delta V=0$, i.e., the optimizer cannot find a pulse that is both accurate and robust. Since these pulses are long, they are also very sensitive to the other sources of error, i.e., decay and fluctuations of the F\"orster resonance.\\

\textit{Origin of the sensitivity.} This strong sensitivity to $\delta V$ may be surprising, since the CZZ gate uses the same Hamiltonians, Eqs.~\eqref{eq:H_010_3CZ}--\eqref{eq:H_111_3CZ}, as the CZ gate of Sec.~\ref{sec:3CZ}, which could be made robust with a much smaller increase of the duration. The reason is the different target. For the CZ gate, in the limit of large $V/\Omega_{\rm max}$, the state $\ket{010}$ undergoes a $2\pi$ pulse and acquires a phase $-1$, while the excitation of $\ket{011}$ and $\ket{111}$ is suppressed by the dipolar interaction, $V$ and $\sqrt{2}V$, respectively, so that these states acquire no phase [see Sec.~\ref{sec:3CZ_pulses}]. The two subspaces evolve in the same way, and the pulse does not need to distinguish $V$ from $\sqrt{2}V$. For the CZZ gate, instead, $\ket{010}$ and $\ket{111}$ must acquire no phase, while $\ket{011}$ must acquire a phase $-1$. The Hamiltonians of the subspaces of $\ket{011}$ [Eq.~\eqref{eq:H_011_3CZ}] and $\ket{111}$ [Eq.~\eqref{eq:H_111_3CZ}] have the same structure and differ only by the interaction strength, $V$ and $\sqrt{2}V$. Since the two subspaces must end with different phases, the pulse has to distinguish $V$ from $\sqrt{2}V$.

This requirement is incompatible with a large robustness to $\delta V$. For $\delta V\simeq\sqrt{2}-1\approx0.4$, the subspace of $\ket{011}$ evolves exactly as the subspace of $\ket{111}$ should, and the two cannot be distinguished. If the pulse must be robust over $|\delta V|\leq0.1$, the two ranges of interaction strengths, $V(1\pm\delta V)$ for $\ket{011}$ and $\sqrt{2}V(1\pm\delta V)$ for $\ket{111}$, are separated only by $[\sqrt{2}(1-\delta V) - (1+\delta V)]V \approx 0.17V$. At $V/\Omega_{\rm max}=1.24$ this corresponds to an energy difference of about $0.2\,\Omega_{\rm max}$. Resolving such a small energy difference requires much longer pulses, as confirmed by the numerical results.

\subsection{Performance}
\label{sec:3CZZ_performance}

\begin{table*}[t]
    \centering
    \begin{tabular}{cc|ccccc|c}
        \hline\hline
        Pulse & $T\Omega_{\rm max}$ & $\langle1-F\rangle_{\rm mot}$ & $(1-F)_{\rm decay}$ & $\langle1-F\rangle_{\rm F\ddot{o}rster}$ & $(1-F)_{\rm tot}$ \\
        \hline
        TO        & $9.98$  & $6.70\times10^{-2}$ & $5.12\times10^{-3}$ & $4.02\times10^{-3}$  & $7.46\times10^{-2}$\\
        ROB-S     & $20.65$ & $8.41\times10^{-2}$ & $1.74\times10^{-2}$ & $1.83\times10^{-2}$  & $9.95\times10^{-2}$\\
        ROB $K=1$ & $20.65$ & $1.00\times10^{-1}$ & $8.59\times10^{-3}$ & $9.34\times10^{-3}$  & $1.18\times10^{-1}$\\
        ROB $K=2$ & $30.35$ & $1.82\times10^{-1}$ & $1.58\times10^{-2}$ & $2.24\times10^{-2}$  & $2.16\times10^{-1}$\\
        \hline\hline
    \end{tabular}
    \caption{Optimal parameters and infidelity budget for the different CZZ pulses, all with  $V/\Omega_{\rm max}=1.24$, $\Omega_{\rm max}=2\pi\times1\,\mathrm{MHz}$ and $R=1\,\mathrm{\mu m}$. The infidelities are estimated with Monte Carlo simulations that include motion ($\sigma_R\approx35$--$49\,\mathrm{n m}$), spontaneous emission ($\Gamma_r=2\pi\times3.39\,\mathrm{kHz}$ and $\Gamma_R=2\pi\times1.49\,\mathrm{kHz}$), and the F\"orster defect ($\sigma_\delta=2\pi\times50\,\mathrm{kHz}$).}
    \label{tab:3CZZ_infidelity_budget}
\end{table*}

To evaluate the fidelity in a realistic scenario, we perform Monte Carlo simulations of the pulses optimized for $V/\Omega_{\rm max}=1.24$ at an interparticle distance $R=1\,\mathrm{\mu m}$. As for the CZ gates, we include the decay of the Rydberg states and shot-to-shot noise on the F\"orster defect $\delta=(E_2^M+E_R^A)-(E_1^M+E_r^A)$ of the channel $\ket{1r}\leftrightarrow\ket{2R}$ and on the interparticle distance. Both are sampled from Gaussian distributions, with widths $\sigma_\delta=2\pi\times50\,\mathrm{kHz}$ and $\sigma_R\approx35$--$49\,\mathrm{nm}$ [see $\sigma_R(T)$ in Eq.~\eqref{eq:sigma_R^2}], respectively. The range of $\sigma_R$ is now wider, since the pulses have very different durations. As discussed in Sec.~\ref{sec:3CZ_performance}, the fluctuations of the distances make the two molecules inequivalent, $V_1\neq V_2$. We therefore propagate the subspace of $\ket{111}$ in the full basis $\{\ket{111},\ket{1r1},\ket{2R1},\ket{1R2}\}$, and the subspaces of $\ket{011}$ and $\ket{110}$ separately, with the Hamiltonian of Eq.~\eqref{eq:H_011_3CZ} with $V_1$ and $V_2$, respectively.

The results are summarized in Table~\ref{tab:3CZZ_infidelity_budget}. For the reasons discussed in the previous section, the average infidelity is $1-F>10^{-2}$ for the time-optimal pulse and for all the robust pulses. The largest contribution comes from motion, but decay and fluctuations of the F\"orster resonance also contribute significantly, in particular for the very long robust pulses.

Table~\ref{tab:3CZZ_infidelity_budget} also shows that the robust pulses perform worse than the time-optimal one even for the motional error, i.e., for the error they were designed to reduce. This is mainly due to their duration, which is two to three times that of the time-optimal pulse. During the pulse the atom moves freely, and the spread $\sigma_R$ of the interparticle distance grows with the duration [see Eq.~\eqref{eq:sigma_R^2}], so that the width $\sigma_V$ of the distribution of $\delta V$ increases with $K$. At fixed $\delta V$ the robust pulses are slightly better than the time-optimal one [see Fig.~\hyperref[fig:3CZZ_pulses]{\ref{fig:3CZZ_pulses}(c)}], but in the simulations they experience a broader distribution of $\delta V$, and the gain in robustness is lost.

We also tried to reduce the infidelity by shortening the pulses, e.g., by increasing $V/\Omega_{\max}$, or by reducing the relative fluctuations $\Delta R/R$, i.e., by increasing the distance between the particles, but without success. We conclude that, in this geometry, a robust CZZ gate between the atom and the two molecules cannot be obtained with a single pulse.

However, the same gate can be implemented as a sequence of two molecule-atom CZ gates of Sec.~\ref{sec:2CZ}, one with each molecule. The infidelity of a single CZ gate is $(1-F)_{\rm CZ}\approx2\times10^{-3}$ [see Table~\ref{tab:2CZ_infidelity_budget}, $R=0.75\,\mu$m]. For small errors the infidelities of the two gates add, and the resulting CZZ gate has $(1-F)_{\rm CZZ}\approx2(1-F)_{\rm CZ}\approx4\times10^{-3}$, well below the thresholds of quantum error correction, which are typically of order $10^{-2}$.

This sequence requires that the transfer $\ket{1'}\to\ket{1}$ can be applied to each molecule individually, e.g., with site-selective light shifts, so that the molecule that is not involved in a given CZ gate remains in $N=0$. This spectator molecule still produces the vdW shifts $U_{0r}$ and $U_{0R}$ on the atom, which were not included in the optimization of the molecule-atom CZ pulses. These shifts are small compared with the dominant sources of error, and in any case they can be included in the optimization.

\section{Conclusion and outlook}
\label{sec:conclusion}

We have shown that a single Rydberg atom can act as a fast and motion-robust interface for polar molecules. Using the resonant dipole-dipole exchange between a Cs Rydberg atom and a NaCs molecule, together with quantum optimal control, we designed time-optimal and robust pulses for four protocols. The optimization includes the finite interaction strength and all van der Waals shifts, and the pulses are tested against thermal motion, Rydberg decay and fluctuations of the F\"orster resonance. Moreover, we extended the GRAPE-based derivative method to arbitrary perturbative order, which applies to any platform and any quasi-static noise parameter.

For the molecule--atom spin exchange and for the molecule--atom and molecule--atom--molecule CZ gates, the robust pulses reduce the motional errors by one to two orders of magnitude. The total infidelities are a few $10^{-3}$, for gate durations of about one microsecond, i.e., about three orders of magnitude shorter than for gates based on direct molecule--molecule interactions. The remaining error is mainly due to Rydberg decay, which optimal control can reduce only marginally. A full quantum treatment of the motion confirms the quasi-static error model for first-order robust pulses. For higher orders, the time dependence and the quantum nature of the motion limit the additional robustness, which shows that beyond first order the motion cannot be treated as a static parameter.

For the molecule--atom CZ gate, an analytical treatment based on the dark state explains the structure of the time-optimal and robust pulse durations. In particular, at the local maxima of the time-optimal duration the pulses are already robust to first order, without any increase of the duration. Compared with the adiabatic protocol of Ref.~\cite{Zhang2022}, the optimized pulses reach the same robustness in a time $1.7$ times shorter, with a correspondingly smaller decay error. The CZZ gate, instead, must distinguish the interaction strengths $V$ and $\sqrt{2}V$ of the two subspaces, which makes it intrinsically sensitive to motion, and with the controls considered here its infidelity remains above $10^{-2}$. This limitation is not specific to our platform, but applies to any gate in which a control qubit must act differently on states coupled with strength $V$ and $\sqrt{2}V$. The same operation can instead be implemented as a sequence of two molecule--atom CZ gates, with an infidelity below $10^{-2}$.

The robust spin exchange can be tested directly in current experiments, since the bare protocol has already been realized~\cite{Ruttley2026}, and the robust pulses only require a phase-modulated microwave drive. For the gates, the main limitation is the decay of the Rydberg states. It can be reduced by using Rydberg states with larger principal quantum number, e.g., resonant with a molecular channel between $N=0$ and $N=1$, by stronger drives, which shorten the pulses, and by cryogenic environments, which suppress black-body transitions. Moreover, since a decay event can takes the atom out of the computational subspace, it can in principle be converted into an erasure error, which is detectable and much easier to correct than a Pauli error~\cite{Cong2022, Wu2022,Ma2023}.

The motional error can be reduced further by cooling both particles to the motional ground state~\cite{Kaufman2012,Thompson2013,Cairncross2021,Zhang2022b,Lu2024} and by using tighter traps, which reduce the zero-point spread, or by keeping the atom trapped during the Rydberg pulses~\cite{Barredo2020}, so that the spread of the interparticle distance no longer grows with the pulse duration.

More generally, the protocols presented here are the building blocks of a hybrid architecture in which molecules act as long-lived memories, and Rydberg atoms provide fast entangling gates and readout. This combination is well suited to quantum error correction with molecular data qubits and atomic ancillas. An important next step is to evaluate the logical error rate of such an architecture with circuit-level simulations, including the specific error model of molecule--atom arrays. In this model the decay errors dominate, and the motional errors are correlated between neighboring qubits, since the displacement of an atom changes its distance to all the surrounding molecules.

\begin{acknowledgments}

We are grateful to Kang-Kuen Ni, Kuan-Yu Lin, Ryan Cimmino, Simon Cornish, Daniel Ruttley, and Alexander Guttridge for insightful discussions on their polar molecule-Rydberg atom experiments. This research has received funding from the European Union’s Horizon Europe program HORIZON-CL4-2021-DIGITAL-EMERGING-01-30 via the project 101070144 (EuRyQa) and from the French National Research Agency under the Investments of the Future Program projects ANR-21-ESRE-0032 (aQCess), ANR-22-CE47-0013-02 (CLIMAQS), and ANR-22-CMAS-0001 France 2030 (QuanTEdu-France).
\end{acknowledgments}

\appendix

\section{Charge-dipole interaction}
\label{app:charge-dipole}

Rydberg blockade due to the charge-dipole interaction between a neutral atom and a polar molecule was observed in Ref.~\cite{Guttridge2023}. This anisotropic interaction couples the permanent dipole moment of the molecule in the molecular frame, $\mathbf{d}_M=d_0\hat{n}$, to the electric field $\mathbf{E}_A$ generated by the Rydberg atom, and reads
\begin{equation}
    V_{\rm cd} = - \mathbf{d}_M \cdot \mathbf{E}_A(\mathbf{r},\mathbf{R}),
\end{equation}
where the electric field of the atom contains two terms, generated by the electron and by the positive core, respectively,
\begin{equation}
    \mathbf{E}_A = \frac{e}{4\pi\epsilon_0}\left(\frac{\mathbf{r}-\mathbf{R}}{|\mathbf{r}-\mathbf{R}|^3} + \frac{\mathbf{R}}{|\mathbf{R}|^3}\right),
\end{equation}
with $\mathbf{r}$ the position of the Rydberg electron and $\mathbf{R}$ the position of the molecule, both relative to the ionic core, so that $\mathbf{E}_A$ is the field at the position of the molecule. This interaction is strongest at short distances, when the molecule is inside, or at the edge of, the orbit of the Rydberg electron. At larger distances the total charge of the atom is zero, so the fields of the electron and of the core cancel to leading order, and the interaction decreases rapidly with $R$. For example, Ref.~\cite{Guttridge2023} observed energy shifts of a few megahertz at $R\approx0.3\,\mathrm{\mu m}$ and principal quantum number $n\sim50$ ($r\sim n^2a_0$), large enough to blockade Rabi oscillations with frequency $\Omega\sim500\,\mathrm{kHz}$. In this work we consider longer distances, typically $R\sim1\,\mathrm{\mu m}$, with similar $n$. In this regime the charge-dipole term is a small perturbation compared with the resonant dipole-dipole exchange and the vdW shifts, and we neglect it.

\bibliography{main}

\end{document}